\documentclass[11pt,letterpaper]{article}

\usepackage[T1]{fontenc}
\usepackage[utf8]{inputenc}
\usepackage{lmodern}
\usepackage[margin=1in]{geometry}
\usepackage{setspace}
\usepackage{amsmath,amssymb,amsthm}
\usepackage[round]{natbib}
\usepackage{array}
\usepackage{multirow}
\usepackage{enumerate}
\usepackage{xcolor}
\usepackage{tikz}
\usetikzlibrary{calc}
\usepackage[export]{adjustbox}
\usepackage{subcaption}
\usepackage{needspace}

\theoremstyle{plain}
\newtheorem{thm}{Theorem}
\newtheorem{prop}{Proposition}
\newtheorem{lem}{Lemma}
\newtheorem{cor}[lem]{Corollary}
\theoremstyle{definition}
\newtheorem{defn}{Definition}
\theoremstyle{remark}
\newtheorem{remark}{Remark}

\makeatletter
\renewcommand\paragraph{\@startsection{paragraph}{4}{\z@}{\smallskipamount}{-1em}{\normalfont\normalsize\bfseries}}
\makeatother

\DeclareMathOperator*{\argmax}{arg\,max}
\newcommand{\ld}{\ensuremath{\lambda_D}}
\newcommand{\ls}{\ensuremath{\lambda_S}}

\usepackage[hypertexnames=false]{hyperref}
\definecolor{linkblue}{rgb}{0.0, 0.0, 0.61}
\hypersetup{colorlinks=true, urlcolor=linkblue, linkcolor=linkblue, citecolor=linkblue,
  pdftitle={When to Stage? Optimal Contracts and Dynamic Project Organization},
  pdfauthor={Yonggyun Kim and Curtis R. Taylor}}

\title{When to Stage?\\[6pt] Optimal Contracts and Dynamic Project Organization\thanks{We thank Attila Ambrus, Arjada Bardhi, Christoph Carnehl, Doruk Cetemen, Yeon-Koo Che, Yingni Guo, Jinwoo Kim, Fei Li, Pino Lopomo, Francisco Poggi, Ludvig Sinander, Huseyin Yildirim, anonymous referees and seminar participants at Duke, Seoul National University, and the Southern Economic Association conference for comments and suggestions. All remaining errors are our own.
This paper supersedes the previous working paper by Kim (2021) titled \textquotedblleft The Direct vs.\ the Sequential Approach in Project Management.''}}
\author{Yonggyun Kim\thanks{Department of Economics, Florida State University. Email: \href{mailto:ykim22@fsu.edu}{ykim22@fsu.edu}.}
\and Curtis R. Taylor\thanks{Department of Economics, Duke University. Email: \href{mailto:crtaylor@duke.edu}{crtaylor@duke.edu}.}}
\date{December 2026}

\begin{document}

\begin{titlepage}
\maketitle
\thispagestyle{empty}
\begin{abstract}
\noindent We study how a principal optimally manages a project over time when the agent's effort is unobservable and completion is uncertain. The principal can assign a direct route, in which the agent works directly toward completion, or a staged route, in which the agent must first deliver a verifiable intermediate milestone. A milestone is evidence of effort that can be rewarded with more time, but producing it may slow the project. We show that the optimal contract switches between the two routes at most twice. Initially, the principal may allow the agent to pursue completion directly. If completion fails to materialize, she may require an intermediate milestone. If this too fails to arrive, she drops the requirement and gives the agent a final opportunity to complete the project before an endogenously chosen deadline. The demand for milestones can thus be nonmonotonic over a project's life.


\end{abstract}
\end{titlepage}

\section{Introduction}
Many economic activities require sustained effort that is difficult or impossible for the party financing the project to observe. This party, the principal, wants a completed project, but success can take considerable time and is uncertain even if the agent who does the work is diligent. For instance, when a software firm hires a developer to produce an application, the firm cannot see how hard the developer works and cares only about the completed application. The same is true of a government agency contracting with a defense developer or a venture capital fund financing a startup.

How should the principal respond when the project remains unfinished and there is little observable evidence of progress? She can give the agent more time to finish the project. Alternatively, she can reorganize the project into stages, requiring a verifiable intermediate accomplishment (e.g., a prototype) before committing further funds. Principals often make this choice partway through a project rather than at the start. A venture capital fund may first let a startup pursue commercialization directly and later, if no product has appeared, make further funding conditional on proof of concept. Software and defense contracts use working modules and intermediate tests in the same way. A milestone of this kind brings the project closer to completion, since only the final stage remains, and it is concrete evidence of effort that the principal can reward. However, requiring a milestone may also delay completion, if some of the effort does not carry over to the final stage.

This paper studies the optimal contract for such projects when the principal can commit in advance to how the project is organized over time. We show that the optimal organization of the project can be dynamically nonmonotonic. The agent first works toward completion directly; if he has not succeeded by a certain date, he is directed to deliver a milestone, which earns him more time. If the milestone has not arrived by a later date, the principal drops the requirement and gives the agent a final period to complete the project. She sets this final period, and the deadline that ends it, when she writes the contract at the outset. The contract thus specifies from the start the conditions under which the project will be terminated.

We formalize these ideas in a continuous-time principal-agent model with two routes to complete a project. The direct route requires a single success, arriving according to a Poisson process when the agent exerts effort. The staged route requires two successes, a verifiable intermediate milestone and then final completion; each stage arrives at a higher rate than direct completion, but the two together may take longer in expectation. The agent's effort is unobservable, and when he shirks he enjoys a private flow benefit. Limited liability rules out negative transfers. The contract specifies which route he works on at each date, what he is paid if he completes the project, and a deadline at which the project is abandoned, which the milestone can extend.

The optimal choice of route is governed by three forces. The first is the \emph{milestone effect}. An intermediate milestone provides verifiable evidence of effort, allowing the principal to reward progress by extending the deadline rather than with an immediate monetary payment. The second is the \emph{deadline effect}. Near the end of the contract, the direct route, which needs only one success, is more likely to finish the project than the staged route, which needs two. The third is the \emph{efficiency effect}. When the staged route has higher expected operating costs, the principal may prefer to start with the direct route, only switching to a milestone requirement if completion does not obtain promptly enough.
Together, these three forces determine whether and when the principal requires a milestone, and how long she keeps the project going.

We begin with the case in which the two routes have the same expected completion time and operating cost. Staging is then technologically innocuous, which shuts down the efficiency effect and isolates the interaction between the milestone and deadline effects. In this case, the optimal contract switches routes at most once, from the staged to the direct route (Theorem~\ref{thm:opt_contract_no_loss}). The direct route is optimal throughout for projects with low returns, and staging is optimal throughout for sufficiently valuable ones. At intermediate returns, the principal initially requires a milestone but switches to the direct route if it has not arrived by a specified date. Thus, even without an efficiency effect, she may eventually stop rewarding milestones with extensions and insist on final completion: toward the end of the contract, the deadline effect dominates the milestone effect.

On the technical side, we show that the optimal contract keeps the agent indifferent between working and shirking at every instant (Proposition~\ref{prop:value_function_no_loss}).\footnote{With a fixed stage sequence, \cite{green2016breakthroughs-working} find that incentives bind throughout for high-return projects. At low returns, first-stage incentives become slack near the deadline. Here, switching to the direct route keeps incentives binding throughout (see Remark~\ref{remark_binding_IC}).} With binding incentives, initial promised utility determines the deadline absent a milestone, and the jump in promised utility determines the extension. Given these deadlines, the principal solves the observable-effort problem (Proposition~\ref{prop_benchmark_no_loss}), and her only remaining choice is initial promised utility.

Our most distinctive results arise when staging is technologically inefficient. In many applications, producing a prototype, demonstrating a subsystem, or establishing proof of concept requires activities that would not be necessary along the fastest path to completion. Staging can still be valuable because its intermediate deliverable creates an earlier opportunity to verify progress and reward effort. We show that the optimal contract switches routes at most twice, whatever the size of the efficiency loss (Theorem~\ref{thm:opt_contract_loss}). When the contract switches twice, it follows the direct--staged--direct sequence described above. Early on, when ample time remains, the efficiency effect favors the direct route; the milestone effect then favors staging, and near the deadline the deadline effect favors the direct route again. A software developer, for instance, may first be allowed to build a complete application, then be asked to demonstrate a working module, and finally be given a fixed period to deliver the application with no further intermediate requirements.

The number of switches in the optimal contract depends on the size of the efficiency loss and on the project return. When the loss is small, the forms found under equal efficiency are robust: the contract still switches at most once, from staging to the direct route (Proposition~\ref{prop:opt_contract_small_eff_loss}). With a large loss, the contract either never stages or, for sufficiently valuable projects, switches twice (Proposition~\ref{prop:opt_contract_large_eff_loss}). At intermediate losses, one further pattern can arise: the principal begins on the direct route and introduces staging only as the deadline approaches. These exhaust the possible route sequences of the optimal contract (Table~\ref{tab:taxonomy}).

Whenever it calls for staging, the contract pays for a milestone with more time, much as probation periods and milestone-based venture funding do (Section~\ref{sec:contract_forms}). We also investigate several robustness checks: the principal loses nothing if the agent privately observes his outputs or chooses his route, provided he cannot fabricate a milestone (Section~\ref{sec:hidden}). The deadline effect derives from the direct route's more dispersed completion time, so we expect it to hold beyond exponential arrivals, although our bound on the number of switches relies on them. With discounting, which we explore numerically, the optimal contract takes one of the same six forms in every case we compute (Section~\ref{sec:scope}).

\paragraph{Related Literature}

Our closest connection is to the literature on dynamic contracting for projects with deadlines and intermediate breakthroughs \citep{Hu2014, green2016breakthroughs, Wolf2018, Moroni2022}. In particular, the staged route builds on the two-stage project with observable progress in \cite{green2016breakthroughs-working}. Whereas the sequence of stages is fixed there, here the principal can choose between the staged and direct routes and switch between them following noncompletion. Related models allow agents to observe or misreport progress privately \citep{green2016breakthroughs, Varas2018, Mayer2022, FengTaylorWesterfieldZhang2024, FengZhang2024}; we focus on verifiable milestones and discuss fabrication in Remark~\ref{remark:fabrication}.

The milestone's role as evidence of productive activity connects our analysis to dynamic monitoring \citep{orlov2015frequent, piskorski2016optimal, dilme2019residual, marinovic2019monitoring, varas2020random, marinovic2020monitor, chen2020optimal, wong2023dynamic}. In that literature the principal obtains a signal of effort while the project itself is unchanged. Here she changes how the project is organized so that it produces a verifiable milestone, which also changes the distribution of completion times; the choice of route therefore matters even when effort is observable.

Staging also features prominently in venture financing \citep{gompers1995vc, kaplan2003financial}. Existing accounts emphasize the option to withdraw financing after unfavorable news \citep{admati1994robust, bergemann1998venture} or the mitigation of entrepreneurial hold-up \citep{neher1999staged}. Here the principal can already terminate the project. The distinctive benefit of an intermediate milestone is instead that it can justify continued support while preserving effort incentives; fabricated progress \citep{cornelli2003stage} marks the limit of this mechanism.

Our route-choice problem is related to \cite{carnehl2023risk}, who study a choice between one-success and multiple-success approaches under an exogenous horizon and obtain a related bound on reversals, though their mechanism involves experimentation and learning rather than moral hazard. The complementarity between successive stages also links our setting to work on the sequencing of innovation \citep{green1995division, gilbert2011efficient, bryan2017direction, poggi2021timing}. \cite{kim2026strategicconcealment} use the same two routes in a patent race between two symmetric firms, each choosing its own route, and study incentives to conceal an intermediate discovery from the rival. There, route choice and concealment respond to competition; here they respond to agency, and a principal committed to rewarding the milestone with more time makes concealment unprofitable (Proposition~\ref{prop:private_milestone}).

\section{Setup\label{sec_setup}}

\paragraph{Environment}
A principal (she) hires an agent (he) to complete a project. Work takes place in continuous time over an unbounded horizon, $t \in [0, \infty)$. Completing the project yields the principal a gross payoff $\Pi > 0$ and ends the relationship; until the project is completed or abandoned, the principal incurs an operating flow cost $c > 0$. Both players are risk neutral, do not discount the future (Section \ref{sec:discounting} relaxes this), and have outside options normalized to zero. The principal has unlimited funds; the agent is protected by limited liability, so every transfer to him must be nonnegative.

\paragraph{Effort and Routes}
The agent's action at time $t$ is his effort $\beta_t \in [0,1]$, where $\beta_t = 1$ is full effort and $\beta_t = 0$ is full shirking.
Effort is his private information. Withholding the fraction $1 - \beta_t$ leaves him a private flow benefit $(1 - \beta_t)\phi$, and we assume $c > \phi > 0$, so that the cost of keeping the project alive exceeds the agent's gain from shirking.\footnote{Both the arrival rate and the private benefit are linear in $\beta_t$, so a corner is optimal and restricting to $\beta_t \in \{0,1\}$ is without loss (Lemma~\ref{lem:bangbang}).} The friction is cash diversion in the sense of \cite{demarzo2006optimal}: the principal spends $c$ per unit of time, and during an instant of full shirking the agent privately captures $\phi$ of that outlay. In that reading $\phi/c$ is the diversion rate and $1 - \phi/c$ the resulting deadweight wedge.

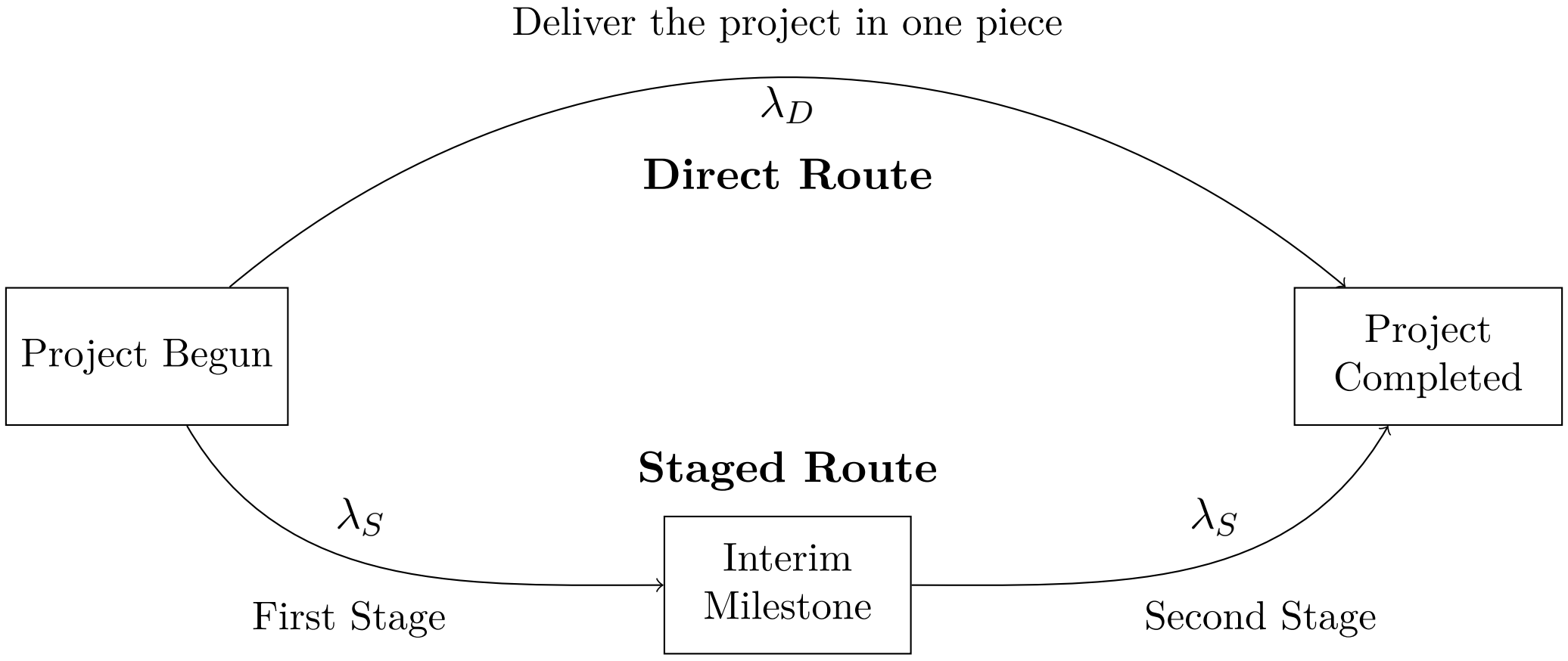
\begin{figure}
	\centering
	\begin{tikzpicture}
		\def \x {5.6};
		\node[draw,rectangle, minimum width=2cm, minimum height = 1.2cm] (start) at (0,0) {\small Project Begun};
		\node[draw,rectangle, minimum width=2cm, minimum height = 1.2cm] (interim) at (\x,-2) {\small \begin{tabular}{c}
				Interim \\ Milestone
		\end{tabular}};
		\node[draw,rectangle, minimum width=2cm, minimum height = 1.2cm] (done) at (2*\x,0) {\small\begin{tabular}{c}
				Project \\ Completed
		\end{tabular} };
		\draw[->] (start) to[out=40, in=140] (done) ;
		\node at (\x,2.2) {$ \ld  $};
		\node at (\x,1.6) {\textbf{Direct Route}};
		\node at (\x,2.9) {\small Deliver the project in one piece};
		\draw[->] (start) to[out=-60, in=-180] (interim);
		\node at ({\x/3},-1.4) {$\ls$};
		\node at ({\x/3-.1},-2.3) {\small First Stage} ;
		\draw[->] (interim) to[out=0, in=-120] (done);
		\node at ({5*\x/3},-1.4) {$\ls $};
		\node at ({5*\x/3+.4},-2.3) {\small \begin{tabular}{c}
				Second Stage
		\end{tabular}} ;
		\node at (\x,-1) {\textbf{Staged Route}};
	\end{tikzpicture}
	\caption{Routes to Project Completion}
	\label{fig:routes}
\end{figure}

At each instant the principal directs the agent along one of two routes to completion. Under the \textbf{direct route}, the agent works on the project as a whole and delivers it in finished form; completion arrives at Poisson rate $\ld \beta_t$. Under the \textbf{staged route}, he first produces an \textit{interim milestone} (a prototype, a demonstration, a report on work in progress) and only then completes the project; each stage arrives at rate $\ls \beta_t$. Figure \ref{fig:routes} illustrates the two paths. We assume $\ls > \ld$: each stage is only part of the project and so is expected to arrive sooner than the project as a whole.

The milestone and project completion are publicly observable. Payments may thus depend on which deliveries have occurred and when; absent a delivery, calendar time is the only payoff-relevant public information.

\paragraph{Efficiency}
Absent any agency friction, and with no deadline in force, the choice between routes would turn on expected completion time alone. The direct route completes the project in expected time $1/\ld$, at expected cost $c/\ld$; the staged route requires two successes and so takes $2/\ls$, at expected cost $2c/\ls$. The first best is therefore $\Pi - \min\{c/\ld,\, 2c/\ls\}$.

Sections \ref{sec:benchmark} and \ref{sec:agency} assume the routes are equally efficient, $\ls = 2\ld$. Staging is then \textit{technologically innocuous}: a principal who could dictate effort would be indifferent between the routes, so any staging that appears in the optimal contract exists for incentive reasons alone. Section \ref{sec_loss} allows staging to be costly, $\ls < 2\ld$.

We also assume the project is worth undertaking:
\begin{equation}\label{eq:bigPi}
	\Pi > \frac{c}{\ld}
	\qquad \iff \qquad
	\pi \equiv \frac{\ld \Pi}{c} > 1 ,
\end{equation}
where $\pi$ denotes the \textit{project return}.

\paragraph{Contracts}

Limited liability makes deadlines indispensable.\footnote{Absent limited liability, the principal could attain the first best by selling the project to the agent upfront at its first-best value.} If the contract were never to terminate, the agent could shirk at every date and still be retained, collecting $\phi$ per unit of time in perpetuity; because payments cannot be negative, no finite reward for completion would deter him. Every incentive-compatible contract must therefore abandon the project in finite time, trading the surplus lost when a viable project is abandoned against the rents the principal must otherwise concede.

At $t=0$ the principal commits to a contract; if the agent rejects it, both receive zero. We restrict attention to contracts that recommend full effort at every date.\footnote{It is without loss of generality: because $c > \phi$, any interval on which the agent is meant to shirk can be excised, advancing all subsequent events; compensating the agent for the forgone benefit $\phi$ leaves a net saving of $c - \phi$ per unit of time.}

A contract specifies when to abandon the project, which route is assigned at each date, how much the agent is paid on project completion, and how the deadline and payments change once the milestone arrives. Formally, a (deterministic) contract is an object $\Gamma \equiv \left\{ T, \{a_t, R_t, \hat{\Gamma}^t\}_{0 \le t \le T} \right\}$, with the following components.\footnote{Randomization cannot improve upon this class, though the argument requires care; see Remark \ref{remark_mix_contract} and Online Appendix \ref{OAsec:randomization}.}
\begin{enumerate}
	\item $T \in \mathbb{R}_+$: the deadline at which the project is abandoned absent a delivery.
	\item $a_t \in \{0,1\}$: the route assigned at $t$: \textit{direct} if $a_t = 1$, \textit{staged} if $a_t = 0$.\footnote{We assume the principal observes which route the agent works on, so his only choice is whether to work or shirk. Section~\ref{sec:hidden} relaxes this.}
	\item $R_t \ge 0$: the payment if he completes the project at $t$ with no milestone delivered.\footnote{Since both parties are risk neutral and do not discount, all payments may be backloaded to the moment of a delivery without loss of generality (see, e.g., \citealp{ray2002time}).}
	\item $\hat{\Gamma}^t \equiv \left\{ T^t, \{R^t_s\}_{t \le s \le T^t} \right\}$: the continuation contract if the milestone arrives at $t$: a revised deadline $T^t \ge t$ and payments $R^t_s \ge 0$ for completion at $s$.
\end{enumerate}
Any delivery inconsistent with the assigned route (a milestone under the direct route, or completion with no milestone on record under the staged route) terminates the contract without payment, so the agent works on the assigned route. The revised deadline $T^t$ is unrestricted: whether and by how much the deadline is extended is a result, not an assumption.

\section{Observable Effort with Exogenous Deadlines\label{sec:benchmark}}

Before turning to the contracting problem under agency, we ask how a principal who can \textit{observe} and \textit{contract} on effort deploys the two routes. Since effort can be mandated, no obedience constraint arises and route choice turns on technology alone.

An interesting trade-off appears in the presence of deadlines. Fix an exogenous deadline $T$, extended by $\Delta \ge 0$ if the interim milestone is delivered before $T$.\footnote{Section~\ref{sec:agency} shows that under agency the principal extends, rather than curtails, the deadline upon delivery of the milestone.} The principal faces two effective deadlines: $T$ if no milestone has been delivered, and $T + \Delta$ if one has. Both deadlines are inefficient; whenever \eqref{eq:bigPi} holds, efficiency demands running the project to completion without truncation, and it is this truncation that makes the routes differ. Given $(T,\Delta)$, the principal chooses a route policy $a : [0,T] \to \{0,1\}$ to maximize her expected payoff. Throughout this section staging is technologically innocuous, $\ls = 2\ld$.

\subsection{Deadline and Milestone Effects\label{sec:only}}

To build intuition, we first identify the two forces behind route choice: the \textit{deadline effect} and the \textit{milestone effect}.
To isolate them, compare the two policies that never switch: the \textit{direct-only} policy ($a_t = 1$ for all $t$), under which the agent works on the project as a whole throughout, and the \textit{staged-only} policy ($a_t = 0$ for all $t$), under which he works toward the milestone and then, if delivered, toward completion. The principal's payoff also reflects operating costs, but the probability of completing in time drives the comparison between the two routes.

Under the direct-only policy, a single success is needed by date $T$:
\begin{equation}\label{eq:PD}
	\mathcal{P}^D(T) \equiv \int_0^T \ld e^{-\ld \tau} \, d\tau = 1 - e^{-\ld T} .
\end{equation}
Under the staged-only policy, the milestone must arrive at some date $\tau_m \le T$, and the project must then be completed by the extended deadline $T + \Delta$:
\begin{align}
	\mathcal{P}^S(T,\Delta) \equiv& \int_0^T \left[ \int_{\tau_m}^{T+\Delta} \ls e^{-\ls (\tau - \tau_m)} \, d\tau \right] \ls e^{-\ls \tau_m} \, d\tau_m  \notag \\
    &= 1 - \left( 1 + \ls T e^{-\ls \Delta} \right) e^{-\ls T} .
    \label{eq:PS}
\end{align}
Setting $\Delta = 0$ removes the extension and isolates the technological comparison.

\begin{lem}[Deadline effect]\label{lem:crossing}
	Suppose $\ls > \ld$ and $\Delta = 0$. There exists $\check{T} > 0$ such that $\mathcal{P}^D(T) > \mathcal{P}^S(T,0)$ for all $T < \check{T}$, and $\mathcal{P}^S(T,0) > \mathcal{P}^D(T)$ for all $T > \check{T}$.
\end{lem}

\begin{figure}[t]
	\centering
	\begin{tikzpicture}[x=1.30cm, y=3.10cm]
		
		\fill[black!7, domain=0:0.358, samples=60, smooth]
		plot (\x,{exp(-\x)}) -- plot[domain=0.358:0] (\x,{4*\x*exp(-2*\x)}) -- cycle;
		\fill[black!7, domain=2.154:4.3, samples=60, smooth]
		plot (\x,{exp(-\x)}) -- plot[domain=4.3:2.154] (\x,{4*\x*exp(-2*\x)}) -- cycle;
		
		\draw[dotted, black!55,thick] (1,0) -- (1,1.02);
		
		\draw[->] (0,0) -- (4.6,0) node[right, font=\small] {$t$};
		\draw[->] (0,0) -- (0,1.15);
		\foreach \t in {1,2,3,4} \draw (\t,0) -- (\t,-0.015) node[below, font=\scriptsize] {$\t$};
		\foreach \d/\lab in {0.5/0.5, 1/1.0} \draw (0,\d) -- (-0.06,\d) node[left, font=\scriptsize] {\lab};
		
		\draw[very thick, blue, domain=0:4.5, samples=220, smooth] plot (\x,{exp(-\x)});
		\draw[very thick, dashed, red, domain=0:4.5, samples=220, smooth] plot (\x,{4*\x*exp(-2*\x)});
		
		\draw[very thick, blue] (2.35,0.95) -- (2.80,0.95);
		\node[anchor=west, font=\scriptsize] at (2.85,0.95) {Direct-only};
		\draw[very thick, dashed, red] (2.35,0.80) -- (2.80,0.80);
		\node[anchor=west, font=\scriptsize] at (2.85,0.80) {Staged-only};
		
	\end{tikzpicture}
	\caption{Completion-time densities under equal efficiency ($\ld = 1$, $\ls = 2$)}
	\label{fig:densities}
\end{figure}
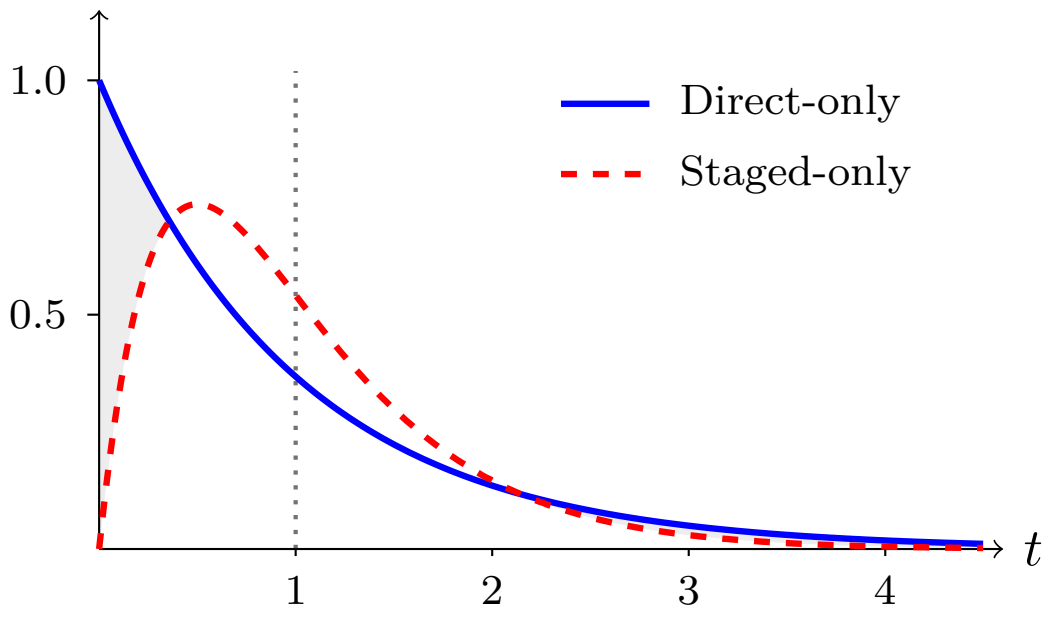

The direct route's advantage is that it requires only one arrival. Over a short horizon the probability of one arrival is first-order in remaining time while the probability of two is second-order, so needing one slow success beats needing two fast ones. The staged route's advantage is that each of its stages is faster, and over a long horizon two fast successes are likelier than one slow one. Figure \ref{fig:densities} shows the two completion-time densities. Under equal efficiency ($\ls = 2\ld$) they share a mean (dotted line), but the direct route places more mass both near zero and in the far tail (shaded), whereas the staged route concentrates around the mean: direct completion time is a mean-preserving spread of staged completion time. A tight deadline rewards dispersion and a generous one rewards concentration. We call this the \textit{deadline effect}.

The extension $\Delta$ confers a second advantage on the staged route, and it is not technological. Since $\mathcal{P}^S(T,\Delta)$ is strictly increasing in $\Delta$ while $\mathcal{P}^D(T)$ does not depend on it, any $\Delta > 0$ tilts the comparison toward staging. Here $\Delta$ is fixed exogenously, so the advantage is simply the additional time the milestone earns; Section~\ref{sec:agency} shows why, once effort is hidden, the principal chooses to reward the milestone this way. We call this the \textit{milestone effect}.

\subsection{Optimality of the One-Switch Policy \label{sec:one-switch}}

The milestone effect favors staging at every date, whereas the deadline effect favors the direct route only when little time remains. Staging is therefore effective when the deadline is distant; the direct route is preferable when the deadline is near, where the deadline effect dominates. This motivates staging first and switching to the direct route as time runs short.

\begin{defn}
	A policy is called a \textit{one-switch policy} if there exists an intermediate deadline $S \in [0,T]$ such that:
	(i) the principal chooses the staged route up to $S$ ($a_t = 0$ for $t \le S$);
	(ii) if the interim milestone is delivered before $S$, she proceeds with the second stage until the extended deadline $T + \Delta$; and
	(iii) if the milestone is not delivered by $S$, she switches to the direct route until the original deadline $T$.
\end{defn}

The two benchmark policies are special cases: the direct-only policy sets $S=0$ and the staged-only policy sets $S=T$.
The following proposition establishes that the optimal policy invariably takes the form of a one-switch policy. We prove this result with a guess-and-verify approach to the principal's dynamic optimization problem.

\begin{prop}[Optimal policy without efficiency loss] \label{prop_benchmark_no_loss}
	Suppose that the two routes are equally efficient ($\ls = 2\ld$). When the principal faces a deadline $T$ and a deadline extension $\Delta$ contingent on milestone delivery, the optimal policy is characterized as follows:
	\begin{enumerate} [(a)]
		\item \textbf{(Long extension)} If $\Delta \ge \bar{\Delta} \equiv (1/\ls) \log [ (2\pi - 1)/(\pi - 1) ]$, the staged-only policy is optimal.
		
		\item \textbf{(Short extension)} If $\Delta < \bar{\Delta}$, set $\hat{T} \equiv 2 ( \bar{\Delta} - \Delta ) > 0$. Then:
		\begin{enumerate}[(i)]
			\item when $T < \hat{T}$, the direct-only policy is optimal;
			\item when $T \ge \hat{T}$, the one-switch policy with the intermediate deadline $S = T - \hat{T}$ is optimal.
		\end{enumerate}
	\end{enumerate}
\end{prop}

\begin{figure}[t]
	\centering
	\begin{subfigure}[t]{.48\textwidth}
		\centering
		\begin{tikzpicture}[x=2.3cm, y=3.3cm]
			\draw[->] (0,0) -- (2.25,0) node[right, font=\small] {$T$};
			\draw[->] (0,0) -- (0,1.12) node[above, font=\small] {Prob};
			\foreach \x in {1,2} \draw (\x,0) -- (\x,-0.02) node[below, font=\scriptsize] {\x};
			\foreach \y in {0.5,1.0} \draw (0,\y) -- (-0.05,\y) node[left, font=\scriptsize] {\y};
			\draw[line width=3pt, green!50, domain=0:2, samples=200, smooth]
			plot (\x, {1 - (1 + 0.270671*\x)*exp(-2*\x)});
			\draw[very thick, blue, domain=0:2, samples=200, smooth] plot (\x, {1 - exp(-\x)});
			\draw[very thick, dashed, red, domain=0:2, samples=200, smooth]
			plot (\x, {1 - (1 + 0.270671*\x)*exp(-2*\x)});
			\draw[line width=3pt, green!50] (0.95,0.30) -- (1.22,0.30);
			\node[right, font=\scriptsize] at (1.22,0.30) {Optimal};
			\draw[very thick, blue] (0.95,0.19) -- (1.22,0.19) node[right, black, font=\scriptsize] {Direct-only};
			\draw[very thick, dashed, red] (0.95,0.08) -- (1.22,0.08) node[right, black, font=\scriptsize] {Staged-only};
		\end{tikzpicture}
		\caption{Long extension ($\Delta = 1 > \bar{\Delta}$)}
		\label{fig_long_extension}
	\end{subfigure}\hfill
	\begin{subfigure}[t]{.48\textwidth}
		\centering
		\begin{tikzpicture}[x=2.3cm, y=3.3cm]
			\draw[->] (0,0) -- (2.25,0) node[right, font=\small] {$T$};
			\draw[->] (0,0) -- (0,1.12) node[above, font=\small] {Prob};
			\foreach \x in {1,2} \draw (\x,0) -- (\x,-0.02) node[below, font=\scriptsize] {\x};
			\foreach \y in {0.5,1.0} \draw (0,\y) -- (-0.05,\y) node[left, font=\scriptsize] {\y};
			\draw[line width=3pt, green!50, domain=0:0.716291, samples=60, smooth]
			plot (\x, {1 - exp(-\x)});
			\draw[line width=3pt, green!50, domain=0.716291:2, samples=200, smooth]
			plot (\x, {1 - (1.637462*(\x - 0.716291) + 2.046835)*exp(-2*\x)});
			\draw[dotted, thick, gray] (0.716291,0) -- (0.716291,0.52);
			\node[below, font=\scriptsize] at (0.716291,0) {$\hat{T}$};
			\draw[very thick, blue, domain=0:2, samples=200, smooth] plot (\x, {1 - exp(-\x)});
			\draw[very thick, dashed, red, domain=0:2, samples=200, smooth]
			plot (\x, {1 - (1 + 1.637462*\x)*exp(-2*\x)});
			\draw[line width=3pt, green!50] (0.95,0.30) -- (1.22,0.30);
			\node[right, font=\scriptsize] at (1.22,0.30) {Optimal};
			\draw[very thick, blue] (0.95,0.19) -- (1.22,0.19) node[right, black, font=\scriptsize] {Direct-only};
			\draw[very thick, dashed, red] (0.95,0.08) -- (1.22,0.08) node[right, black, font=\scriptsize] {Staged-only};
		\end{tikzpicture}
		\caption{Short extension ($\Delta = 0.1 < \bar{\Delta}$)}
		\label{fig_short_extension}
	\end{subfigure}
	\captionsetup{justification=centering}
	\caption{Completion probabilities ($\ls = 2, \ \ld = 1, \ \Pi = 3, \ c = 1$; $\bar{\Delta} \approx 0.46$, $\hat{T} \approx 0.72$)}
	\label{fig_deadline}
\end{figure}
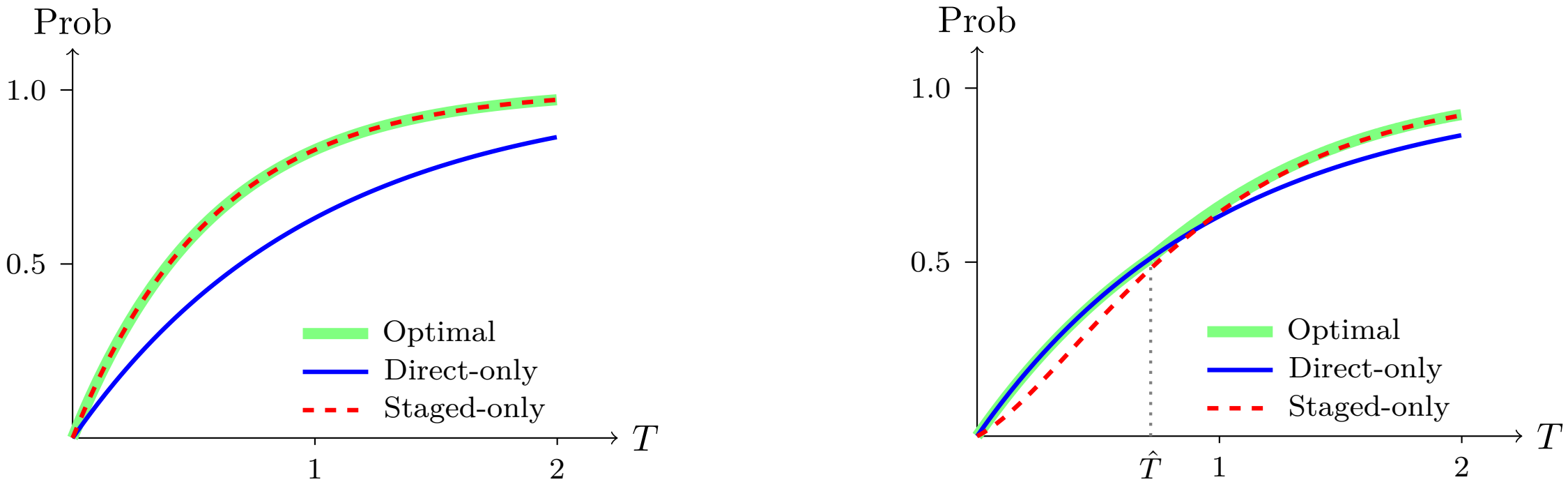

Figure~\ref{fig_deadline} plots completion probabilities against the deadline for the two benchmark policies and for the optimal policy of Proposition~\ref{prop_benchmark_no_loss}. When the extension is long (Panel~\ref{fig_long_extension}), the optimal policy is staged-only, which here also completes with higher probability than direct-only at every $T$. When the extension is short (Panel~\ref{fig_short_extension}), the two benchmarks cross; the optimal policy is direct-only for $T < \hat{T}$ and, for longer deadlines, stages until $\hat{T}$ units remain and then switches to the direct route.

The cutoff $\hat{T}$ is an amount of time remaining, not a fraction of the horizon: the principal stages until $\hat{T}$ units are left, whatever the deadline. It also has a simple form, $\hat{T} = 2 ( \bar{\Delta} - \Delta )$, so it shrinks to zero as the extension approaches $\bar{\Delta}$ and the two cases of Proposition \ref{prop_benchmark_no_loss} meet continuously. Note that the optimum is chosen to maximize surplus rather than completion probability; when the project return is low the principal accepts a lower chance of completion in exchange for a shorter expected run, and the optimal policy then completes less often than staging throughout.

Finally, $\bar{\Delta}$ falls as the project becomes more valuable: since $\pi > 1$ by \eqref{eq:bigPi},
\begin{equation}\label{eq:Deltabar_pi}
	\frac{\partial \bar{\Delta}}{\partial \pi} = -\frac{1}{\ls (2\pi - 1)(\pi - 1)} < 0 .
\end{equation}

Expected surplus is $\Pi$ times the probability of completion minus $c$ times the expected time the project runs. With an extension, the staged route completes more often but also runs longer, because the project continues after a milestone even when the second stage never arrives. A higher $\pi$ makes completion more valuable without changing the cost of time, which favors staging. A shorter extension is then enough to make staging worthwhile at every horizon, so $\bar{\Delta}$ falls.

\section{Agency\label{sec:agency}\label{sec:promised_utility}\label{sec:value_function}\label{sec:proof_thm1}}

We now make effort unobservable, keeping $\ls = 2\ld$: the principal can no longer compel the agent to work and must incentivize him with rewards and deadlines.

As in the tangible-progress case of \cite{green2016breakthroughs-working}, the optimal contract rests on three pillars: (i) the contract carries a finite deadline; (ii) the reward for completing the project declines linearly in calendar time; and (iii) the deadline is extended by exactly $1/\ls$ when the interim milestone is delivered.

What is new relative to \cite{green2016breakthroughs-working} is the choice of route: at each date, the principal assigns the route the agent works on. The central finding is that the optimal contract inherits the \textit{one-switch} structure of Section \ref{sec:benchmark}, staging first and switching to the direct route as the deadline nears. We define this class formally.

\begin{defn}\label{def:one-switch-contract}
	A contract is a \textit{one-switch contract} with final deadline $T$ and intermediate deadline $S \in [0,T]$ if
	\begin{enumerate}[(i)]
		\item the agent is assigned to work on the staged route up to $S$;
		\item if the interim milestone is delivered before $S$, the deadline is extended by $1/\ls$ and the reward for completing the project at $t$ is $R^S_t \equiv \phi \left ( T - t + 2/\ls \right )$;
		\item if the milestone is not delivered by $S$, the direct route is assigned until $T$, and the reward for completing the project at $t$ is $R^D_t \equiv \phi \left ( T - t + 1/\ld \right )$; and
		\item the contract terminates at $T + 1/\ls$ in case (ii) and at $T$ in case (iii).
	\end{enumerate}
	When $S = T$ it is a \textit{staged-only contract}, and when $S = 0$ a \textit{direct-only contract}.
\end{defn}

Writing $R^D_t = \phi(T-t) + \phi/\ld$, the reward buys out the agent's right to divert at rate $\phi$ until the deadline and adds a bonus worth one expected attempt's diversion; $R^S_t$ has the same two parts, measured against the extended deadline. The optimal contract is a one-switch contract, and the project return $\pi = \ld \Pi / c$ decides whether it stages throughout, switches once, or never stages.

\begin{thm}[Optimal contract]\label{thm:opt_contract_no_loss}
	Suppose staging is technologically innocuous ($\ls = 2\ld$), and define
	\begin{equation}\label{eq:pi_thresholds}
		\pi_F \equiv 1 + \dfrac{\phi}{c},
		\qquad
		\pi_D \equiv \dfrac{1}{e} \left [ e + \dfrac{\phi}{c} + \sqrt{ \dfrac{\phi}{c} \left ( e + \dfrac{\phi}{c} \right ) } \right ],
		\qquad
		\pi_S \equiv \dfrac{e-1}{e-2} \approx 2.392 .
	\end{equation}
	Then $\pi_F < \pi_D < \pi_S$, and the optimal contract can be implemented as follows:
	\begin{enumerate}[(a)]
		\item \textbf{(Stage throughout)} when $\pi > \pi_S$, a staged-only contract is optimal; \label{prop:opt_contract_no_loss_staged}
		\item \textbf{(Stage, then switch)} when $\pi_S > \pi > \pi_D$, a one-switch contract is optimal; \label{prop:opt_contract_no_loss_oneswitch}
		\item \textbf{(Never stage)} when $\pi_D > \pi > \pi_F$, a direct-only contract is optimal; and \label{prop:opt_contract_no_loss_direct}
		\item \textbf{(Abandon)} when $\pi < \pi_F$, the project is infeasible. \label{prop:opt_contract_no_loss_infeasible}
	\end{enumerate}
\end{thm}

Two features of \eqref{eq:pi_thresholds} stand out. First, the thresholds depend on the primitives $\ld$, $\ls$, $c$, $\Pi$ and $\phi$ only through the project return $\pi$ and the diversion rate $\phi/c$, and the upper threshold $\pi_S$ is a constant, independent of all primitives.
The same constant appears in \cite{green2016breakthroughs-working}. Their condition (C.2) for the incentive condition to bind everywhere is $\Pi \ge (2c/\ls)(e-1)/(e-2)$, which reduces to $\pi \ge \pi_S$ when staging is technologically innocuous. Above that threshold our contract and theirs coincide (staging throughout, extension by one expected stage); below it they diverge, for reasons taken up in Remark \ref{remark_binding_IC}.
Second, the ordering $\pi_F < \pi_D < \pi_S$ follows from $\phi < c$ (Lemma~\ref{lem:thresholds_noloss}); the proof of the theorem is in Appendix~\ref{OAsec:proof-opt-contract-noloss}.

\paragraph{Why the extension is one expected stage}

We track the agent's \textit{promised utility}, the expected payoff he is owed from a given date onward, and use it as the state variable \citep{spear1987repeated}. Write $u_t$ for promised utility at $t$ before the milestone, and $u^t_M$ for the promise that takes effect if it arrives at $t$. Suppose the direct route is assigned. Working over $[t, t+dt)$ completes the project with probability $\ld \, dt$ and pays $R_t$ but forfeits $u_t$, for an expected gain of $\ld ( R_t - u_t ) \, dt$; shirking pays $\phi \, dt$ and keeps $u_t$. Working is optimal if and only if
\begin{equation}
	R_t \ge u_t + \dfrac{\phi}{\ld} . \tag{IC$_D$} \label{eq:ICD}
\end{equation}
On the staged route the agent is paid not in cash but by a jump in promised utility, from $u_t$ to $u^t_M$, and the milestone arrives at rate $\ls$, so the same comparison gives
\begin{equation}
	u^t_M \ge u_t + \dfrac{\phi}{\ls} . \tag{IC$_S$} \label{eq:ICS}
\end{equation}
Both say: what the agent gets for succeeding must exceed what he already holds by the premium $\phi/\ld$ or $\phi/\ls$, larger on the slower route, where success is rarer.

We \textit{guess} that the constraints bind, and \textit{verify} below that it is indeed optimal for them to do so. The agent is then indifferent between working and shirking at every date, so his promise must run down at exactly the rate he could earn by shirking:
\begin{equation}
	\dot{u}_t = - \phi , \qquad \text{that is,} \qquad u_t = u_0 - \phi t .
	\label{eq:u_declines}
\end{equation}
Therefore, promised utility is a clock: it runs down at the constant rate $\phi$, and the contract ends when it hits zero (the agent's outside option), at $T = u_0 / \phi$. In effect, the principal chooses how long to run the project, and $u_0$ is that length denominated in utils. One unit of promised utility buys $1/\phi$ units of the agent's time.

All three pillars follow. The deadline is finite because a clock started at a finite value runs out; it is not an instrument the principal adds but what promise-keeping leaves behind. Rewards decline linearly because substituting $u_t = \phi(T-t)$ into \eqref{eq:ICD} at equality gives $R^D_t = \phi ( T - t + 1/\ld )$: the agent's outside option is to shirk out the remaining clock, and that shrinks as the deadline nears. And the extension is one expected stage because \eqref{eq:ICS} requires the promise to jump by $\phi/\ls$ on delivery, which at the exchange rate $1/\phi$ is
\begin{equation*}
	t + \dfrac{u^t_M}{\phi} = t + \dfrac{u_t}{\phi} + \dfrac{1}{\ls} = T + \dfrac{1}{\ls} .
\end{equation*}
The extension is independent of $\Pi$ and $c$ because incentive compatibility prices the milestone against the agent's alternative, and the only rates in that comparison are $\ls$ and $\phi$; since $\phi$ is also the exchange rate between utility and time, it cancels. What $\Pi$ and $c$ determine is not the price of a milestone but how much time the principal buys. A more valuable project is run longer, not rewarded more generously per milestone.

\paragraph{Why the project return decides the form}

Suppose, as guessed, that the incentive conditions bind. For a given promised utility $u$, whatever the routes, the contract runs for $u/\phi$, extends the deadline by $1/\ls$ on milestone delivery, and gives the agent exactly $u$. The principal's payoff is therefore the surplus the contract generates net of $u$, and route choice only affects the surplus. The next proposition confirms the guess: the principal cannot gain by leaving an incentive condition slack.

\begin{prop}[Value function]\label{prop:value_function_no_loss}
	Let $\mathcal{W}^*(T,\Delta)$ denote the optimal expected surplus in the benchmark of Section \ref{sec:benchmark} with deadline $T$ and extension $\Delta$, and let $\mathcal{V}(u)$ be the most the principal can earn while delivering the agent exactly $u$. Then $\mathcal{V}$ is strictly concave, incentive conditions bind at every $u$, and
	\begin{equation}
		\mathcal{V}(u) = \mathcal{W}^* \left ( \dfrac{u}{\phi} , \dfrac{1}{\ls} \right ) - u .	\label{eq:value_function}
	\end{equation}
\end{prop}

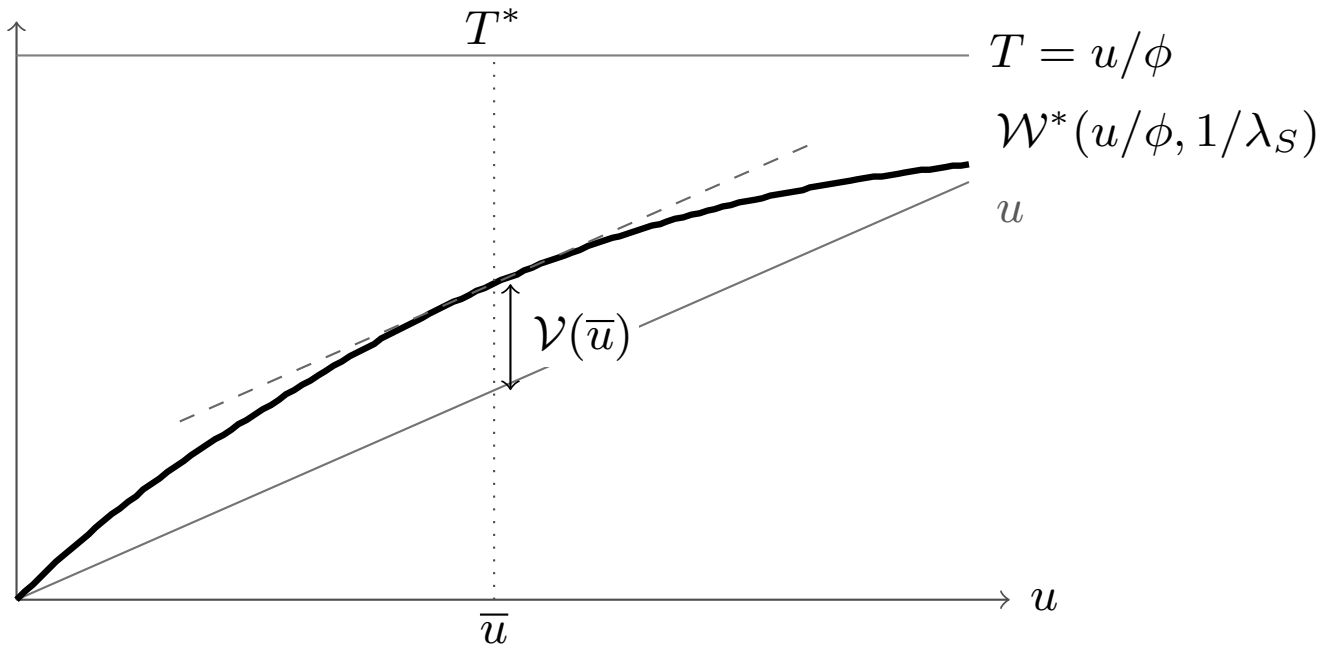
\begin{figure}[t]
	\centering
    \hspace{50pt}
	\begin{tikzpicture}[scale=.9]
		\draw[->,black!70] (0,0) -- (7.30,0) node[right,font=\footnotesize,black] {$u$};
		\draw[->,black!70] (0,0) -- (0,4.25);
		\draw[black!50] (0,4.00) -- (7.00,4.00) node[right,font=\footnotesize,black] {$T=u/\phi$};
		\draw[black!55,thin] (0,0) -- (7.00,3.07);
		\draw[very thick] plot coordinates{(0.00,0.00)(0.06,0.06)(0.12,0.11)(0.18,0.17)(0.23,0.22)(0.29,0.28)(0.35,0.33)(0.41,0.38)(0.47,0.43)(0.53,0.48)(0.58,0.53)(0.64,0.58)(0.70,0.63)(0.76,0.67)(0.82,0.72)(0.88,0.76)(0.93,0.81)(0.99,0.85)(1.05,0.89)(1.11,0.94)(1.17,0.98)(1.23,1.02)(1.28,1.06)(1.34,1.10)(1.40,1.14)(1.46,1.18)(1.52,1.21)(1.58,1.25)(1.63,1.29)(1.69,1.32)(1.75,1.36)(1.81,1.40)(1.87,1.43)(1.93,1.47)(1.98,1.51)(2.04,1.54)(2.10,1.58)(2.16,1.61)(2.22,1.65)(2.27,1.68)(2.33,1.72)(2.39,1.75)(2.45,1.79)(2.51,1.82)(2.57,1.85)(2.63,1.88)(2.68,1.92)(2.74,1.95)(2.80,1.98)(2.86,2.01)(2.92,2.04)(2.98,2.07)(3.03,2.10)(3.09,2.13)(3.15,2.16)(3.21,2.19)(3.27,2.21)(3.33,2.24)(3.38,2.27)(3.44,2.29)(3.50,2.32)(3.56,2.35)(3.62,2.37)(3.68,2.39)(3.73,2.42)(3.79,2.44)(3.85,2.47)(3.91,2.49)(3.97,2.51)(4.03,2.53)(4.08,2.55)(4.14,2.57)(4.20,2.60)(4.26,2.62)(4.32,2.64)(4.38,2.66)(4.43,2.67)(4.49,2.69)(4.55,2.71)(4.61,2.73)(4.67,2.75)(4.73,2.76)(4.78,2.78)(4.84,2.80)(4.90,2.81)(4.96,2.83)(5.02,2.84)(5.08,2.86)(5.13,2.87)(5.19,2.89)(5.25,2.90)(5.31,2.92)(5.37,2.93)(5.43,2.94)(5.48,2.95)(5.54,2.97)(5.60,2.98)(5.66,2.99)(5.72,3.00)(5.78,3.01)(5.83,3.03)(5.89,3.04)(5.95,3.05)(6.01,3.06)(6.07,3.07)(6.13,3.08)(6.18,3.09)(6.24,3.10)(6.30,3.11)(6.36,3.11)(6.42,3.12)(6.48,3.13)(6.53,3.14)(6.59,3.15)(6.65,3.16)(6.71,3.16)(6.77,3.17)(6.83,3.18)(6.88,3.19)(6.94,3.19)(7.00,3.20)};
		\draw[black!60,dashed,thin] (1.20,1.31) -- (5.82,3.34);
		\draw[dotted,black!70] (3.51,0) -- (3.51,4.00);
		\draw[<->,thin] (3.63,1.54) -- (3.63,2.32) node[midway,right=3pt,font=\footnotesize,fill=white,inner sep=1pt] {$\mathcal{V}(\overline{u})$};
		\node[font=\footnotesize,anchor=west] at (7.05,3.42) {$\mathcal{W}^*(u/\phi,1/\ls)$};
		\node[font=\footnotesize,black!65,anchor=west] at (7.05,2.85) {$u$};
		\node[below,font=\footnotesize,inner sep=2pt] at (3.51,0) {$\overline{u}$};
		\node[above,font=\footnotesize,inner sep=2pt] at (3.51,4.00) {$T^*$};
	\end{tikzpicture}
	\caption{Surplus, promised utility and value function}
	\label{fig:time_budget}
\end{figure}

Figure~\ref{fig:time_budget} illustrates \eqref{eq:value_function}. A promise $u$ buys the deadline $T=u/\phi$, and the project run for that long generates the surplus $\mathcal{W}^*$. The principal's value $\mathcal{V}(u)$ is the vertical gap between this surplus and the agent's rent~$u$.

Moral hazard does not change what the routes are good for. It changes the terms on which the principal buys time, and fixes the extension at $1/\ls$. This is what makes the project return decisive. Proposition \ref{prop_benchmark_no_loss} said that the form of the policy turns on how the available extension compares with the cutoff $\bar{\Delta}$. Here the available extension is not a free parameter (it is $1/\ls$), so the comparison is between $1/\ls$ and $\bar{\Delta}$, and by \eqref{eq:Deltabar_pi} the cutoff $\bar{\Delta}$ falls as the project return rises. A more valuable project therefore needs less runway to justify staging, while the runway on offer stays put. Setting $\bar{\Delta} = 1/\ls$ gives
\begin{equation*}
	\dfrac{1}{\ls} \log \left [ \dfrac{2\pi - 1}{\pi - 1} \right ] = \dfrac{1}{\ls}
	\qquad \Longleftrightarrow \qquad
	\pi = \dfrac{e-1}{e-2} = \pi_S .
\end{equation*}
The arrival rate appears on both sides and cancels, which is why $\pi_S$ is a constant rather than a function of the primitives. Above it the extension always suffices, the staged region is everything, and a staged-only contract is optimal (Theorem~\ref{thm:opt_contract_no_loss}(a)).

\paragraph{How long a deadline}

Below $\pi_S$ the staged region stops before the deadline, and the forms differ in how much time she buys. As $\mathcal{V}$ is strictly concave, the problem
\begin{equation}
	\overline{u} \equiv \argmax_{u \ge 0} \, \mathcal{V}(u) \tag{MP} \label{eq_max_val}
\end{equation}
has a unique solution and the deadline is $\overline{u}/\phi$. Extending by one instant costs the rent needed to keep the agent working over it, which by \eqref{eq:u_declines} is $\phi$ per unit of time whatever the state of the project: the cost of time is linear. The benefit is the added chance of completing in that instant, and it falls as the deadline lengthens, since a project still unfinished at a distant date is one on which arrivals have repeatedly failed to materialize. A linear cost against a diminishing benefit gives an interior optimum. In Figure~\ref{fig:time_budget}, $\overline{u}$ is where the surplus curve is parallel to the rent line: one more unit of time adds exactly its rent~$\phi$ to the surplus.

\begin{figure}[t]
	\centering
	\begin{subfigure}[b]{.32\textwidth}
		\centering
		\begin{tikzpicture}
			\fill[blue!6] (0,-0.05) rectangle (2.446,2.85);
			\fill[red!6] (2.446,-0.05) rectangle (3.72,2.85);
			\draw[->,black!55] (0,1.160) -- (3.94,1.160) node[right,font=\scriptsize,black,inner sep=1.5pt] {$u$};
			\draw[->,black!55] (0,-0.05) -- (0,3.11) node[right,font=\scriptsize,black,inner sep=1.5pt] {$\mathcal{V}(u)$};
			\draw[dashed,black!55] (2.446,-0.05) -- (2.446,2.85);
			\node[below,font=\scriptsize,inner sep=2pt] at (2.446,1.160) {$\hat{u}_1$};
			\draw[dotted,black!70] (1.412,-0.05) -- (1.412,2.642);
			\node[below,font=\scriptsize,inner sep=2pt] at (1.412,1.160) {$\overline{u}$};
			\draw[very thick] plot coordinates {(0.000,1.160)(0.010,1.183)(0.021,1.205)(0.031,1.227)(0.041,1.249)(0.052,1.271)(0.062,1.292)(0.072,1.313)(0.083,1.335)(0.093,1.356)(0.103,1.376)(0.114,1.397)(0.124,1.417)(0.134,1.438)(0.145,1.458)(0.155,1.478)(0.165,1.497)(0.176,1.517)(0.186,1.536)(0.196,1.555)(0.207,1.574)(0.217,1.593)(0.227,1.612)(0.238,1.630)(0.248,1.648)(0.258,1.667)(0.269,1.684)(0.279,1.702)(0.289,1.720)(0.300,1.737)(0.310,1.754)(0.320,1.771)(0.331,1.788)(0.341,1.805)(0.351,1.822)(0.362,1.838)(0.372,1.854)(0.382,1.870)(0.393,1.886)(0.403,1.902)(0.413,1.917)(0.424,1.932)(0.434,1.948)(0.444,1.963)(0.455,1.977)(0.465,1.992)(0.475,2.006)(0.486,2.021)(0.496,2.035)(0.506,2.049)(0.517,2.063)(0.527,2.076)(0.537,2.090)(0.548,2.103)(0.558,2.116)(0.568,2.129)(0.579,2.142)(0.589,2.154)(0.599,2.167)(0.610,2.179)(0.620,2.191)(0.630,2.203)(0.641,2.215)(0.651,2.226)(0.661,2.238)(0.672,2.249)(0.682,2.260)(0.692,2.271)(0.703,2.282)(0.713,2.293)(0.723,2.303)(0.734,2.313)(0.744,2.323)(0.754,2.333)(0.765,2.343)(0.775,2.353)(0.785,2.362)(0.796,2.372)(0.806,2.381)(0.816,2.390)(0.827,2.398)(0.837,2.407)(0.847,2.416)(0.858,2.424)(0.868,2.432)(0.878,2.440)(0.889,2.448)(0.899,2.456)(0.909,2.463)(0.920,2.471)(0.930,2.478)(0.940,2.485)(0.951,2.492)(0.961,2.499)(0.971,2.505)(0.982,2.512)(0.992,2.518)(1.002,2.524)(1.013,2.530)(1.023,2.536)(1.033,2.541)(1.044,2.547)(1.054,2.552)(1.064,2.557)(1.075,2.562)(1.085,2.567)(1.095,2.572)(1.106,2.576)(1.116,2.581)(1.126,2.585)(1.137,2.589)(1.147,2.593)(1.157,2.597)(1.168,2.601)(1.178,2.604)(1.188,2.607)(1.199,2.611)(1.209,2.614)(1.219,2.616)(1.230,2.619)(1.240,2.622)(1.250,2.624)(1.261,2.626)(1.271,2.629)(1.281,2.630)(1.292,2.632)(1.302,2.634)(1.312,2.635)(1.323,2.637)(1.333,2.638)(1.343,2.639)(1.354,2.640)(1.364,2.641)(1.374,2.641)(1.385,2.642)(1.395,2.642)(1.405,2.642)(1.416,2.642)(1.426,2.642)(1.436,2.642)(1.447,2.642)(1.457,2.641)(1.467,2.640)(1.478,2.640)(1.488,2.639)(1.498,2.637)(1.509,2.636)(1.519,2.635)(1.529,2.633)(1.540,2.632)(1.550,2.630)(1.560,2.628)(1.571,2.626)(1.581,2.623)(1.591,2.621)(1.602,2.618)(1.612,2.616)(1.622,2.613)(1.633,2.610)(1.643,2.606)(1.653,2.603)(1.664,2.600)(1.674,2.596)(1.684,2.593)(1.695,2.589)(1.705,2.585)(1.715,2.581)(1.726,2.576)(1.736,2.572)(1.746,2.567)(1.757,2.563)(1.767,2.558)(1.777,2.553)(1.788,2.548)(1.798,2.542)(1.808,2.537)(1.819,2.532)(1.829,2.526)(1.839,2.520)(1.850,2.514)(1.860,2.508)(1.870,2.502)(1.881,2.496)(1.891,2.489)(1.901,2.482)(1.912,2.476)(1.922,2.469)(1.932,2.462)(1.943,2.455)(1.953,2.447)(1.963,2.440)(1.974,2.432)(1.984,2.425)(1.994,2.417)(2.005,2.409)(2.015,2.401)(2.025,2.392)(2.036,2.384)(2.046,2.376)(2.056,2.367)(2.067,2.358)(2.077,2.349)(2.087,2.340)(2.098,2.331)(2.108,2.322)(2.118,2.312)(2.129,2.303)(2.139,2.293)(2.149,2.283)(2.160,2.273)(2.170,2.263)(2.180,2.253)(2.191,2.243)(2.201,2.232)(2.211,2.222)(2.222,2.211)(2.232,2.200)(2.242,2.189)(2.253,2.178)(2.263,2.167)(2.273,2.155)(2.284,2.144)(2.294,2.132)(2.304,2.120)(2.315,2.108)(2.325,2.096)(2.335,2.084)(2.346,2.072)(2.356,2.060)(2.366,2.047)(2.377,2.034)(2.387,2.022)(2.397,2.009)(2.408,1.996)(2.418,1.983)(2.428,1.969)(2.439,1.956)(2.449,1.942)(2.459,1.929)(2.470,1.915)(2.480,1.902)(2.490,1.888)(2.501,1.875)(2.511,1.861)(2.521,1.847)(2.532,1.834)(2.542,1.820)(2.552,1.807)(2.563,1.793)(2.573,1.779)(2.583,1.766)(2.594,1.752)(2.604,1.739)(2.614,1.725)(2.625,1.711)(2.635,1.698)(2.645,1.684)(2.656,1.670)(2.666,1.656)(2.676,1.643)(2.687,1.629)(2.697,1.615)(2.707,1.601)(2.718,1.587)(2.728,1.574)(2.738,1.560)(2.749,1.546)(2.759,1.532)(2.769,1.518)(2.780,1.504)(2.790,1.490)(2.800,1.476)(2.811,1.462)(2.821,1.448)(2.831,1.434)(2.842,1.420)(2.852,1.406)(2.862,1.392)(2.873,1.378)(2.883,1.363)(2.893,1.349)(2.904,1.335)(2.914,1.321)(2.924,1.306)(2.935,1.292)(2.945,1.277)(2.955,1.263)(2.966,1.249)(2.976,1.234)(2.986,1.219)(2.997,1.205)(3.007,1.190)(3.017,1.176)(3.028,1.161)(3.038,1.146)(3.048,1.132)(3.059,1.117)(3.069,1.102)(3.079,1.087)(3.090,1.072)(3.100,1.057)(3.110,1.042)(3.121,1.027)(3.131,1.012)(3.141,0.997)(3.152,0.982)(3.162,0.966)(3.172,0.951)(3.183,0.936)(3.193,0.921)(3.203,0.905)(3.214,0.890)(3.224,0.874)(3.234,0.859)(3.245,0.843)(3.255,0.827)(3.265,0.812)(3.276,0.796)(3.286,0.780)(3.296,0.764)(3.307,0.748)(3.317,0.732)(3.327,0.716)(3.338,0.700)(3.348,0.684)(3.358,0.668)(3.369,0.652)(3.379,0.636)(3.389,0.619)(3.400,0.603)(3.410,0.587)(3.420,0.570)(3.431,0.553)(3.441,0.537)(3.451,0.520)(3.462,0.504)(3.472,0.487)(3.482,0.470)(3.493,0.453)(3.503,0.436)(3.513,0.419)(3.524,0.402)(3.534,0.385)(3.544,0.368)(3.555,0.350)(3.565,0.333)(3.575,0.316)(3.586,0.298)(3.596,0.281)(3.606,0.263)(3.617,0.246)(3.627,0.228)(3.637,0.210)(3.648,0.192)(3.658,0.174)(3.668,0.156)(3.679,0.138)(3.689,0.120)(3.699,0.102)(3.710,0.084)(3.720,0.066)};
			\node[font=\scriptsize,blue!65!black] at (1.00,0.40) {Direct};
			\node[font=\scriptsize,red!65!black] at (3.00,0.40) {Staged};
		\end{tikzpicture}
		\caption{Low $\pi$: never stage}
		\label{fig:V_low_pi}
	\end{subfigure}
	\hfill
	\begin{subfigure}[b]{.32\textwidth}
		\centering
		\begin{tikzpicture}
			\fill[blue!6] (0,-0.05) rectangle (0.891,2.85);
			\fill[red!6] (0.891,-0.05) rectangle (3.72,2.85);
			\draw[->,black!55] (0,1.111) -- (3.94,1.111) node[right,font=\scriptsize,black,inner sep=1.5pt] {$u$};
			\draw[->,black!55] (0,-0.05) -- (0,3.11) node[right,font=\scriptsize,black,inner sep=1.5pt] {$\mathcal{V}(u)$};
			\draw[dashed,black!55] (0.891,-0.05) -- (0.891,2.85);
			\node[below,font=\scriptsize,inner sep=2pt] at (0.891,1.111) {$\hat{u}_1$};
			\draw[dotted,black!70] (1.686,-0.05) -- (1.686,2.636);
			\node[below,font=\scriptsize,inner sep=2pt] at (1.686,1.111) {$\overline{u}$};
			\draw[very thick] plot coordinates {(0.000,1.111)(0.010,1.135)(0.021,1.159)(0.031,1.183)(0.041,1.207)(0.052,1.231)(0.062,1.254)(0.072,1.277)(0.083,1.299)(0.093,1.322)(0.103,1.344)(0.114,1.366)(0.124,1.388)(0.134,1.409)(0.145,1.430)(0.155,1.451)(0.165,1.472)(0.176,1.492)(0.186,1.513)(0.196,1.533)(0.207,1.552)(0.217,1.572)(0.227,1.591)(0.238,1.610)(0.248,1.629)(0.258,1.648)(0.269,1.666)(0.279,1.684)(0.289,1.702)(0.300,1.720)(0.310,1.737)(0.320,1.754)(0.331,1.771)(0.341,1.788)(0.351,1.804)(0.362,1.821)(0.372,1.837)(0.382,1.852)(0.393,1.868)(0.403,1.883)(0.413,1.899)(0.424,1.913)(0.434,1.928)(0.444,1.943)(0.455,1.957)(0.465,1.971)(0.475,1.985)(0.486,1.998)(0.496,2.012)(0.506,2.025)(0.517,2.038)(0.527,2.050)(0.537,2.063)(0.548,2.075)(0.558,2.087)(0.568,2.099)(0.579,2.111)(0.589,2.122)(0.599,2.134)(0.610,2.145)(0.620,2.155)(0.630,2.166)(0.641,2.176)(0.651,2.187)(0.661,2.197)(0.672,2.206)(0.682,2.216)(0.692,2.225)(0.703,2.235)(0.713,2.244)(0.723,2.252)(0.734,2.261)(0.744,2.269)(0.754,2.277)(0.765,2.285)(0.775,2.293)(0.785,2.301)(0.796,2.308)(0.806,2.315)(0.816,2.322)(0.827,2.329)(0.837,2.336)(0.847,2.342)(0.858,2.348)(0.868,2.354)(0.878,2.360)(0.889,2.366)(0.899,2.371)(0.909,2.377)(0.920,2.382)(0.930,2.388)(0.940,2.393)(0.951,2.399)(0.961,2.404)(0.971,2.410)(0.982,2.415)(0.992,2.421)(1.002,2.426)(1.013,2.431)(1.023,2.437)(1.033,2.442)(1.044,2.447)(1.054,2.452)(1.064,2.458)(1.075,2.463)(1.085,2.468)(1.095,2.473)(1.106,2.478)(1.116,2.483)(1.126,2.488)(1.137,2.493)(1.147,2.497)(1.157,2.502)(1.168,2.507)(1.178,2.511)(1.188,2.516)(1.199,2.521)(1.209,2.525)(1.219,2.529)(1.230,2.534)(1.240,2.538)(1.250,2.542)(1.261,2.546)(1.271,2.550)(1.281,2.554)(1.292,2.558)(1.302,2.562)(1.312,2.566)(1.323,2.569)(1.333,2.573)(1.343,2.576)(1.354,2.580)(1.364,2.583)(1.374,2.586)(1.385,2.589)(1.395,2.593)(1.405,2.595)(1.416,2.598)(1.426,2.601)(1.436,2.604)(1.447,2.606)(1.457,2.609)(1.467,2.611)(1.478,2.613)(1.488,2.616)(1.498,2.618)(1.509,2.620)(1.519,2.622)(1.529,2.623)(1.540,2.625)(1.550,2.626)(1.560,2.628)(1.571,2.629)(1.581,2.630)(1.591,2.632)(1.602,2.633)(1.612,2.633)(1.622,2.634)(1.633,2.635)(1.643,2.635)(1.653,2.636)(1.664,2.636)(1.674,2.636)(1.684,2.636)(1.695,2.636)(1.705,2.636)(1.715,2.636)(1.726,2.636)(1.736,2.635)(1.746,2.634)(1.757,2.634)(1.767,2.633)(1.777,2.632)(1.788,2.630)(1.798,2.629)(1.808,2.628)(1.819,2.626)(1.829,2.625)(1.839,2.623)(1.850,2.621)(1.860,2.619)(1.870,2.617)(1.881,2.614)(1.891,2.612)(1.901,2.609)(1.912,2.607)(1.922,2.604)(1.932,2.601)(1.943,2.598)(1.953,2.595)(1.963,2.591)(1.974,2.588)(1.984,2.584)(1.994,2.581)(2.005,2.577)(2.015,2.573)(2.025,2.569)(2.036,2.564)(2.046,2.560)(2.056,2.555)(2.067,2.551)(2.077,2.546)(2.087,2.541)(2.098,2.536)(2.108,2.530)(2.118,2.525)(2.129,2.520)(2.139,2.514)(2.149,2.508)(2.160,2.502)(2.170,2.496)(2.180,2.490)(2.191,2.484)(2.201,2.477)(2.211,2.471)(2.222,2.464)(2.232,2.457)(2.242,2.450)(2.253,2.443)(2.263,2.435)(2.273,2.428)(2.284,2.420)(2.294,2.413)(2.304,2.405)(2.315,2.397)(2.325,2.389)(2.335,2.380)(2.346,2.372)(2.356,2.363)(2.366,2.355)(2.377,2.346)(2.387,2.337)(2.397,2.328)(2.408,2.318)(2.418,2.309)(2.428,2.299)(2.439,2.290)(2.449,2.280)(2.459,2.270)(2.470,2.260)(2.480,2.250)(2.490,2.239)(2.501,2.229)(2.511,2.218)(2.521,2.207)(2.532,2.196)(2.542,2.185)(2.552,2.174)(2.563,2.163)(2.573,2.151)(2.583,2.140)(2.594,2.128)(2.604,2.116)(2.614,2.104)(2.625,2.092)(2.635,2.079)(2.645,2.067)(2.656,2.054)(2.666,2.042)(2.676,2.029)(2.687,2.016)(2.697,2.003)(2.707,1.989)(2.718,1.976)(2.728,1.962)(2.738,1.949)(2.749,1.935)(2.759,1.921)(2.769,1.907)(2.780,1.892)(2.790,1.878)(2.800,1.864)(2.811,1.849)(2.821,1.834)(2.831,1.819)(2.842,1.804)(2.852,1.789)(2.862,1.774)(2.873,1.758)(2.883,1.743)(2.893,1.727)(2.904,1.711)(2.914,1.695)(2.924,1.679)(2.935,1.663)(2.945,1.646)(2.955,1.630)(2.966,1.613)(2.976,1.596)(2.986,1.580)(2.997,1.563)(3.007,1.545)(3.017,1.528)(3.028,1.511)(3.038,1.493)(3.048,1.475)(3.059,1.458)(3.069,1.440)(3.079,1.422)(3.090,1.403)(3.100,1.385)(3.110,1.367)(3.121,1.348)(3.131,1.329)(3.141,1.310)(3.152,1.291)(3.162,1.272)(3.172,1.253)(3.183,1.234)(3.193,1.214)(3.203,1.195)(3.214,1.175)(3.224,1.155)(3.234,1.135)(3.245,1.115)(3.255,1.095)(3.265,1.075)(3.276,1.054)(3.286,1.034)(3.296,1.013)(3.307,0.992)(3.317,0.971)(3.327,0.950)(3.338,0.929)(3.348,0.908)(3.358,0.886)(3.369,0.865)(3.379,0.843)(3.389,0.821)(3.400,0.799)(3.410,0.777)(3.420,0.755)(3.431,0.733)(3.441,0.710)(3.451,0.688)(3.462,0.665)(3.472,0.643)(3.482,0.620)(3.493,0.597)(3.503,0.574)(3.513,0.550)(3.524,0.527)(3.534,0.504)(3.544,0.480)(3.555,0.456)(3.565,0.433)(3.575,0.409)(3.586,0.385)(3.596,0.361)(3.606,0.337)(3.617,0.312)(3.627,0.288)(3.637,0.263)(3.648,0.239)(3.658,0.214)(3.668,0.189)(3.679,0.164)(3.689,0.139)(3.699,0.114)(3.710,0.088)(3.720,0.063)};
			\node[font=\scriptsize,blue!65!black,rotate=90] at (0.40,1.10) {Direct};
			\node[font=\scriptsize,red!65!black] at (2.45,0.40) {Staged};
		\end{tikzpicture}
		\caption{Intermediate $\pi$: one switch}
		\label{fig:V_int_pi}
	\end{subfigure}
	\hfill
	\begin{subfigure}[b]{.32\textwidth}
		\centering
		\begin{tikzpicture}
			\fill[red!6] (0,-0.05) rectangle (3.72,2.85);
			\draw[->,black!55] (0,0.165) -- (3.94,0.165) node[right,font=\scriptsize,black,inner sep=1.5pt] {$u$};
			\draw[->,black!55] (0,-0.05) -- (0,3.11) node[right,font=\scriptsize,black,inner sep=1.5pt] {$\mathcal{V}(u)$};
			\node[below right,font=\scriptsize,inner sep=1.5pt] at (0,0.165) {$0=\hat{u}_1$};
			\draw[dotted,black!70] (1.677,-0.05) -- (1.677,2.520);
			\node[below,font=\scriptsize,inner sep=2pt] at (1.677,0.165) {$\overline{u}$};
			\draw[very thick] plot coordinates {(0.000,0.165)(0.010,0.194)(0.021,0.223)(0.031,0.252)(0.041,0.281)(0.052,0.310)(0.062,0.339)(0.072,0.368)(0.083,0.397)(0.093,0.426)(0.103,0.454)(0.114,0.483)(0.124,0.511)(0.134,0.540)(0.145,0.568)(0.155,0.596)(0.165,0.624)(0.176,0.652)(0.186,0.679)(0.196,0.707)(0.207,0.734)(0.217,0.761)(0.227,0.788)(0.238,0.815)(0.248,0.842)(0.258,0.868)(0.269,0.894)(0.279,0.920)(0.289,0.946)(0.300,0.972)(0.310,0.998)(0.320,1.023)(0.331,1.048)(0.341,1.073)(0.351,1.098)(0.362,1.122)(0.372,1.147)(0.382,1.171)(0.393,1.195)(0.403,1.219)(0.413,1.242)(0.424,1.265)(0.434,1.288)(0.444,1.311)(0.455,1.334)(0.465,1.356)(0.475,1.378)(0.486,1.400)(0.496,1.422)(0.506,1.444)(0.517,1.465)(0.527,1.486)(0.537,1.507)(0.548,1.527)(0.558,1.548)(0.568,1.568)(0.579,1.588)(0.589,1.607)(0.599,1.627)(0.610,1.646)(0.620,1.665)(0.630,1.683)(0.641,1.702)(0.651,1.720)(0.661,1.738)(0.672,1.756)(0.682,1.773)(0.692,1.791)(0.703,1.808)(0.713,1.825)(0.723,1.841)(0.734,1.858)(0.744,1.874)(0.754,1.890)(0.765,1.905)(0.775,1.921)(0.785,1.936)(0.796,1.951)(0.806,1.966)(0.816,1.981)(0.827,1.995)(0.837,2.009)(0.847,2.023)(0.858,2.037)(0.868,2.050)(0.878,2.063)(0.889,2.076)(0.899,2.089)(0.909,2.102)(0.920,2.114)(0.930,2.126)(0.940,2.138)(0.951,2.150)(0.961,2.162)(0.971,2.173)(0.982,2.184)(0.992,2.195)(1.002,2.206)(1.013,2.216)(1.023,2.226)(1.033,2.236)(1.044,2.246)(1.054,2.256)(1.064,2.265)(1.075,2.275)(1.085,2.284)(1.095,2.293)(1.106,2.301)(1.116,2.310)(1.126,2.318)(1.137,2.326)(1.147,2.334)(1.157,2.342)(1.168,2.349)(1.178,2.357)(1.188,2.364)(1.199,2.371)(1.209,2.378)(1.219,2.385)(1.230,2.391)(1.240,2.397)(1.250,2.403)(1.261,2.409)(1.271,2.415)(1.281,2.421)(1.292,2.426)(1.302,2.431)(1.312,2.437)(1.323,2.441)(1.333,2.446)(1.343,2.451)(1.354,2.455)(1.364,2.460)(1.374,2.464)(1.385,2.468)(1.395,2.471)(1.405,2.475)(1.416,2.479)(1.426,2.482)(1.436,2.485)(1.447,2.488)(1.457,2.491)(1.467,2.494)(1.478,2.497)(1.488,2.499)(1.498,2.501)(1.509,2.503)(1.519,2.506)(1.529,2.507)(1.540,2.509)(1.550,2.511)(1.560,2.512)(1.571,2.514)(1.581,2.515)(1.591,2.516)(1.602,2.517)(1.612,2.518)(1.622,2.519)(1.633,2.519)(1.643,2.520)(1.653,2.520)(1.664,2.520)(1.674,2.520)(1.684,2.520)(1.695,2.520)(1.705,2.520)(1.715,2.519)(1.726,2.519)(1.736,2.518)(1.746,2.518)(1.757,2.517)(1.767,2.516)(1.777,2.515)(1.788,2.514)(1.798,2.512)(1.808,2.511)(1.819,2.509)(1.829,2.508)(1.839,2.506)(1.850,2.504)(1.860,2.503)(1.870,2.501)(1.881,2.498)(1.891,2.496)(1.901,2.494)(1.912,2.492)(1.922,2.489)(1.932,2.487)(1.943,2.484)(1.953,2.481)(1.963,2.478)(1.974,2.475)(1.984,2.472)(1.994,2.469)(2.005,2.466)(2.015,2.463)(2.025,2.459)(2.036,2.456)(2.046,2.452)(2.056,2.449)(2.067,2.445)(2.077,2.441)(2.087,2.437)(2.098,2.433)(2.108,2.429)(2.118,2.425)(2.129,2.421)(2.139,2.417)(2.149,2.412)(2.160,2.408)(2.170,2.404)(2.180,2.399)(2.191,2.394)(2.201,2.390)(2.211,2.385)(2.222,2.380)(2.232,2.375)(2.242,2.370)(2.253,2.365)(2.263,2.360)(2.273,2.355)(2.284,2.350)(2.294,2.345)(2.304,2.339)(2.315,2.334)(2.325,2.328)(2.335,2.323)(2.346,2.317)(2.356,2.312)(2.366,2.306)(2.377,2.300)(2.387,2.294)(2.397,2.288)(2.408,2.282)(2.418,2.276)(2.428,2.270)(2.439,2.264)(2.449,2.258)(2.459,2.252)(2.470,2.246)(2.480,2.239)(2.490,2.233)(2.501,2.227)(2.511,2.220)(2.521,2.214)(2.532,2.207)(2.542,2.200)(2.552,2.194)(2.563,2.187)(2.573,2.180)(2.583,2.173)(2.594,2.167)(2.604,2.160)(2.614,2.153)(2.625,2.146)(2.635,2.139)(2.645,2.132)(2.656,2.125)(2.666,2.117)(2.676,2.110)(2.687,2.103)(2.697,2.096)(2.707,2.088)(2.718,2.081)(2.728,2.074)(2.738,2.066)(2.749,2.059)(2.759,2.051)(2.769,2.044)(2.780,2.036)(2.790,2.029)(2.800,2.021)(2.811,2.013)(2.821,2.006)(2.831,1.998)(2.842,1.990)(2.852,1.982)(2.862,1.974)(2.873,1.967)(2.883,1.959)(2.893,1.951)(2.904,1.943)(2.914,1.935)(2.924,1.927)(2.935,1.919)(2.945,1.911)(2.955,1.902)(2.966,1.894)(2.976,1.886)(2.986,1.878)(2.997,1.870)(3.007,1.861)(3.017,1.853)(3.028,1.845)(3.038,1.836)(3.048,1.828)(3.059,1.820)(3.069,1.811)(3.079,1.803)(3.090,1.794)(3.100,1.786)(3.110,1.777)(3.121,1.769)(3.131,1.760)(3.141,1.752)(3.152,1.743)(3.162,1.734)(3.172,1.726)(3.183,1.717)(3.193,1.708)(3.203,1.699)(3.214,1.691)(3.224,1.682)(3.234,1.673)(3.245,1.664)(3.255,1.655)(3.265,1.647)(3.276,1.638)(3.286,1.629)(3.296,1.620)(3.307,1.611)(3.317,1.602)(3.327,1.593)(3.338,1.584)(3.348,1.575)(3.358,1.566)(3.369,1.557)(3.379,1.548)(3.389,1.539)(3.400,1.530)(3.410,1.521)(3.420,1.512)(3.431,1.502)(3.441,1.493)(3.451,1.484)(3.462,1.475)(3.472,1.466)(3.482,1.456)(3.493,1.447)(3.503,1.438)(3.513,1.429)(3.524,1.419)(3.534,1.410)(3.544,1.401)(3.555,1.391)(3.565,1.382)(3.575,1.373)(3.586,1.363)(3.596,1.354)(3.606,1.345)(3.617,1.335)(3.627,1.326)(3.637,1.316)(3.648,1.307)(3.658,1.297)(3.668,1.288)(3.679,1.278)(3.689,1.269)(3.699,1.259)(3.710,1.250)(3.720,1.240)};
			\node[font=\scriptsize,red!65!black] at (2.00,0.62) {Staged};
		\end{tikzpicture}
		\caption{High $\pi$: stage throughout}
		\label{fig:V_high_pi}
	\end{subfigure}
	\caption{The principal's value function under technologically innocuous staging}
	\label{fig_value_functions_eta_1}
\end{figure}
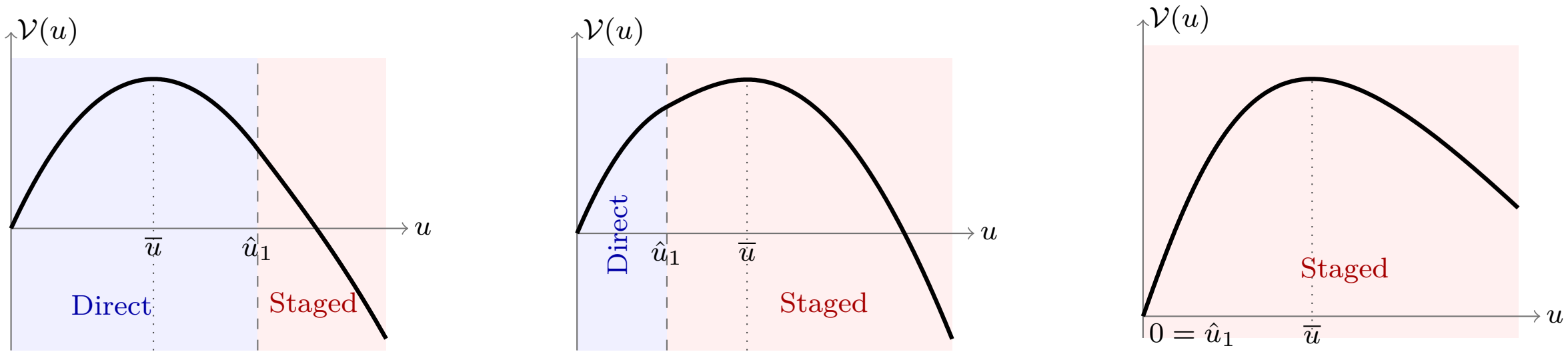

Two numbers then fix the form: the optimum $\overline{u}$, and the switching point $\hat{u}_1 \equiv \phi\hat{T}$, with $\hat{T}$ from Proposition~\ref{prop_benchmark_no_loss} evaluated at $\Delta = 1/\ls$ (and $\hat{u}_1 = 0$ when $\pi \ge \pi_S$), below which the direct route is used. The contract starts at $\overline{u}$ and runs down to zero, so it stages if and only if $\overline{u} > \hat{u}_1$. Figure \ref{fig_value_functions_eta_1} plots $\mathcal{V}$ for three project returns; a contract traverses its panel from right to left.

In panel (c) the project return exceeds $\pi_S$, so $\hat{u}_1 = 0$ and the staged region is the whole line. Panels (a) and (b) have a kink at $\hat{u}_1 > 0$ and differ only in which side of it $\overline{u}$ falls on: in (b) the contract begins in the staged region and crosses into the direct region as the deadline approaches, while in (a) the milestone is never sought. Because $\overline{u}$ rises with the project return and $\hat{u}_1$ falls with it, the two cross exactly once, at the threshold $\pi_D$ of Appendix \ref{sec:proof-thresholds}. That gives parts (b) and (c) of Theorem \ref{thm:opt_contract_no_loss}.

The project is worth undertaking at all only if $\overline{u} > 0$, and that condition reads transparently at the deadline. As $u$ approaches zero the direct route is in use and the reward approaches $\phi/\ld$, so the principal's flow profit over the final instant is positive if and only if $\pi > \pi_F = 1 + \phi/c$: she must cover the operating cost $c$ and, because incentives bind, the shirking benefit $\phi$ for every instant the contract runs. Below $\pi_F$ the project is abandoned, which is part (d).

\begin{remark}[Incentive conditions always bind]\label{remark_binding_IC}
	When $\pi < \pi_S$, the first-stage incentive condition in \cite{green2016breakthroughs-working} goes slack near zero promised utility. With little time left, a first-stage delivery is worth little without its counterpart, so the value function is convex under binding incentives, and slack supplies the missing concavity. Here the direct route does that work: as the horizon shrinks the principal switches to the route needing a single success (the deadline effect), and the two strictly concave branches join smoothly at $\hat{u}_1$. Concavity comes from the second route rather than slack, and incentive conditions bind everywhere.
\end{remark}

\begin{remark}[Randomization]\label{remark_mix_contract}
	The optimal contract is deterministic, even against contracts that randomize over terms and conceal the realization from the agent. Concealment could in principle make a mixture of individually non-incentive-compatible contracts incentive compatible jointly. Here it cannot: the agent's deviations do not affect his beliefs about the realization, so incentive compatibility constrains only the conditional means of the terms, in the linear form of \eqref{eq:ICD} and \eqref{eq:ICS}. Randomization is then a mean-preserving spread of promised utility, which concavity of $\mathcal{V}$ makes costly (Online Appendix \ref{OAsec:randomization}).
\end{remark}

\section{Efficiency Loss from Staging\label{sec_loss}}

Sections \ref{sec:benchmark} and \ref{sec:agency} assumed staging to be technologically innocuous. We now relax that assumption and ask what changes. Write $\eta \equiv \ls/\ld - 1$. Since $\ls > \ld$, the restriction $\ls \le 2\ld$ is exactly $\eta \in (0,1]$. When $\eta < 1$ the two stages take longer in expectation than a single direct attempt, and $1-\eta$ measures the loss.

The loss is invisible near the deadline and decisive far from it. With no deadline at all the two routes deliver $\Pi - c/\ld$ and $\Pi - 2c/\ls$, and the second is smaller when $\eta < 1$. Thus, efficiency enters as a third force, and for a moderate extension the three sort themselves along the horizon: close to the deadline the deadline effect favors the direct route; further out the milestone effect makes staging worth its cost; and far enough out the milestone effect has faded, since extra time is worth little when time is plentiful, while the efficiency loss has not, so the direct route returns. Route choice can therefore change twice, and in that order.

\subsection{Route Choice under an Exogenous Deadline\label{sec_PP_loss}}

\begin{defn}\label{defn_twoswitch}
	A policy is called a \textit{two-switch policy} if there exist intermediate deadlines $0 \le S_1 \le S_2 \le T$ such that
	(i) the principal chooses the direct route up to $S_1$ ($a_t = 1$ for $t \le S_1$),
	(ii) she chooses the staged route on $(S_1, S_2]$ ($a_t = 0$),
	(iii) if the interim milestone is delivered before $S_2$, she works toward completion until the extended deadline $T + \Delta$, and
	(iv) if the milestone is not delivered by $S_2$, she switches back to the direct route until $T$.
\end{defn}

This class nests every policy in Proposition \ref{prop_benchmark_no_loss} ($S_1 = 0$ gives a one-switch policy, $S_1 = 0$ and $S_2 = T$ the staged-only policy, $S_1 = S_2$ the direct-only policy). What is new is the case $0 < S_1 < S_2 \le T$, in which the direct route precedes staging, and follows it as well when $S_2 < T$.

The extension cutoff of Proposition \ref{prop_benchmark_no_loss} generalizes to a cutoff $\bar{\Delta}(\eta,\pi)$, which equals $\bar{\Delta}$ at $\eta = 1$ and is finite if and only if $\eta \pi > 1$. A second cutoff $\Delta^{*}(\eta,\pi)$ satisfies $\Delta^{*}(\eta,\pi) \le \bar{\Delta}(\eta,\pi)$, with equality if and only if $\eta^2 \pi \le 1$. Online Appendix~\ref{appendix_prop_planner_loss} gives both in closed form.

\begin{prop}[Optimal policy under efficiency loss]\label{prop_planner_loss}
	Suppose that staging is less efficient ($0 < \eta < 1$). There exist $\hat{T}$ and $\check{T}$ with $0 \le \hat{T} \le \check{T} \le \infty$, both independent of the deadline $T$, such that for every deadline $T$ the two-switch policy with $S_1 = \max \{ T - \check{T}, 0 \}$ and $S_2 = \max \{ T - \hat{T}, 0 \}$ is optimal, with $S_i = 0$ when the corresponding threshold is infinite. The extension determines the thresholds:
	\begin{enumerate}[(a)]
		\item \textbf{(Short extension)} if $\Delta \le \Delta^{*} (\eta, \pi)$, then $\hat{T} = \check{T} = \infty$;
		\item \textbf{(Intermediate extension)} if $\Delta^{*} (\eta,\pi) < \Delta \le \bar{\Delta} (\eta,\pi)$, then $0 \le \hat{T} < \check{T} < \infty$;
		\item \textbf{(Long extension)} if $\Delta > \bar{\Delta} (\eta,\pi)$, then $\hat{T} = 0 < \check{T} < \infty$.
	\end{enumerate}
\end{prop}

Because $\hat{T}$ and $\check{T}$ are amounts of time remaining, the policy can be read off the clock: the direct route while fewer than $\hat{T}$ units remain, staging between $\hat{T}$ and $\check{T}$, and the direct route again beyond $\check{T}$. The two cutoffs order the regimes by how much staging is used: $\Delta^{*}$ is the smallest extension at which staging is used at all, and $\bar{\Delta}$ the smallest at which it is used right up to the deadline.\footnote{$\Delta^{*}$ may be negative, in which case the project return is high enough that staging is used even with no extension and case (a) is empty.} The thresholds depend on $\Delta$ as well as on $\eta$ and $\pi$; we suppress that dependence here and restore it in Section \ref{sec_oc_loss}, where binding incentive conditions pin $\Delta$ at $1/\ls$.

Proposition \ref{prop_planner_loss} departs from Proposition \ref{prop_benchmark_no_loss} in two ways. The first is the outer direct phase beyond $\check{T}$. It is absent under technologically innocuous staging because the two no-deadline surpluses then coincide; formally, $\check{T} \rightarrow \infty$ as $\eta \uparrow 1$, and Proposition \ref{prop_planner_loss} converges to Proposition \ref{prop_benchmark_no_loss}. The second is case (c). When the extension is generous, staging is attractive near the deadline, since delivering the milestone buys $\Delta$ additional units of time exactly when time is scarce. The direct route is then used early rather than late, reversing the ordering of Proposition \ref{prop_benchmark_no_loss}(b), a reversal that cannot arise when $\eta =1$.

\subsection{The Optimal Contract under Efficiency Loss\label{sec_oc_loss}}

The argument of Section \ref{sec:agency} goes through unchanged, since none of it uses $\ls = 2\ld$: binding incentives still deliver $u_t = \phi(T-t)$ and a jump of $\phi/\ls$ upon delivery, and the assigned route leaves promised utility untouched. Proposition~\ref{prop:value_function_no_loss} therefore extends to $\eta < 1$, with $\mathcal{W}^{*}$ now supplied by Proposition \ref{prop_planner_loss}.\footnote{Only the proof of strict concavity changes; see Lemma~\ref{lem:V_concave_loss}.} The contract again inherits the structure of the benchmark, which is now a two-switch policy. Measuring its thresholds in units of promised utility, at the extension that binding incentives purchase,
$\hat{u}_1 \equiv \phi \hat{T}(1/\ls)$ and $\hat{u}_2 \equiv \phi \check{T}(1/\ls)$; the direct route is assigned when $u < \hat{u}_1$, the staged route when $\hat{u}_1 < u < \hat{u}_2$, and the direct route again when $u > \hat{u}_2$. The contract starts at $\overline{u}$ and runs down to zero, so its form is fixed by where $\overline{u}$ falls relative to the two thresholds.

\begin{thm}[Optimal contract under efficiency loss]\label{thm:opt_contract_loss}
	Suppose staging is less efficient ($0 < \eta < 1$), and let $\hat{u}_1$ and $\hat{u}_2$ be as defined above. Then:
	\begin{enumerate}[(a)]
		\item \textbf{(At most two switches)} the optimal contract changes the assigned route at most twice, at every efficiency level $\eta \in (0,1)$;
		\item \textbf{(Taxonomy)} it takes one of the six forms in Table \ref{tab:taxonomy}, and which one obtains is determined by $\hat{u}_1$, $\hat{u}_2$ and the position of $\overline{u}$ relative to them.
	\end{enumerate}
	In every case the reward schedules are those of Definition \ref{def:one-switch-contract} and the deadline is extended by $1/\ls$ upon delivery of the interim milestone.
\end{thm}

\begin{table}[t]
	\centering
	\caption{Forms of the optimal contract under efficiency loss}
	\label{tab:taxonomy}
	\begin{tabular}{lll}
		\hline
		\textbf{Condition} & \textbf{Route sequence} & \textbf{Contract} \\
		\hline
		$\overline{u} = 0$ & --- & infeasible \\
		$0 < \overline{u} \le \hat{u}_1$ & direct & direct-only \\
		$\hat{u}_1 = 0$, \ $\overline{u} \le \hat{u}_2$ & staged & staged-only \\
		$\hat{u}_1 > 0$, \ $\hat{u}_1 < \overline{u} \le \hat{u}_2$ & staged $\rightarrow$ direct & one-switch \\
		$\hat{u}_1 = 0$, \ $\overline{u} > \hat{u}_2$ & direct $\rightarrow$ staged & reversed one-switch \\
		$\hat{u}_1 > 0$, \ $\overline{u} > \hat{u}_2$ & direct $\rightarrow$ staged $\rightarrow$ direct & two-switch \\
		\hline
	\end{tabular}
\end{table}

Part (a) is inherited from Proposition \ref{prop_planner_loss}. At any point where the principal is indifferent between the two routes, the direction in which the staged advantage crosses zero depends only on time remaining, and it can change only once, from toward staging to away from it (Lemma \ref{lem_crossing_rate} and Corollary \ref{cor_no_return}). The staged advantage therefore turns positive at most once and negative at most once; at $\eta = 1$ the direction never changes, which is why Theorem \ref{thm:opt_contract_no_loss} has at most one switch.

\paragraph{Locating the thresholds}

Theorem \ref{thm:opt_contract_loss} classifies the possible contracts but leaves $\hat{u}_1$, $\hat{u}_2$ and $\overline{u}$ implicit. At the two extremes of the efficiency loss they can be located in terms of the primitives, and each mechanism appears on its own. Define
\begin{equation*}
	\overline{\eta} \equiv \max \left \{ \sqrt{ \dfrac{c}{c+\phi} } , \ \dfrac{1}{e-1} \right \}
	\qquad \text{and} \qquad
	\underline{\eta} \equiv \min \left \{ \dfrac{c}{c+\phi} , \ \dfrac{1}{e-1} \right \} .
\end{equation*}
We characterize the optimal contract at the two extremes, small loss ($\eta > \overline{\eta}$) and large loss ($\eta < \underline{\eta}$). In the intermediate band, Theorem \ref{thm:opt_contract_loss} still applies, but a full characterization requires many subcases; we instead give a numerical example of a form that neither extreme produces.

\paragraph{Small efficiency loss}
When the loss is small the outer threshold is never reached: $\hat{u}_2$ exceeds $\overline{u}$ at every project return (Lemma \ref{lem_u2_small_efficiency_loss}), so the principal never buys enough time for the loss to bite, and Section~\ref{sec:agency} applies with new thresholds.

\begin{prop}[Small efficiency loss]\label{prop:opt_contract_small_eff_loss}
	Suppose $\eta \in (\overline{\eta}, 1)$. Then Theorem \ref{thm:opt_contract_no_loss} holds with $\pi_S$ and $\pi_D$ replaced by thresholds $\tilde{\pi}_S(\eta) > \tilde{\pi}_D(\eta) > \pi_F$.
\end{prop}

\paragraph{Large efficiency loss}

When the loss is large the direct route is preferred not only near the deadline but also at the beginning of a long project, so below a threshold return the contract never stages at all. Above it, the return is high enough to sustain a long deadline, and staging appears only in an interior window.

\begin{prop}[Large efficiency loss]\label{prop:opt_contract_large_eff_loss}
	Suppose $\eta < \underline{\eta}$. There exists a threshold $\tilde{\pi}_M(\eta) > \pi_F$ such that a two-switch contract is optimal when $\pi > \tilde{\pi}_M(\eta)$, and a direct-only contract is optimal when $\tilde{\pi}_M(\eta) > \pi > \pi_F$.
\end{prop}

\paragraph{Intermediate efficiency loss}

The reversed one-switch contract arises only in the intermediate band. It needs both $\hat{u}_1 = 0$ and $\overline{u} > \hat{u}_2$, which neither extreme permits: a small loss keeps $\overline{u}$ below $\hat{u}_2$, and a large one keeps $\hat{u}_1$ strictly positive.

\begin{figure}[t]
	\centering
	\begin{subfigure}[b]{.32\textwidth}
		\centering
		\begin{tikzpicture}
			\fill[blue!6] (0,-0.05) rectangle (0.752,2.85);
			\fill[red!6] (0.752,-0.05) rectangle (2.912,2.85);
			\fill[blue!6] (2.912,-0.05) rectangle (3.72,2.85);
			\draw[->,black!55] (0,1.895) -- (3.94,1.895) node[right,font=\scriptsize,black,inner sep=1.5pt] {$u$};
			\draw[->,black!55] (0,-0.05) -- (0,3.11) node[right,font=\scriptsize,black,inner sep=1.5pt] {$\mathcal{V}(u)$};
			\draw[dashed,black!55] (0.752,-0.05) -- (0.752,2.85);
			\node[below,font=\scriptsize,inner sep=2pt] at (0.752,1.895) {$\hat{u}_1$};
			\draw[dashed,black!55] (2.912,-0.05) -- (2.912,2.85);
			\node[below,font=\scriptsize,inner sep=2pt] at (2.912,1.895) {$\hat{u}_2$};
			\draw[dotted,black!70] (1.179,-0.05) -- (1.179,2.718);
			\node[below,font=\scriptsize,inner sep=2pt] at (1.179,1.895) {$\overline{u}$};
			\draw[very thick] plot coordinates {(0.000,1.895)(0.012,1.914)(0.023,1.933)(0.035,1.952)(0.047,1.970)(0.058,1.989)(0.070,2.007)(0.081,2.024)(0.093,2.041)(0.105,2.059)(0.116,2.075)(0.128,2.092)(0.139,2.108)(0.151,2.124)(0.163,2.140)(0.174,2.155)(0.186,2.171)(0.198,2.186)(0.209,2.200)(0.221,2.215)(0.233,2.229)(0.244,2.243)(0.256,2.257)(0.267,2.270)(0.279,2.284)(0.291,2.297)(0.302,2.309)(0.314,2.322)(0.326,2.334)(0.337,2.346)(0.349,2.358)(0.360,2.370)(0.372,2.381)(0.384,2.392)(0.395,2.403)(0.407,2.413)(0.419,2.424)(0.430,2.434)(0.442,2.444)(0.453,2.454)(0.465,2.463)(0.477,2.473)(0.488,2.482)(0.500,2.491)(0.512,2.499)(0.523,2.508)(0.535,2.516)(0.546,2.524)(0.558,2.532)(0.570,2.539)(0.581,2.547)(0.593,2.554)(0.605,2.561)(0.616,2.568)(0.628,2.574)(0.639,2.581)(0.651,2.587)(0.663,2.593)(0.674,2.599)(0.686,2.604)(0.698,2.610)(0.709,2.615)(0.721,2.620)(0.732,2.625)(0.744,2.629)(0.756,2.634)(0.767,2.638)(0.779,2.643)(0.791,2.647)(0.802,2.651)(0.814,2.655)(0.825,2.659)(0.837,2.662)(0.849,2.666)(0.860,2.669)(0.872,2.673)(0.884,2.676)(0.895,2.679)(0.907,2.682)(0.918,2.685)(0.930,2.688)(0.942,2.691)(0.953,2.693)(0.965,2.696)(0.977,2.698)(0.988,2.700)(1.000,2.702)(1.011,2.704)(1.023,2.706)(1.035,2.708)(1.046,2.710)(1.058,2.711)(1.070,2.712)(1.081,2.714)(1.093,2.715)(1.104,2.715)(1.116,2.716)(1.128,2.717)(1.139,2.717)(1.151,2.718)(1.163,2.718)(1.174,2.718)(1.186,2.718)(1.197,2.718)(1.209,2.718)(1.221,2.717)(1.232,2.717)(1.244,2.716)(1.256,2.715)(1.267,2.714)(1.279,2.713)(1.290,2.712)(1.302,2.711)(1.314,2.709)(1.325,2.707)(1.337,2.706)(1.349,2.704)(1.360,2.702)(1.372,2.699)(1.383,2.697)(1.395,2.695)(1.407,2.692)(1.418,2.689)(1.430,2.686)(1.442,2.683)(1.453,2.680)(1.465,2.677)(1.476,2.673)(1.488,2.670)(1.500,2.666)(1.511,2.662)(1.523,2.658)(1.535,2.654)(1.546,2.650)(1.558,2.646)(1.569,2.641)(1.581,2.636)(1.593,2.632)(1.604,2.627)(1.616,2.622)(1.628,2.616)(1.639,2.611)(1.651,2.606)(1.662,2.600)(1.674,2.594)(1.686,2.588)(1.697,2.582)(1.709,2.576)(1.721,2.570)(1.732,2.564)(1.744,2.557)(1.755,2.551)(1.767,2.544)(1.779,2.537)(1.790,2.530)(1.802,2.523)(1.814,2.516)(1.825,2.508)(1.837,2.501)(1.848,2.493)(1.860,2.485)(1.872,2.477)(1.883,2.469)(1.895,2.461)(1.906,2.453)(1.918,2.445)(1.930,2.436)(1.941,2.427)(1.953,2.419)(1.965,2.410)(1.976,2.401)(1.988,2.392)(1.999,2.383)(2.011,2.373)(2.023,2.364)(2.034,2.354)(2.046,2.345)(2.058,2.335)(2.069,2.325)(2.081,2.315)(2.092,2.305)(2.104,2.294)(2.116,2.284)(2.127,2.274)(2.139,2.263)(2.151,2.252)(2.162,2.242)(2.174,2.231)(2.185,2.220)(2.197,2.209)(2.209,2.197)(2.220,2.186)(2.232,2.175)(2.244,2.163)(2.255,2.151)(2.267,2.140)(2.278,2.128)(2.290,2.116)(2.302,2.104)(2.313,2.092)(2.325,2.080)(2.337,2.067)(2.348,2.055)(2.360,2.042)(2.371,2.030)(2.383,2.017)(2.395,2.004)(2.406,1.991)(2.418,1.978)(2.430,1.965)(2.441,1.952)(2.453,1.938)(2.464,1.925)(2.476,1.911)(2.488,1.898)(2.499,1.884)(2.511,1.870)(2.523,1.857)(2.534,1.843)(2.546,1.829)(2.557,1.815)(2.569,1.800)(2.581,1.786)(2.592,1.772)(2.604,1.757)(2.616,1.743)(2.627,1.728)(2.639,1.713)(2.650,1.699)(2.662,1.684)(2.674,1.669)(2.685,1.654)(2.697,1.639)(2.709,1.623)(2.720,1.608)(2.732,1.593)(2.743,1.577)(2.755,1.562)(2.767,1.546)(2.778,1.531)(2.790,1.515)(2.802,1.499)(2.813,1.483)(2.825,1.467)(2.836,1.451)(2.848,1.435)(2.860,1.419)(2.871,1.402)(2.883,1.386)(2.895,1.370)(2.906,1.353)(2.918,1.337)(2.929,1.320)(2.941,1.304)(2.953,1.287)(2.964,1.270)(2.976,1.253)(2.988,1.236)(2.999,1.220)(3.011,1.203)(3.022,1.186)(3.034,1.169)(3.046,1.152)(3.057,1.134)(3.069,1.117)(3.081,1.100)(3.092,1.083)(3.104,1.065)(3.115,1.048)(3.127,1.031)(3.139,1.013)(3.150,0.996)(3.162,0.978)(3.174,0.961)(3.185,0.943)(3.197,0.925)(3.208,0.908)(3.220,0.890)(3.232,0.872)(3.243,0.854)(3.255,0.836)(3.267,0.819)(3.278,0.801)(3.290,0.783)(3.301,0.765)(3.313,0.747)(3.325,0.728)(3.336,0.710)(3.348,0.692)(3.360,0.674)(3.371,0.656)(3.383,0.637)(3.394,0.619)(3.406,0.600)(3.418,0.582)(3.429,0.564)(3.441,0.545)(3.453,0.527)(3.464,0.508)(3.476,0.489)(3.487,0.471)(3.499,0.452)(3.511,0.433)(3.522,0.414)(3.534,0.396)(3.546,0.377)(3.557,0.358)(3.569,0.339)(3.580,0.320)(3.592,0.301)(3.604,0.282)(3.615,0.263)(3.627,0.244)(3.639,0.225)(3.650,0.206)(3.662,0.187)(3.673,0.167)(3.685,0.148)(3.697,0.129)(3.708,0.110)(3.720,0.090)};
			\node[font=\scriptsize,blue!65!black,rotate=90] at (0.38,0.75) {Direct};
			\node[font=\scriptsize,red!65!black] at (1.60,0.42) {Staged};
			\node[font=\scriptsize,blue!65!black] at (3.32,2.55) {Direct};
		\end{tikzpicture}
		\caption{Small loss: one switch \\
			($\ls=3.8$, $\phi=0.5$)
		}
		\label{fig:V_loss_small}
	\end{subfigure}
	\hfill
	\begin{subfigure}[b]{.32\textwidth}
		\centering
		\begin{tikzpicture}
			\fill[blue!6] (0,-0.05) rectangle (0.276,2.85);
			\fill[red!6] (0.276,-0.05) rectangle (1.227,2.85);
			\fill[blue!6] (1.227,-0.05) rectangle (3.72,2.85);
			\draw[->,black!55] (0,0.205) -- (3.94,0.205) node[right,font=\scriptsize,black,inner sep=1.5pt] {$u$};
			\draw[->,black!55] (0,-0.05) -- (0,3.11) node[right,font=\scriptsize,black,inner sep=1.5pt] {$\mathcal{V}(u)$};
			\draw[dashed,black!55] (0.276,-0.05) -- (0.276,2.85);
			\node[below,font=\scriptsize,inner sep=2pt] at (0.276,0.205) {$\hat{u}_1$};
			\draw[dashed,black!55] (1.227,-0.05) -- (1.227,2.85);
			\node[below,font=\scriptsize,inner sep=2pt] at (1.227,0.205) {$\hat{u}_2$};
			\draw[dotted,black!70] (1.952,-0.05) -- (1.952,2.485);
			\node[below,font=\scriptsize,inner sep=2pt] at (1.952,0.205) {$\overline{u}$};
			\draw[very thick] plot coordinates {(0.000,0.205)(0.012,0.251)(0.023,0.296)(0.035,0.340)(0.046,0.383)(0.058,0.426)(0.070,0.468)(0.081,0.509)(0.093,0.549)(0.105,0.589)(0.116,0.628)(0.128,0.666)(0.139,0.704)(0.151,0.740)(0.163,0.777)(0.174,0.812)(0.186,0.847)(0.198,0.881)(0.209,0.915)(0.221,0.948)(0.232,0.981)(0.244,1.012)(0.256,1.044)(0.267,1.074)(0.279,1.105)(0.291,1.134)(0.302,1.164)(0.314,1.192)(0.325,1.221)(0.337,1.249)(0.349,1.276)(0.360,1.303)(0.372,1.330)(0.384,1.356)(0.395,1.382)(0.407,1.407)(0.418,1.432)(0.430,1.456)(0.442,1.480)(0.453,1.504)(0.465,1.527)(0.477,1.550)(0.488,1.572)(0.500,1.594)(0.511,1.616)(0.523,1.637)(0.535,1.658)(0.546,1.678)(0.558,1.698)(0.570,1.718)(0.581,1.737)(0.593,1.756)(0.604,1.775)(0.616,1.793)(0.628,1.811)(0.639,1.829)(0.651,1.846)(0.663,1.863)(0.674,1.879)(0.686,1.895)(0.697,1.911)(0.709,1.927)(0.721,1.942)(0.732,1.957)(0.744,1.971)(0.755,1.986)(0.767,2.000)(0.779,2.013)(0.790,2.027)(0.802,2.040)(0.814,2.053)(0.825,2.065)(0.837,2.077)(0.848,2.089)(0.860,2.101)(0.872,2.113)(0.883,2.124)(0.895,2.135)(0.907,2.145)(0.918,2.156)(0.930,2.166)(0.941,2.176)(0.953,2.186)(0.965,2.195)(0.976,2.204)(0.988,2.213)(1.000,2.222)(1.011,2.231)(1.023,2.239)(1.034,2.247)(1.046,2.255)(1.058,2.263)(1.069,2.271)(1.081,2.278)(1.093,2.285)(1.104,2.292)(1.116,2.299)(1.127,2.305)(1.139,2.312)(1.151,2.318)(1.162,2.324)(1.174,2.330)(1.186,2.336)(1.197,2.341)(1.209,2.347)(1.220,2.352)(1.232,2.357)(1.244,2.362)(1.255,2.367)(1.267,2.371)(1.279,2.376)(1.290,2.380)(1.302,2.385)(1.313,2.389)(1.325,2.393)(1.337,2.397)(1.348,2.401)(1.360,2.404)(1.372,2.408)(1.383,2.412)(1.395,2.415)(1.406,2.418)(1.418,2.422)(1.430,2.425)(1.441,2.428)(1.453,2.431)(1.464,2.434)(1.476,2.436)(1.488,2.439)(1.499,2.442)(1.511,2.444)(1.523,2.446)(1.534,2.449)(1.546,2.451)(1.557,2.453)(1.569,2.455)(1.581,2.457)(1.592,2.459)(1.604,2.461)(1.616,2.463)(1.627,2.464)(1.639,2.466)(1.650,2.467)(1.662,2.469)(1.674,2.470)(1.685,2.471)(1.697,2.473)(1.709,2.474)(1.720,2.475)(1.732,2.476)(1.743,2.477)(1.755,2.478)(1.767,2.479)(1.778,2.480)(1.790,2.480)(1.802,2.481)(1.813,2.482)(1.825,2.482)(1.836,2.483)(1.848,2.483)(1.860,2.484)(1.871,2.484)(1.883,2.484)(1.895,2.485)(1.906,2.485)(1.918,2.485)(1.929,2.485)(1.941,2.485)(1.953,2.485)(1.964,2.485)(1.976,2.485)(1.988,2.485)(1.999,2.485)(2.011,2.485)(2.022,2.484)(2.034,2.484)(2.046,2.484)(2.057,2.483)(2.069,2.483)(2.081,2.483)(2.092,2.482)(2.104,2.482)(2.115,2.481)(2.127,2.480)(2.139,2.480)(2.150,2.479)(2.162,2.478)(2.173,2.478)(2.185,2.477)(2.197,2.476)(2.208,2.475)(2.220,2.474)(2.232,2.474)(2.243,2.473)(2.255,2.472)(2.266,2.471)(2.278,2.470)(2.290,2.469)(2.301,2.468)(2.313,2.466)(2.325,2.465)(2.336,2.464)(2.348,2.463)(2.359,2.462)(2.371,2.461)(2.383,2.459)(2.394,2.458)(2.406,2.457)(2.418,2.455)(2.429,2.454)(2.441,2.453)(2.452,2.451)(2.464,2.450)(2.476,2.448)(2.487,2.447)(2.499,2.446)(2.511,2.444)(2.522,2.443)(2.534,2.441)(2.545,2.439)(2.557,2.438)(2.569,2.436)(2.580,2.435)(2.592,2.433)(2.604,2.431)(2.615,2.430)(2.627,2.428)(2.638,2.426)(2.650,2.425)(2.662,2.423)(2.673,2.421)(2.685,2.419)(2.697,2.418)(2.708,2.416)(2.720,2.414)(2.731,2.412)(2.743,2.410)(2.755,2.408)(2.766,2.406)(2.778,2.405)(2.790,2.403)(2.801,2.401)(2.813,2.399)(2.824,2.397)(2.836,2.395)(2.848,2.393)(2.859,2.391)(2.871,2.389)(2.882,2.387)(2.894,2.385)(2.906,2.383)(2.917,2.381)(2.929,2.379)(2.941,2.377)(2.952,2.375)(2.964,2.373)(2.975,2.371)(2.987,2.368)(2.999,2.366)(3.010,2.364)(3.022,2.362)(3.034,2.360)(3.045,2.358)(3.057,2.356)(3.068,2.353)(3.080,2.351)(3.092,2.349)(3.103,2.347)(3.115,2.345)(3.127,2.342)(3.138,2.340)(3.150,2.338)(3.161,2.336)(3.173,2.333)(3.185,2.331)(3.196,2.329)(3.208,2.327)(3.220,2.324)(3.231,2.322)(3.243,2.320)(3.254,2.317)(3.266,2.315)(3.278,2.313)(3.289,2.311)(3.301,2.308)(3.313,2.306)(3.324,2.304)(3.336,2.301)(3.347,2.299)(3.359,2.296)(3.371,2.294)(3.382,2.292)(3.394,2.289)(3.406,2.287)(3.417,2.285)(3.429,2.282)(3.440,2.280)(3.452,2.277)(3.464,2.275)(3.475,2.273)(3.487,2.270)(3.499,2.268)(3.510,2.265)(3.522,2.263)(3.533,2.260)(3.545,2.258)(3.557,2.256)(3.568,2.253)(3.580,2.251)(3.591,2.248)(3.603,2.246)(3.615,2.243)(3.626,2.241)(3.638,2.238)(3.650,2.236)(3.661,2.233)(3.673,2.231)(3.684,2.228)(3.696,2.226)(3.708,2.223)(3.719,2.221)};
			\node[font=\scriptsize,red!65!black] at (0.75,0.62) {Staged};
			\node[font=\scriptsize,blue!65!black] at (2.20,0.42) {Direct};
		\end{tikzpicture}
		\caption{Large loss: two switches\\
				($\ls=3.1$, $\phi=0.5$)
		}
		\label{fig:V_loss_large}
	\end{subfigure}
	\hfill
	\begin{subfigure}[b]{.32\textwidth}
		\centering
		\begin{tikzpicture}
			\fill[red!6] (0,-0.05) rectangle (1.398,2.85);
			\fill[blue!6] (1.398,-0.05) rectangle (3.72,2.85);
			\draw[->,black!55] (0,0.205) -- (3.94,0.205) node[right,font=\scriptsize,black,inner sep=1.5pt] {$u$};
			\draw[->,black!55] (0,-0.05) -- (0,3.11) node[right,font=\scriptsize,black,inner sep=1.5pt] {$\mathcal{V}(u)$};
			\draw[dashed,black!55] (1.398,-0.05) -- (1.398,2.85);
			\node[below,font=\scriptsize,inner sep=2pt] at (1.398,0.205) {$\hat{u}_2$};
			\draw[dotted,black!70] (1.781,-0.05) -- (1.781,2.485);
			\node[below,font=\scriptsize,inner sep=2pt] at (1.781,0.205) {$\overline{u}$};
			\draw[very thick] plot coordinates {(0.000,0.205)(0.012,0.259)(0.025,0.312)(0.037,0.365)(0.050,0.417)(0.062,0.468)(0.074,0.518)(0.087,0.567)(0.099,0.616)(0.111,0.664)(0.124,0.710)(0.136,0.757)(0.149,0.802)(0.161,0.846)(0.173,0.890)(0.186,0.933)(0.198,0.975)(0.210,1.016)(0.223,1.056)(0.235,1.096)(0.248,1.135)(0.260,1.172)(0.272,1.210)(0.285,1.246)(0.297,1.281)(0.310,1.316)(0.322,1.350)(0.334,1.384)(0.347,1.416)(0.359,1.448)(0.371,1.479)(0.384,1.509)(0.396,1.539)(0.409,1.568)(0.421,1.596)(0.433,1.623)(0.446,1.650)(0.458,1.676)(0.471,1.702)(0.483,1.727)(0.495,1.751)(0.508,1.775)(0.520,1.798)(0.532,1.820)(0.545,1.842)(0.557,1.863)(0.570,1.884)(0.582,1.904)(0.594,1.924)(0.607,1.943)(0.619,1.962)(0.631,1.980)(0.644,1.998)(0.656,2.015)(0.669,2.031)(0.681,2.048)(0.693,2.063)(0.706,2.079)(0.718,2.093)(0.731,2.108)(0.743,2.122)(0.755,2.135)(0.768,2.149)(0.780,2.161)(0.792,2.174)(0.805,2.186)(0.817,2.198)(0.830,2.209)(0.842,2.220)(0.854,2.230)(0.867,2.241)(0.879,2.251)(0.891,2.260)(0.904,2.270)(0.916,2.279)(0.929,2.288)(0.941,2.296)(0.953,2.304)(0.966,2.312)(0.978,2.320)(0.991,2.327)(1.003,2.334)(1.015,2.341)(1.028,2.348)(1.040,2.354)(1.052,2.361)(1.065,2.366)(1.077,2.372)(1.090,2.378)(1.102,2.383)(1.114,2.388)(1.127,2.393)(1.139,2.398)(1.152,2.403)(1.164,2.407)(1.176,2.411)(1.189,2.415)(1.201,2.419)(1.213,2.423)(1.226,2.426)(1.238,2.430)(1.251,2.433)(1.263,2.436)(1.275,2.439)(1.288,2.442)(1.300,2.445)(1.312,2.447)(1.325,2.450)(1.337,2.452)(1.350,2.454)(1.362,2.456)(1.374,2.458)(1.387,2.460)(1.399,2.462)(1.412,2.463)(1.424,2.465)(1.436,2.466)(1.449,2.468)(1.461,2.469)(1.473,2.471)(1.486,2.472)(1.498,2.473)(1.511,2.474)(1.523,2.475)(1.535,2.476)(1.548,2.477)(1.560,2.478)(1.572,2.479)(1.585,2.480)(1.597,2.480)(1.610,2.481)(1.622,2.481)(1.634,2.482)(1.647,2.483)(1.659,2.483)(1.672,2.483)(1.684,2.484)(1.696,2.484)(1.709,2.484)(1.721,2.485)(1.733,2.485)(1.746,2.485)(1.758,2.485)(1.771,2.485)(1.783,2.485)(1.795,2.485)(1.808,2.485)(1.820,2.485)(1.832,2.485)(1.845,2.484)(1.857,2.484)(1.870,2.484)(1.882,2.484)(1.894,2.483)(1.907,2.483)(1.919,2.483)(1.932,2.482)(1.944,2.482)(1.956,2.481)(1.969,2.481)(1.981,2.480)(1.993,2.480)(2.006,2.479)(2.018,2.479)(2.031,2.478)(2.043,2.477)(2.055,2.477)(2.068,2.476)(2.080,2.475)(2.093,2.475)(2.105,2.474)(2.117,2.473)(2.130,2.472)(2.142,2.471)(2.154,2.470)(2.167,2.470)(2.179,2.469)(2.192,2.468)(2.204,2.467)(2.216,2.466)(2.229,2.465)(2.241,2.464)(2.253,2.463)(2.266,2.462)(2.278,2.461)(2.291,2.460)(2.303,2.459)(2.315,2.458)(2.328,2.456)(2.340,2.455)(2.353,2.454)(2.365,2.453)(2.377,2.452)(2.390,2.451)(2.402,2.449)(2.414,2.448)(2.427,2.447)(2.439,2.446)(2.452,2.445)(2.464,2.443)(2.476,2.442)(2.489,2.441)(2.501,2.439)(2.513,2.438)(2.526,2.437)(2.538,2.435)(2.551,2.434)(2.563,2.433)(2.575,2.431)(2.588,2.430)(2.600,2.429)(2.613,2.427)(2.625,2.426)(2.637,2.424)(2.650,2.423)(2.662,2.422)(2.674,2.420)(2.687,2.419)(2.699,2.417)(2.712,2.416)(2.724,2.414)(2.736,2.413)(2.749,2.411)(2.761,2.410)(2.774,2.408)(2.786,2.407)(2.798,2.405)(2.811,2.404)(2.823,2.402)(2.835,2.401)(2.848,2.399)(2.860,2.397)(2.873,2.396)(2.885,2.394)(2.897,2.393)(2.910,2.391)(2.922,2.390)(2.934,2.388)(2.947,2.386)(2.959,2.385)(2.972,2.383)(2.984,2.382)(2.996,2.380)(3.009,2.378)(3.021,2.377)(3.034,2.375)(3.046,2.374)(3.058,2.372)(3.071,2.370)(3.083,2.369)(3.095,2.367)(3.108,2.365)(3.120,2.364)(3.133,2.362)(3.145,2.360)(3.157,2.359)(3.170,2.357)(3.182,2.355)(3.194,2.354)(3.207,2.352)(3.219,2.350)(3.232,2.349)(3.244,2.347)(3.256,2.345)(3.269,2.343)(3.281,2.342)(3.294,2.340)(3.306,2.338)(3.318,2.337)(3.331,2.335)(3.343,2.333)(3.355,2.331)(3.368,2.330)(3.380,2.328)(3.393,2.326)(3.405,2.325)(3.417,2.323)(3.430,2.321)(3.442,2.319)(3.455,2.318)(3.467,2.316)(3.479,2.314)(3.492,2.312)(3.504,2.311)(3.516,2.309)(3.529,2.307)(3.541,2.305)(3.554,2.304)(3.566,2.302)(3.578,2.300)(3.591,2.298)(3.603,2.296)(3.615,2.295)(3.628,2.293)(3.640,2.291)(3.653,2.289)(3.665,2.288)(3.677,2.286)(3.690,2.284)(3.702,2.282)(3.715,2.281)};
			\node[font=\scriptsize,red!65!black] at (0.70,0.55) {Staged};
			\node[font=\scriptsize,blue!65!black] at (2.70,0.55) {Direct};
		\end{tikzpicture}
		\caption{Intermediate loss: reversed \\
			($\ls=3.4$, $\phi=0.3$)
		}
		\label{fig:V_loss_reversed}
	\end{subfigure}
	\caption{Value functions under efficiency loss ($\ld=2$, $c=1$)}
	\label{fig_value_functions_loss}
\end{figure}

In Figure~\ref{fig_value_functions_loss}(a), $\overline{u}$ falls short of the outer direct region beyond $\hat{u}_2$, so the contract is the one-switch contract of Theorem \ref{thm:opt_contract_no_loss}. In panel (b), $\overline{u}$ lies beyond $\hat{u}_2$ and the contract switches twice. In panel (c), the inner direct region is absent, so the contract begins on the direct route and stages until the deadline.

\section{Discussion\label{sec:discussion}}

\subsection{Contractual Forms\label{sec:contract_forms}}

The optimal contract has two practical interpretations: as an employment arrangement with a review window and as a financing arrangement with a milestone-contingent extension of the runway. Each applies to every form in Table~\ref{tab:taxonomy}: by Theorem~\ref{thm:opt_contract_loss}, all pay $R^D_t$ on the direct route and $R^S_t$ after the milestone, as in Definition~\ref{def:one-switch-contract}.

\paragraph{Probation and up-or-out}

Read as an employment arrangement, each form is a review window: verifiable progress is asked for only while the time remaining lies between $\hat{u}_1/\phi$ and $\hat{u}_2/\phi$. The one-switch contract is a probation period ending in an up-or-out decision at $S$, much like a tenure clock. An agent who shows progress has his clock extended; one who does not is converted rather than terminated, moved to the direct route and given until $T$. The two-switch contract adds an initial phase without review, resembling the discretionary period of \cite{FengZhang2024}; there it arises from the cost of deterring false progress reports, here from the efficiency loss. In the reversed one-switch contract review comes last, with no conversion stage.

\paragraph{Runway and milestone-contingent funding}

Read as a financing arrangement, the contract is a runway. At equality, \eqref{eq:ICD} gives $R^D_t = \phi(T-t) + \phi/\ld$: the agent is paid the diversion he forgoes until the deadline, plus a bonus worth one attempt's diversion. Thus, the principal advances an account $M \equiv \phi T + \phi/\ld$ that depletes at the diversion rate, $R^D_t = M - \phi t$, and abandons the project when it falls to the bonus. The milestone extends the runway by exactly $1/\ls$: it adds $\phi(1-\eta)/\ls$ to the account, nothing when $\eta = 1$, and lowers the exhaustion threshold to $\phi/\ls$. The route rule becomes a rule on the balance: tie the runway's extension to a milestone while the balance lies in a band, and fund unconditionally otherwise.

In venture capital, the release of committed funds can be conditioned on interim performance, and less funding shortens the time until the next raise \citep{kaplan2003financial}, so a milestone-contingent release of capital is a milestone-contingent extension of the horizon. Both forms are used: about four in five first rounds release the full commitment at closing; the rest hold some back against milestones or other conditions. In our model, which form is used depends on the remaining runway.

\subsection{What the Principal Cannot Observe\label{sec:hidden}}

Throughout the analysis the principal observes the route she assigns and each output (milestone or finished project) as soon as it arrives. We first remove the milestone's observability to isolate what it contributes, and then show that the principal loses nothing when the agent privately observes his outputs or chooses his route.

\paragraph{(i) The milestone is observed by neither party}

Neither party learns when the first stage is complete, so the milestone can be neither rewarded nor acted upon: the deadline cannot be extended, and the route cannot depend on whether the first stage is done.

\begin{prop}[Unobservable milestone]\label{prop:unobservable}
	Suppose that $\ls = 2\ld$ and that the milestone is observed by neither party.
	\begin{enumerate}[(a)]
		\item \textbf{(No switch)} The optimal contract assigns a single route throughout.
		\item \textbf{(Less staging)} There exists $\pi_U > \pi_D$ such that assigning the direct route throughout is optimal when $\pi_F < \pi < \pi_U$, while assigning the staged route throughout is optimal for all sufficiently large $\pi$.
	\end{enumerate}
\end{prop}

The proof is in Online Appendix~\ref{OAsec:unobservable}. For part (a), consider an agent who has worked on the staged route without completing the project. The longer he has worked, the more likely he is to have finished the first stage, so his chance of completing the project rises over time. The direct route makes no use of that progress. In Theorem~\ref{thm:opt_contract_no_loss} the principal switches only agents who have not delivered the milestone; when she cannot see the milestone, she never switches once staging has begun.

For part (b), note that without an observed milestone the principal must use the staged route for the whole contract or not at all. Hidden progress does not make effort harder to sustain: a constant completion bonus keeps the agent working on the staged route at the rent $\phi T$ that any contract with deadline $T$ must pay. What staging loses is the extension and the switch. Without them it pays only over long horizons, where the direct route's heavier tail (Figure~\ref{fig:densities}) more often leaves the project unfinished, and long deadlines are worth their rent only for valuable projects. Thus, staging survives without monitoring, but only at high returns. Figure~\ref{fig:OA_unobs} plots $\pi_U$ together with the cutoffs of Theorem~\ref{thm:opt_contract_no_loss}. Because $\pi_U > \pi_D$, the direct-only contract is optimal for a wider range of returns than when the milestone is observed.

\paragraph{(ii) Outputs are observed only by the agent}

Suppose next that only the agent observes his outputs and chooses when, if ever, to present them, though he cannot fabricate one (Remark~\ref{remark:fabrication}); the route remains observable. Two deviations are new: delaying a delivery and never revealing a milestone.

\begin{prop}[Concealed outputs]\label{prop:private_milestone}
	Suppose the agent privately observes his outputs and chooses when, if ever, to present them, but cannot fabricate one. Then the contracts of Theorems \ref{thm:opt_contract_no_loss} and \ref{thm:opt_contract_loss}, with the extension granted upon presentation of the milestone, remain incentive compatible, and the value function is unchanged.
\end{prop}

The proof is in Online Appendix~\ref{sec:proof_private_milestone}. Delay is free because binding incentives make promised utility decline at the rate $\phi$ that shirking would earn, so the value of output does not depend on when it is presented. Never revealing a milestone is worse though: an unrevealed milestone pays only through completion on the direct schedule, where it is worth at most $\phi\eta/\ls$, the value of the time the remaining stage saves over a direct attempt ($1/\ld - 1/\ls = \eta/\ls$), whereas revealing it earns $\phi/\ls$.

\paragraph{(iii) The route is also unobservable}

Suppose in addition that the principal cannot verify the route. The agent could then work a route other than the one assigned and hold its output until the contract calls for it: he could finish the project during a staged phase and present it once the contract turns to the direct route, or obtain a milestone during a direct phase and present it once a staged phase opens.

Neither deviation is profitable, for the same reason that delay is free in Proposition~\ref{prop:private_milestone}. Under binding incentives, an output of route $j$ is worth $u_t + \phi/\lambda_j$ at the date it is produced, however long the agent secretly holds it, so working route $j$ has flow value $\lambda_j \cdot \phi/\lambda_j = \phi$ whatever $j$ is, exactly what shirking earns. The premium and the arrival rate offset, so producing another route's output early and banking it exactly breaks even.

\begin{prop}[Hidden route choice]\label{prop:route_deviation}
	Fix any contract of Theorems \ref{thm:opt_contract_no_loss} and \ref{thm:opt_contract_loss}, and suppose that, in addition to the assumptions of Proposition \ref{prop:private_milestone}, the agent privately chooses which route to work at each date. Consider a date $t$ at which route $j$ is recommended, and let $k \ne j$.
	\begin{enumerate}[(a)]
		\item If the contract calls for route $k$'s output at some later date, the agent is indifferent among working route $j$, working route $k$ and withholding its output until it is called for, and shirking.
		\item If it never does, working route $k$ is strictly worse than working route $j$.
	\end{enumerate}
	In neither case is a deviation profitable.
\end{prop}

The proof is in Online Appendix~\ref{sec:proof_route_deviation}. Part (a) follows from the indifference discussed above. For part (b), we use the termination rule of Section~\ref{sec_setup}, under which a delivery that does not match the assigned route ends the contract without payment. A milestone that the contract never calls for then pays off only if the agent completes the project himself, and the argument after Proposition~\ref{prop:private_milestone} shows that working toward it earns less than the assigned route.

\begin{remark}[Fabrication]\label{remark:fabrication}
	Propositions~\ref{prop:private_milestone} and~\ref{prop:route_deviation} assume that the agent cannot present a milestone he does not have. If he could, the contracts above would not be incentive compatible. An agent without a milestone could report one and then shirk. Because promised utility falls at the rate $\phi$ that shirking earns, the false report would gain him the jump $\phi/\ls$ for nothing. In \cite{green2016breakthroughs}, deterring false reports requires a no-false-progress constraint, which limits the extension the principal can grant; with such a constraint the reduction \eqref{eq:value_function} would no longer hold. \cite{FengZhang2024} point out that fabrication also matters for randomization. In their model and in \cite{green2016breakthroughs}, deterring false reports calls for random termination, while our contracts, which rule out fabrication, are deterministic. We leave contracting with fabricated milestones to future work.
\end{remark}

\subsection{Scope of the Assumptions\label{sec:scope}\label{sec:discounting}}

The main forces governing route choice persist, with some caveats, when we relax four of the model's maintained assumptions.

\paragraph{The arrival technology}

The forces behind route choice do not depend on exponential arrivals; the bounds on the number of switches do. The milestone effect requires only that the interim delivery be verifiable, and the deadline effect only that, at equal means, the staged completion time be less dispersed than the direct one. This holds generally: if each stage draws from the direct distribution scaled by one half, the staged time is the average of two independent draws. The exponential case adds two things: memorylessness makes promised utility a sufficient state, and the two completion probabilities cross exactly once (Lemma~\ref{lem:crossing}), which underlies the switching bounds and survives splitting the project into more stages (Lemma~\ref{lem:crossing_n}). Other distributions may cross more than once, a case we do not pursue.

\paragraph{Efficiency gains from staging}

The restriction $\ls \le 2\ld$ keeps the two routes in competition. If $\ls > 2\ld$, staging is faster in expectation and preferred far from the deadline, but the comparison at the deadline (Lemma~\ref{lem_Pi_A}) carries over: the staged route wins the last instant only when $\pi \ge \tilde{\pi}_S(\eta) = (e-1)/(\eta(e-1)-1)$. The direct route thus remains in use near the deadline for low-return projects, and loses the last instant at every return only once $\tilde{\pi}_S(\eta) \le 1$, that is, once $\ls \ge \ld(2e-1)/(e-1) \approx 2.58\,\ld$. Beyond that bound, the problem approaches the single-route analysis of \cite{green2016breakthroughs-working}.

\paragraph{Discounting}

With a common discount rate $r > 0$, promised utility no longer runs down at a constant rate, so the extension that a milestone buys depends on the state and the reduction to the observable-effort benchmark fails; we investigate the problem numerically in Online Appendix~\ref{OAsec:discounting}. Because the discount factor is convex in the completion date, impatience favors the more dispersed direct route far from the deadline, as an efficiency loss does: it produces an outer direct region even at $\ls = 2\ld$, and with enough impatience the two-switch and reversed one-switch contracts appear. In every case we compute, the contract takes one of the six forms in Table~\ref{tab:taxonomy}.

\paragraph{Restarts}

Termination ends the project in our model, but many applications allow the principal to replace the agent after a miss. Replacement has value because a deadline $T$ costs rent $\phi T$ on the whole time budget, whereas a new agent's rent covers only his own spell; with costless replacement, the principal would hire agents for arbitrarily short spells. Our model is the case of an infinite replacement cost. With a finite cost $K > 0$ and a new agent starting from scratch, the value of restarting acts as a payoff upon termination, which is equivalent to a lower project return: each contract is the optimal contract derived above, at an effective return that increases with $K$ (Online Appendix~\ref{OAsec:restarts}). Cheaper replacement therefore shortens deadlines and favors the direct route: the milestone and replacement are substitute ways to decide whether to keep the agent.

\section{Conclusion \label{sec_conclusion}}

Project organization is an instrument of dynamic incentive provision. When a project remains unfinished, the principal must decide how long to continue supporting it and what accomplishments to require along the way. Our analysis shows how these decisions interact: the principal jointly chooses the route, the rewards for success, and the opportunities to earn additional time. The deadline is an endogenous part of this arrangement, determining how long the agent can continue without delivering verifiable progress.

The optimal contract can pass through three phases: early discretion to pursue completion directly, then a verifiable milestone that earns additional time, and finally one last chance to complete the project directly with no further extension. Thus, the demand for intermediate evidence can be strongest in the middle of a project.

This perspective also suggests a broader agenda for milestone design: beyond choosing between the direct and staged routes, a principal may determine how many intermediate accomplishments to require, how demanding they should be, and how much additional time each should earn. These choices jointly shape how the project is carried out and the incentives to exert effort. The central lesson is that deadlines, milestones, and production methods are not independent features of a project: they are complementary instruments of dynamic project management.

\appendix
\counterwithin{equation}{section}
\counterwithin{thm}{section}
\counterwithin{prop}{section}
\counterwithin{lem}{section}
\counterwithin{defn}{section}
\counterwithin{remark}{section}
\counterwithin{figure}{section}
\counterwithin{table}{section}

\begin{center}
{\Large\bfseries Appendix}
\end{center}

\section{Proofs for Section \ref{sec:benchmark}}

This appendix proves the results of Section~\ref{sec:benchmark}. Appendix~\ref{sec_ES} records the expected surpluses of the direct-only and staged-only policies, and Appendix~\ref{appendix_prop_seq_MPS_of_direct} proves Lemma~\ref{lem:crossing}. Appendix~\ref{app:proof_prop1} proves Proposition~\ref{prop_benchmark_no_loss} in two steps: Lemma~\ref{lem:switch_point} locates the switch point using the direct-only value function, and Lemma~\ref{lem:propagate} shows that the staged advantage keeps its sign past that point under the true value function.

\subsection{Expected Surpluses of Benchmark Policies \label{sec_ES}}

Under the direct-only policy the project completes by $T$ with probability \eqref{eq:PD} and remains in operation for expected time $(1 - e^{-\ld T})/\ld$, so its expected surplus is $\mathcal{W}^D(T) = (\Pi - c/\ld)(1 - e^{-\ld T})$.
Under the staged-only policy the completion probability is \eqref{eq:PS} and the expected time in operation is $(2/\ls)(1 - e^{-\ls T}) - T e^{-\ls (T+\Delta)}$, so
\begin{equation}
	\mathcal{W}^S(T,\Delta) = \left(\Pi - \dfrac{2c}{\ls}\right)(1 - e^{-\ls T}) - \ls\left(\Pi - \dfrac{c}{\ls}\right) T e^{-\ls (T+\Delta)}. \label{eq_WS_def}
\end{equation}

\subsection{Proof of Lemma \ref{lem:crossing} \label{appendix_prop_seq_MPS_of_direct}}

\begin{proof}[Proof of Lemma \ref{lem:crossing}]
	Observe that $\mathcal{P}^D(T) \ge \mathcal{P}^S (T,0) $ is equivalent to $(1+\ls T) \ge e^{(\ls - \ld) T}$.
	Equality holds at $T=0$. The left-hand side linearly increases with slope $\ls$, while the right-hand side is strictly convex and increasing, with an initial slope at $T=0$ of $\ls - \ld \in (0, \ls)$. Therefore, for sufficiently small $T$, $\mathcal{P}^D(T) > \mathcal{P}^{S} (T,0) $, but there exists a unique cutoff $\check{T}>0$ equating the two sides.
	Thus, $\mathcal{P}^D(T) > \mathcal{P}^S (T,0)$ for all $T < \check{T}$, and $\mathcal{P}^D(T) < \mathcal{P}^S(T,0)$ for all $T > \check{T}$.
\end{proof}

\subsection{Proof of Proposition \ref{prop_benchmark_no_loss}} \label{app:proof_prop1}

\paragraph{Value functions and the HJB equation}

Let $W^1_x$ denote the expected surplus once the milestone is delivered with $x$ units of time remaining. By the same steps,
\begin{equation}
	W^{1}_x \equiv \left ( \Pi - \dfrac{c}{\ls} \right ) \cdot (1 - e^{-\ls x}).	\label{eq_W1}
\end{equation}
If the milestone arrives with $z$ units of time remaining, the deadline extends by $\Delta$, so the continuation surplus is $W^1_{z+\Delta}$.

Before the milestone arrives, the optimal expected surplus $W^{0,\Delta}_z$ with $z$ units of time remaining satisfies
\begin{equation}
	\dot{W}^{0,\Delta}_z = \max_{ a_z \in \{0,1\} } \left [ \ld a_z \cdot (\Pi - W^{0,\Delta}_z) + \ls (1-a_z) \cdot (W^1_{z+\Delta} - W^{0,\Delta}_z  ) - c \right ], \tag{HJB$_W$} \label{eq_HJB_W}
\end{equation}
with $W^{0,\Delta}_0 = 0$, since the project is abandoned at the deadline.

If $w : [0,T] \to \mathbb{R}$ is differentiable, satisfies \eqref{eq_HJB_W}, and has $w(0) = 0$, then $w(z) = W^{0,\Delta}_z$. To see this, fix any measurable policy $a$ and let $J$ be its expected surplus, which solves \eqref{eq_HJB_W} with the maximization replaced by $a_z$. Then $D \equiv w - J$ satisfies $\dot D_z \ge -k_z D_z$, where $k_z \equiv \ld a_z + \ls (1-a_z)$, and $D_0 = 0$, so $D \ge 0$; equality holds for a policy attaining the maximum.

\paragraph{The staged advantage}

For a continuation value $W$, define the net flow advantage of the staged route over the direct route,
\begin{equation}
	\Lambda(z; W) \equiv \ls \left( W^1_{z+\Delta} - W \right) - \ld \left( \Pi - W \right) = \ls W^1_{z+\Delta} - \ld \Pi - (\ls - \ld) W .
	\label{eq_advantage}
\end{equation}
The staged route attains the maximum in \eqref{eq_HJB_W} at $z$ if and only if $\Lambda(z; W^{0,\Delta}_z) \ge 0$. Two observations organize the proof. First, because $\ls > \ld$, the map $W \mapsto \Lambda(z;W)$ is strictly decreasing: a higher continuation value makes the direct route relatively more attractive, since the direct route delivers $\Pi$ outright whereas the staged route only advances the project by one stage. Second, $\Lambda$ must be evaluated at the value function that actually prevails at $z$. Substituting the direct-only value $\mathcal{W}^D(z)$ is legitimate only where the direct route is in fact used, and it \textit{overstates} the staged advantage elsewhere. Lemma \ref{lem:switch_point} locates the switch point using $\mathcal{W}^D$, and Lemma \ref{lem:propagate} then propagates the comparison beyond it using the correct value function.

\paragraph{The one-switch value function}

Fix a switching threshold $Z \in [0,T]$ in remaining time: the direct route is used when $z < Z$ and the staged route when $z \ge Z$, which is the one-switch policy with intermediate deadline $S = T - Z$. Let $\mathcal{W}^{SD}_Z(z,\Delta)$ denote its expected surplus with $z$ units of time remaining. It satisfies
\begin{align}
	& \dot{\mathcal{W}}^{SD}_{Z} (z,\Delta) = \ld \left ( \Pi - \mathcal{W}^{SD}_{Z}(z,\Delta) \right ) - c && \text{for } z < Z, \label{diffeq_direct} \\
	& \dot{\mathcal{W}}^{SD}_{Z} (z,\Delta) = \ls \left ( W^{1}_{z+\Delta} - \mathcal{W}^{SD}_{Z}(z,\Delta) \right ) - c && \text{for } z \ge Z, \label{diffeq_staged}
\end{align}
and solving with $\mathcal{W}^{SD}_{Z}(0,\Delta) = 0$ gives $\mathcal{W}^{SD}_{Z}(z,\Delta) = \mathcal{W}^D(z)$ for $z < Z$ and, for $z \ge Z$,
\begin{equation}
	\begin{split}
		\mathcal{W}^{SD}_{Z}(z,\Delta) = {} & \mathcal{W}^D(Z)\, e^{-\ls (z-Z)} + \left(\Pi - \dfrac{2c}{\ls}\right)\left(1 - e^{-\ls (z-Z)}\right) \\
		& - (\ls \Pi - c)(z-Z)\, e^{-\ls (z+\Delta)} .
	\end{split}
	\label{eq_WSD}
\end{equation}
The two benchmark policies are the endpoints of this family: $\mathcal{W}^{SD}_{0}(z,\Delta) = \mathcal{W}^{S}(z,\Delta)$ is the staged-only surplus and $\mathcal{W}^{SD}_{T}(z,\Delta) = \mathcal{W}^{D}(z)$ is the direct-only surplus. We prove the proposition by exhibiting a $Z \in [0,T]$ for which $\mathcal{W}^{SD}_{Z}(\cdot,\Delta)$ solves \eqref{eq_HJB_W}.

\paragraph{Optimal route at the deadline}

Since $W^{0,\Delta}_0 = 0$, the staged route is preferred at the deadline if and only if $\Lambda(0;0) \ge 0$, that is,
\begin{equation}
	\ld \Pi \le (\ls \Pi - c) \cdot \left( 1- e^{-\ls \Delta} \right).
	\label{ineq_deadline}
\end{equation}
Under $\ls = 2\ld$, \eqref{ineq_deadline} holds if and only if $\Delta \ge \bar{\Delta}$.

\begin{lem}[Locating the switch point]	\label{lem:switch_point}
	Suppose $\ls = 2\ld$ and $\Delta < \bar{\Delta}$, and set $\hat{T} \equiv 2 ( \bar{\Delta} - \Delta )$. Then $\hat{T} > 0$ and
	(i) $\Lambda \left( z; \mathcal{W}^D(z) \right) < 0$ for all $z < \hat{T}$; and
	(ii) $\Lambda \left( \hat{T}; \mathcal{W}^D(\hat{T}) \right) = 0$.
\end{lem}

\begin{proof}[Proof of Lemma \ref{lem:switch_point}]
	Substituting \eqref{eq_W1} and $\mathcal{W}^D(z) = (\Pi - c/\ld)(1-e^{-\ld z})$ into \eqref{eq_advantage} and writing $x \equiv e^{-\ld z} \in (0,1]$,
	\begin{align}
		\Lambda_D(x) \equiv \Lambda\left(z; \mathcal{W}^D(z)\right)  = ~ & (\ls \Pi - c) \left( 1 - e^{-\ls \Delta} x^{\ls/\ld} \right) - \ld \Pi \notag  \\
		&- (\ls - \ld) \left( \Pi - \frac{c}{\ld} \right) (1-x).
		\label{eq:Lambda_x}
	\end{align}
	Under $\ls = 2\ld$ the exponent $\ls/\ld$ equals $2$ and the constant terms cancel, so \eqref{eq:Lambda_x} reduces to the quadratic
	\begin{equation}
		\tilde{\Lambda}(x) \equiv  x \left[ (\ld \Pi - c) - (\ls \Pi - c) e^{-\ls \Delta} x \right] .
		\label{eq:Lambda_quadratic}
	\end{equation}
	Since $\pi > 1$, $\ld \Pi - c > 0$ and $\ls \Pi - c > 0$, so $\tilde{\Lambda}$ is strictly concave with roots $0$ and
	\begin{equation}
		\hat{x} \equiv \dfrac{ \ld \Pi - c }{\ls \Pi - c} \cdot e^{ \ls \Delta}.	\label{eq:xhat}
	\end{equation}
	Equality in \eqref{ineq_deadline} defines $\bar{\Delta}$, and under $\ls = 2\ld$ it reads $e^{-\ls \bar{\Delta}} = ( \ld \Pi - c ) / ( \ls \Pi - c )$, the constant multiplying $e^{\ls \Delta}$ in \eqref{eq:xhat}. Hence $\hat{x} = e^{ - \ls \left ( \bar{\Delta} - \Delta \right ) } $, so $\hat{x} < 1$ precisely when $\Delta < \bar{\Delta}$. Thus $\tilde{\Lambda}(\hat{x}) = 0$ and $\tilde{\Lambda}(x) < 0$ for all $\hat{x} < x \le 1$.
	
	Taking logarithms in $\hat{x} = e^{ - \ls ( \bar{\Delta} - \Delta ) }$ and using $\ls = 2\ld$, $\hat{T} \equiv -\log(\hat{x})/\ld = 2 ( \bar{\Delta} - \Delta ) > 0$.
	Because $x = e^{-\ld z}$ is strictly decreasing in $z$, $z < \hat{T}$ is equivalent to $x > \hat{x}$, which yields (i); and $\tilde{\Lambda}(\hat{x}) = 0$ yields (ii).
\end{proof}

\begin{lem}[Propagating past the switch point] \label{lem:propagate}
	Suppose $\ls = 2\ld$ and $\Lambda \left( Z; \mathcal{W}^D(Z) \right) \ge 0$ for some $Z \ge 0$. Then $\Lambda \left( z; \mathcal{W}^{SD}_{Z}(z,\Delta) \right) \ge 0$ for all $z > Z$.
\end{lem}

\begin{proof}[Proof of Lemma \ref{lem:propagate}]
	For $z > Z$ write $y \equiv e^{-\ls (z-Z)} \in (0,1)$ and $\kappa \equiv \left( \Pi - c/\ls \right) e^{-\ls (Z+\Delta)} > 0$. Rearranging \eqref{eq_WSD} and \eqref{eq_W1} gives
	\begin{align*}
		\mathcal{W}^{SD}_{Z} (z,\Delta) &= \mathcal{W}^D (Z) + \left ( \Pi - \dfrac{2c}{\ls} - \mathcal{W}^D (Z) \right ) (1-y) + \kappa \log (y) \, y , \\
		W^1_{z+\Delta} &= W^{1}_{Z+\Delta} + \left ( \Pi - \dfrac{c}{\ls} - W^{1}_{Z+\Delta} \right ) (1 - y) .
	\end{align*}
	Substituting these into \eqref{eq_advantage} and collecting terms, $\Lambda \left( z; \mathcal{W}^{SD}_{Z}(z,\Delta) \right) = \Lambda_{SD}(y)$, where
    \begin{align}
        \Lambda_{SD}(y) & \equiv \Lambda \left( Z; \mathcal{W}^D(Z) \right) + h \cdot (1-y) - (\ls - \ld) \, \kappa \log (y) \, y  , \label{eq:Lambda2} \\	
        h & \equiv \ls \left ( \Pi - \dfrac{c}{\ls} - W^1_{Z+\Delta} \right ) - (\ls - \ld) \left ( \Pi - \dfrac{2c}{\ls} - \mathcal{W}^D (Z) \right ) . \notag
    \end{align}
	Note that $\mathcal{W}^{SD}_{Z}$ enters \eqref{eq_advantage} with coefficient $-(\ls - \ld)$, which is what the final term of \eqref{eq:Lambda2} records. Differentiating twice, $\Lambda_{SD}''(y) = -(\ls - \ld) \kappa / y < 0$,
	so $\Lambda_{SD}$ is strictly concave on $(0,1)$. At the upper endpoint, $\Lambda_{SD}(1) = \Lambda \left( Z; \mathcal{W}^D(Z) \right) \ge 0$ by hypothesis. At the lower endpoint, $\log(y) \, y \to 0$ and
	$\lim_{y \to 0} \Lambda_{SD}(y) = \Lambda ( Z; \mathcal{W}^D(Z) ) + h = (\ls - 2\ld) c/\ls = 0$, where the final equality uses $\ls = 2\ld$. Strict concavity together with $\Lambda_{SD}(1) \ge 0$ and $\lim_{y \to 0} \Lambda_{SD}(y) = 0$ implies $\Lambda_{SD}(y) \ge 0$ for all $y \in (0,1)$, which is the claim.
\end{proof}

\begin{proof}[Proof of Proposition \ref{prop_benchmark_no_loss}]
    \textbf{ (a) Long extension ($\Delta \ge \bar{\Delta}$).} Since $\mathcal{W}^D(0) = 0$, \eqref{ineq_deadline} gives $\Lambda \left( 0; \mathcal{W}^D(0) \right) \ge 0$. Applying Lemma \ref{lem:propagate} with $Z = 0$ yields $\Lambda \left( z; \mathcal{W}^{S}(z,\Delta) \right) \ge 0$ for all $z > 0$, so the staged branch attains the maximum in \eqref{eq_HJB_W} at every $z$. By \eqref{diffeq_staged}, $\mathcal{W}^{S}(\cdot,\Delta) = \mathcal{W}^{SD}_{0}(\cdot,\Delta)$ therefore solves \eqref{eq_HJB_W} on $\mathbb{R}_+$ with the correct boundary condition, and the staged-only policy is optimal.

    \noindent
    \textbf{(b) Short extension ($\Delta < \bar{\Delta}$).} Let $\hat{T}$ be as in Lemma \ref{lem:switch_point}.
		
		If $T < \hat{T}$, then Lemma \ref{lem:switch_point}(i) gives $\Lambda \left( z; \mathcal{W}^D(z) \right) < 0$ for all $z \in [0,T]$, so the direct branch attains the maximum throughout. By \eqref{diffeq_direct}, $\mathcal{W}^D$ solves \eqref{eq_HJB_W} on $[0,T]$ and the direct-only policy is optimal.
		
		If $T \ge \hat{T}$, consider $\mathcal{W}^{SD}_{\hat{T}}$. For $z \le \hat{T}$ it coincides with $\mathcal{W}^D(z)$, and Lemma \ref{lem:switch_point}(i) shows the direct branch attains the maximum there. At $z = \hat{T}$, Lemma \ref{lem:switch_point}(ii) delivers both value matching and smooth pasting, so $\mathcal{W}^{SD}_{\hat{T}}$ is continuously differentiable at $\hat{T}$. That same condition supplies the hypothesis of Lemma \ref{lem:propagate} at $Z = \hat{T}$, whence $\Lambda \left( z; \mathcal{W}^{SD}_{\hat{T}}(z,\Delta) \right) \ge 0$ and the staged branch attains the maximum for all $z > \hat{T}$. Hence $\mathcal{W}^{SD}_{\hat{T}}$ is differentiable, satisfies \eqref{eq_HJB_W} on $[0,T]$, and vanishes at $z=0$; by the verification argument it is the value function, and the one-switch policy with intermediate deadline $S = T - \hat{T}$ is optimal.
\end{proof}

\section{Proofs for Section \ref{sec:agency} \label{OAsec:proof-opt-contract-noloss} }

This appendix proves Proposition~\ref{prop:value_function_no_loss} and Theorem~\ref{thm:opt_contract_no_loss}. Appendix~\ref{sec:proof_prop2_main} proves Proposition~\ref{prop:value_function_no_loss} by a verification argument in four steps; the supporting lemmas are proved in Online Appendix~\ref{OAsec:recursive}. In what follows, $V^D(u) \equiv \mathcal{W}^D(u/\phi) - u$ and $V^{SD}(u \mid u_1) \equiv \mathcal{W}^{SD}_{u_1/\phi}(u/\phi, 1/\ls) - u$ are the principal's payoffs from the direct-only and one-switch contracts that deliver the agent $u$ under binding incentive conditions.

\subsection{Proof of Proposition \ref{prop:value_function_no_loss}\label{sec:proof_prop2_main}}

\paragraph{Step 1: The principal's problem}
Let $u$ denote the agent's continuation utility before either output arrives; it evolves according to \eqref{eq_PK_0} (Online Appendix~\ref{sec_recursive}). Conditions \eqref{eq:ICS} and \eqref{eq:ICD} give the pointwise incentive condition
\begin{equation}
	(R_t - u_t)\ld a_t + (u^t_M - u_t) \ls (1-a_t) \ge \phi ,  			\tag{IC}	\label{eq_IC}
\end{equation}
which suffices for incentive compatibility (Lemma~\ref{lem_u_HJB}). Let $V(u)$ denote the principal's value when she has promised the agent $u$, with $V(0) = 0$. Expanding $V$ over an interval of length $dt$ gives the HJB equation
\begin{align*}
	0= \max_{ R, u_M, a }
	\mathcal{J} (V(\cdot), R, u_M, a  ) \tag{HJB$ _V $}  , \label{eq_principal_0_HJB}
\end{align*}
where
\begin{align}
	\mathcal{J} (V(\cdot), R, u_M, a ) \equiv &-c + (\Pi-R-V(u))\ld a + (V_M(u_M)-V(u)) \ls (1-a)   \notag \\
	&- \left \{ (R-u) \ld a  +(u_M - u) \ls (1-a) \right \} \cdot   V'(u)	\label{def:eq_J}
\end{align}
and $V_M(w) \equiv W^1_{w/\phi} - w$ is the principal's value once the milestone has been delivered and the agent is promised $w$. A solution of \eqref{eq_principal_0_HJB} subject to \eqref{eq_IC} bounds what any incentive-compatible contract can earn.

\begin{lem}[Verification] \label{lem_verification}
	Suppose that a differentiable and concave function $ \tilde{V} $ solves \eqref{eq_principal_0_HJB} subject to \eqref{eq_IC} with the boundary condition $
	\tilde{V}(0)=0 $. Then, for any incentive-compatible contract $ \Gamma $ that delivers the agent $u$, $\tilde{V}(u) \ge \tilde{P}_0(\Gamma)$, the principal's expected payoff from $\Gamma$.
\end{lem}

Proposition~\ref{prop:value_function_no_loss} therefore reduces to exhibiting a concave, differentiable solution of \eqref{eq_principal_0_HJB} subject to \eqref{eq_IC}, together with a contract that attains it.

\paragraph{Step 2: A candidate value function}\label{sec:implementation}
By Section~\ref{sec:value_function}, promised utility evolves in the same way whichever route is assigned, so a contract with deadline $u/\phi$ delivers the agent exactly $u$ and the principal earns the benchmark surplus net of $u$.

\begin{lem}[Implementation]\label{lem_imple}
\begin{enumerate}[(a)]
		\item A direct-only contract with the deadline $ {u}/{\phi} $ implements a pair of expected payoffs of the principal and the agent $ (V^D(u),u) $.
		
		\item When $ 0 < u_1 < u  $, a one-switch contract with the intermediate deadline $ {(u-u_1)}/{\phi} $ and the final deadline $ {u}/{\phi} $ implements $ (V^{SD}(u|u_1),u) $.
		
		\item A staged-only contract with the deadline $ {u}/{\phi} $ implements $ (V^{SD}(u|0),u) $.
		
		\item The following differential equations hold:
		\begin{align}
			\phi {V^{D}}'(u) & = \ld \left ( \Pi - \dfrac{\phi}{\ld} - u - V^D(u) \right ) - c, \label{eq_diffeq_VD} \\
			\phi {V^{SD}}'(u|u_1) & = \ls \left ( V_M (u+ \tfrac{\phi}{\ls  }  ) - V^{SD}(u|u_1) \right ) - c. \label{eq_diffeq_VSD}
		\end{align}		
	\end{enumerate}
\end{lem}

By Proposition~\ref{prop_benchmark_no_loss}, $(\mathcal{V}(u),u)$ in \eqref{eq:value_function} is implemented by one of these contracts, and
$\mathcal{V}(u) = V^{D}(u)$ if $u < \hat{u}_1$ and $\mathcal{V}(u) = V^{SD}(u|\hat{u}_1)$ if $u \ge \hat{u}_1$,
where $\hat{u}_1 \equiv \phi \hat{T}$ if $1/\ls < \bar{\Delta}$ and $\hat{u}_1 \equiv 0$ otherwise.

\begin{lem}[Properties of the candidate value function]\label{lem:V_concave-and-1}
	Suppose that $\ls = 2\ld$. The following statements hold.
	\begin{enumerate}[(a)]
		\item if  $\hat{u}_1 >0$, $ {V^{SD}}' ( \hat{u}_1 | \hat{u}_1 ) = {V^D}' ( \hat{u}_1 ) $ and $ {V^{SD}}' ( u | u ) < {V^D}' ( u ) $ for all $u < \hat{u}_1$, and if $\hat{u}_1 = 0 $, $ {V^{SD}}'(0|0) \ge {V^D}'(0) $.
		
		\item $\mathcal{V }'(u) \ge -1  $ for all $u \ge 0 $.
		
		\item $\mathcal{V}$ is strictly concave, and hence $\overline{u}$ is unique.
	\end{enumerate}
	
\end{lem}

\paragraph{Step 3: Deviations}
It remains to check that slack incentives cannot improve upon $\mathcal{V}$. The two deviation functions are the objective $\mathcal{J}$ evaluated at $\mathcal{V}$ on each route:
\begin{align}
	L^D (u,R) \equiv & \mathcal{J} ( \mathcal{V}(\cdot), R, \cdot, 1 )= \ld (\Pi-R-\mathcal{V}(u)) -c - \ld(R-u){\mathcal{V}}'(u),	\label{eq:LDdef}      \\
	L^S (u,w) \equiv & \mathcal{J} ( \mathcal{V}(\cdot), \cdot, w, 0 )=  \ls (V_M(w)-\mathcal{V}(u))-c - \ls (w-u) {\mathcal{V}}'(u). \label{eq:LSdef}
\end{align}
Given $u$, maximizing $L^D(u,R)$ over $R \ge u + {\phi}/{\ld}$, and $L^S(u,w)$ over $w \ge u + {\phi}/{\ls}$, maximizes the right-hand side of \eqref{eq_principal_0_HJB} under \eqref{eq_IC} at $a = 1$ and $a = 0$, respectively.

\begin{lem}[No profitable slack]\label{lem_LS_no_loss}
	Suppose that $ \Pi > {c}/{\ld} $ and $ \ls = 2\ld $. Then, for any $u \ge 0 $, $ L^D(u,R) \le 0  $ for all $ R \ge u + {\phi}/{\ld} $, and $ L^S(u,w) \le 0 $ for all $ w \ge u + {\phi}/{\ls} $.	
\end{lem}

\paragraph{Step 4: Verification}
We combine Lemmas~\ref{lem_verification}--\ref{lem_LS_no_loss}.

\begin{proof}[Proof of Proposition \ref{prop:value_function_no_loss}]
	First, $\mathcal{J}$ vanishes at $\mathcal{V}$ under binding incentive conditions. When $u\ge  \hat{u}_1$, $\mathcal{V}(u) = V^{SD}(u|\hat{u}_1)$. Then, by \eqref{eq_diffeq_VSD}, $\mathcal{J} (V^{SD}(u|\hat{u}_1), \cdot, u+ \phi/\ls, 0 ) = 0$.
	Likewise, when $u < \hat{u}_1$, $\mathcal{V}(u) = V^{D}(u)$, and by \eqref{eq_diffeq_VD}, $\mathcal{J} (V^{D}(u), u + \phi/\ld, \cdot, 1 ) = 0$.
	
	Lemma \ref{lem_LS_no_loss} shows that $\mathcal{J}$ is nonpositive for any feasible deviations. Therefore, $\mathcal{V}$ solves \eqref{eq_principal_0_HJB} subject to \eqref{eq_IC}.
	
	The concavity of $\mathcal{V} $ is shown in Lemma \ref{lem:V_concave-and-1} (c). If $\hat{u}_1=0$, $\mathcal{V}(u) = V^{SD}(u|0)$ is differentiable for all $u \ge 0$. If $\hat{u}_1 >0$, $V^D(u)$ is differentiable for all $u < \hat{u}_1$ and $V^{SD}(u|\hat{u}_1)$ is differentiable for all $u > \hat{u}_1$. By Lemma \ref{lem:V_concave-and-1} (a), $\mathcal{V}$ is differentiable at $\hat{u}_1$ as well. Also note that $\mathcal{V}(0) =0$. Therefore, by Lemma \ref{lem_verification}, for any incentive compatible contract promising the agent $u$ units of utility, the principal's expected payoff is lower than or equal to $\mathcal{V}(u)$.
	
	Last, by Lemma \ref{lem_imple}, there exists a contract implementing $  (\mathcal{V}(u), u  )$. Therefore, $\mathcal{V}(u)$ is the most the principal can earn from an incentive-compatible contract that delivers the agent exactly $u$. 	
\end{proof}

\subsection{Proof of Theorem \ref{thm:opt_contract_no_loss} \label{sec:proof-thresholds}}

We first pin down the thresholds. Recall that $\pi_S$ solves ${1}/{\ls} = \bar{\Delta}$, which gives
\begin{equation}
	\dfrac{1}{\ls} = \dfrac{1}{\ls} \log \left [\dfrac{2\pi - 1 }{ \pi - 1 } \right ] \qquad \Leftrightarrow \qquad \pi_S = \dfrac{e-1}{e-2} \approx 2.392.  \label{eq:Pi_S_noloss}
\end{equation}

The threshold $\pi_D$ determines whether the switching point $\hat{u}_1$ lies below $\overline{u}$. Since $\mathcal{V}$ is strictly concave, $\hat{u}_1 \le \overline{u}$ if and only if $\mathcal{V}'(\hat{u}_1) \ge 0 $.
Using $V^D$ and \eqref{eq:xhat}, $\mathcal{V}'(\hat{u}_1) = {V^D}'(\hat{u}_1) = e (\ld \Pi - c)^2 / [ \phi (\ls \Pi - c) ] - 1$.
Setting the above equal to zero and discarding the smaller root, which lies below $1$, it follows that $\mathcal{V}'(\hat{u}_1) \ge 0 $ if and only if $\pi \ge \pi_D$, with $\pi_D$ as in \eqref{eq:pi_thresholds}.

\begin{lem}[Thresholds without efficiency loss] \label{lem:thresholds_noloss}
	When $\ls = 2\ld $, $\pi_D \in (\pi_F, \pi_S) $.
\end{lem}

\begin{proof}[Proof of Lemma \ref{lem:thresholds_noloss}]
	From $ \phi < c $, we have $\pi_D < (e+1+\sqrt{e+1})/e \approx 2.077$.
	Therefore, by \eqref{eq:Pi_S_noloss}, $\pi_D < \pi_S$.	
	Next, $\pi_D - \pi_F = [ \sqrt{\phi (c e + \phi)} - \phi (e-1) ] / (c e) > \phi ( \sqrt{e+1} - (e-1) ) / (c e)$, since $c > \phi$.
	Since $\sqrt{e+1} - (e-1) \approx 0.21 > 0 $, $\pi_D > \pi_F$.
\end{proof}

\begin{proof}[Proof of Theorem \ref{thm:opt_contract_no_loss}]
	The ordering $\pi_F < \pi_D < \pi_S$ is Lemma \ref{lem:thresholds_noloss}. By Proposition \ref{prop:value_function_no_loss}, $\mathcal{V}$ is strictly concave, so \eqref{eq_max_val} has a unique solution $\overline{u}$, and by Lemma \ref{lem_imple} some contract implements $( \mathcal{V}(\overline{u}), \overline{u} )$. It remains to locate $\overline{u}$ relative to $0$ and $\hat{u}_1$.
	
	\textit{Feasibility.} Since $\mathcal{V}$ is concave with $\mathcal{V}(0) = 0$, we have $\overline{u} > 0$ if and only if $\mathcal{V}'(0) > 0$. By \eqref{eq:value_function} and \eqref{eq_HJB_W}, $\mathcal{V}'(0) = \dot{\mathcal{W}}^*(0) / \phi - 1 \ge (\ld \Pi - c - \phi) / \phi$, with equality when the direct route is used at the deadline, i.e.\ for $\pi < \pi_S$. Hence $\mathcal{V}'(0) > 0$ if and only if $\pi > 1 + \phi/c = \pi_F$, since $\pi_S > \pi_F$ makes it positive for $\pi \ge \pi_S$ as well. For $\pi < \pi_F$ we have $\overline{u} = 0$ and no contract is offered, which is part~\ref{prop:opt_contract_no_loss_infeasible}.
	
	\textit{Staging throughout.} By Proposition \ref{prop_benchmark_no_loss} the benchmark uses the direct route only when the time remaining is below $\hat{T} = 2 ( \bar{\Delta} - \Delta )$, and binding incentive conditions fix $\Delta = 1/\ls$. Hence $\hat{u}_1 = \phi \hat{T} = 2 \phi ( \bar{\Delta} - 1/\ls )^{+}$,
	which vanishes precisely when $\bar{\Delta} \le 1/\ls$, that is, by \eqref{eq:Pi_S_noloss}, when $\pi \ge \pi_S$. For such $\pi$ the staged region is all of $\mathbb{R}_+$ and the implementing contract is staged-only, which is part~\ref{prop:opt_contract_no_loss_staged}.
	
	\textit{The intermediate cases.} Let $\pi_F < \pi < \pi_S$, so that $\overline{u} > 0$ and $\hat{u}_1 > 0$. Concavity of $\mathcal{V}$ gives $\overline{u} > \hat{u}_1$ if and only if $\mathcal{V}'(\hat{u}_1) > 0$, which by \eqref{eq:pi_thresholds} holds if and only if $\pi > \pi_D$. When $\pi \in (\pi_D, \pi_S)$ the contract begins in the staged region and crosses into the direct region at $\hat{u}_1$, so it is a one-switch contract, which is part~\ref{prop:opt_contract_no_loss_oneswitch}. When $\pi \in (\pi_F, \pi_D)$ the contract never leaves the direct region, which is part~\ref{prop:opt_contract_no_loss_direct}.
\end{proof}

\section{Proof of Theorem \ref{thm:opt_contract_loss}\label{app:proof_thm_loss}}

This appendix isolates the crossing property behind the two-switch bound and assembles the proof of Theorem~\ref{thm:opt_contract_loss}. Online Appendix~\ref{OAsec:proof_loss} proves Proposition~\ref{prop_planner_loss} and constructs the value function under an efficiency loss (Proposition~\ref{prop:value_function_loss}).

\subsection{The Crossing Property\label{app:crossing}}

Throughout this subsection we assume $\ld < \ls < 2 \ld$, i.e.\ $0 < \eta < 1$. For a candidate surplus function $w$ it is convenient to abbreviate the gap defined in \eqref{eq_advantage} as
\begin{equation}\label{eq:Lambda_functional}
	\Lambda_z [w] \equiv \Lambda \left( z; w(z) \right) = \ls \left ( W^1_{z+\Delta} - w(z) \right ) - \ld \left ( \Pi - w(z) \right ) ,
\end{equation}
the difference between the two branches of \eqref{eq_HJB_W}: the staged route attains the maximum in \eqref{eq_HJB_W} at $z$ if and only if $\Lambda_z[w] \ge 0$. The two substituted forms used in the proof of Proposition \ref{prop_benchmark_no_loss} are $\Lambda_{D}(x)$ of \eqref{eq:Lambda_x}, obtained by setting $w = \mathcal{W}^D$ and $x = e^{-\ld z}$, and $\Lambda_{SD}(y)$ of \eqref{eq:Lambda2}, obtained by setting $w = \mathcal{W}^{SD}_Z$ and $y = e^{-\ls (z-Z)}$.

The proof of Proposition \ref{prop_benchmark_no_loss} draws its conclusions from $\ls = 2\ld$ in exactly two places, both through the same fact: the two substituted forms satisfy
\begin{equation}\label{eq:limits}
	\lim_{x \rightarrow 0} \Lambda_{D} (x) = \dfrac{\ls - 2\ld}{\ld} \cdot c
	\qquad \text{and} \qquad
	\lim_{y \rightarrow 0} \Lambda_{SD} (y) = \dfrac{\ls - 2\ld}{\ls} \cdot c ,
\end{equation}
and both vanish at $\ls = 2\ld$, which is what allows each of Lemmas \ref{lem:switch_point} and \ref{lem:propagate} to conclude that a sign holds on an entire half-line.\footnote{The knife-edge is also what reduces $\Lambda_{D}$ to the quadratic \eqref{eq:Lambda_quadratic} and hence delivers $\hat{x}$ in closed form. Under an efficiency loss the thresholds are characterized implicitly from \eqref{eq:Lambda_x}.} When $\ls < 2\ld$ both limits are strictly negative, and each conclusion weakens in the same way, from a sign to a single crossing. The following lemma converts these two single crossings into a policy.

\begin{lem}[Crossing rate]\label{lem_crossing_rate}
	Let $w$ be differentiable on an interval $I \subseteq \mathbb{R}_+$ and satisfy either \eqref{diffeq_direct} or \eqref{diffeq_staged} on $I$. Then at every $z \in I$ with $\Lambda_z[w] = 0$,
	$d \Lambda_z [w]/dz = \Phi (z) \equiv \ls ( \ls - \ld ) ( \Pi - W^1_{z+\Delta} ) - \ld c$, irrespective of which of the two equations $w$ satisfies. Moreover $\Phi$ is strictly decreasing, with $\lim_{z \rightarrow \infty} \Phi (z) = ( \ls - 2 \ld ) c < 0$.
\end{lem}

\begin{proof}[Proof of Lemma \ref{lem_crossing_rate}]
	From \eqref{eq_W1}, $d W^1_{z+\Delta}/dz = \ls ( \Pi - c/\ls - W^1_{z+\Delta} )$, so
	$d \Lambda_z [w]/dz = \ls^2 ( \Pi - c/\ls - W^1_{z+\Delta} ) - ( \ls - \ld ) \dot{w} (z)$.
	At a point with $\Lambda_z[w] = 0$ the two routes' flow gains coincide, $\ls ( W^1_{z+\Delta} - w(z) ) = \ld ( \Pi - w(z) )$, so the gain still outstanding after a milestone is
	\begin{equation*}
		\Pi - W^1_{z+\Delta} = \Big( 1 - \frac{\ld}{\ls} \Big) \big( \Pi - w(z) \big) = \Big( \frac{\ls}{\ld} - 1 \Big) \big( W^1_{z+\Delta} - w(z) \big) .
	\end{equation*}
	Substituting the first form into \eqref{diffeq_direct} and the second into \eqref{diffeq_staged} gives, in both cases, $( \ls - \ld ) \dot{w}(z) = \ls \ld ( \Pi - W^1_{z+\Delta} ) - ( \ls - \ld ) c$,
	and the expression for $\Phi$ follows. Since $W^1_{z+\Delta}$ is strictly increasing in $z$ and converges to $\Pi - c/\ls$, the function $\Phi$ is strictly decreasing with limit $\ls(\ls-\ld)\, c/\ls - \ld c = (\ls - 2\ld) c$, which is negative because $\ls < 2 \ld$.
\end{proof}

\begin{cor}[No return]\label{cor_no_return}
	Suppose $w$ satisfies \eqref{diffeq_direct} on $[z_0, \infty)$, with $\Lambda_{z_0}[w] = 0$ and $\Phi (z_0) < 0$. Then $\Lambda_z[w] < 0$ for all $z > z_0$.
\end{cor}

\begin{proof}[Proof of Corollary \ref{cor_no_return}]
	Since $\Phi$ is strictly decreasing, $\Phi(z) < 0$ for all $z \ge z_0$. By Lemma \ref{lem_crossing_rate} the derivative of $\Lambda_z[w]$ at $z_0$ equals $\Phi(z_0) < 0$, so $\Lambda_z[w] < 0$ for $z$ slightly above $z_0$. Suppose $\Lambda_z[w] = 0$ for some $z > z_0$ and let $z_1$ be the smallest such point. Then $\Lambda_z[w] < 0$ on $(z_0, z_1)$ and $\Lambda_{z_1}[w] = 0$, so the derivative at $z_1$ is non-negative; but Lemma \ref{lem_crossing_rate} gives $\Phi(z_1) < 0$, a contradiction.
\end{proof}

\subsection{Assembling the Proof\label{oa:proof_thm_loss}}

\begin{proof}[Proof of Theorem \ref{thm:opt_contract_loss}]
	\textbf{(a)} By Proposition \ref{prop:value_function_loss} the optimal contract assigns the direct route on $[0,\hat{u}_1)$, the staged route on $(\hat{u}_1,\hat{u}_2)$, and the direct route on $(\hat{u}_2,\infty)$. Under binding incentive conditions promised utility declines at the constant rate $\phi$ until the milestone, after which no route is assigned, so $u_t$ crosses each threshold at most once while a route is assigned. The route can therefore change at most twice.
	
	\textbf{(b)} Fix an optimal contract and let $\overline{u}$ solve \eqref{eq_max_val}. Before the milestone, promised utility declines from $\overline{u}$ to zero, so the routes assigned are those prevailing on $[0,\overline{u}]$. If $\overline{u} = 0$ the principal offers no contract and the project is infeasible. Otherwise the contract passes, in decreasing order of $u$, through the regions that $[0,\overline{u}]$ meets, switching at calendar time $T - \hat{u}_i/\phi$ whenever $u_t$ crosses $\hat{u}_i$. The six possibilities are the rows of Table \ref{tab:taxonomy}. In every case the reward schedules follow from binding incentive conditions exactly as in Lemma \ref{lem_imple}, since those conditions do not involve $\eta$.
\end{proof}


\clearpage
\setcounter{section}{0}
\renewcommand{\thesection}{OA.\arabic{section}}
\renewcommand{\theHsection}{OA.\arabic{section}}

\begin{center}
{\Large\bfseries Online Appendix}
\end{center}

\section{Omitted Proofs of Section \ref{sec:agency}\label{OAsec:recursive}}

This section proves the lemmas on which the proof of Proposition~\ref{prop:value_function_no_loss} in Appendix~\ref{sec:proof_prop2_main} rests. Online Appendix~\ref{sec_recursive} sets the problem up recursively: it computes the two parties' expected payoffs, shows that the pointwise condition \eqref{eq_IC} suffices for incentive compatibility, derives the Hamilton--Jacobi--Bellman equation \eqref{eq_principal_0_HJB}, and proves the verification lemma (Lemma~\ref{lem_verification}). Online Appendix~\ref{sec:omitted_B} proves Lemmas~\ref{lem_imple}--\ref{lem_LS_no_loss}, which construct the candidate value function and rule out profitable deviations.

\subsection{Recursive Formulation and Proof of Lemma \ref{lem_verification} \label{sec_recursive}}

\subsubsection{Expected Payoffs and Incentive Compatibility}

We first present the two parties' expected payoffs given the agent's effort schedule.

\paragraph{Post-milestone payoffs}
We begin with the subgame where the interim milestone is delivered at time $ t $. Let $u^t_M$ denote the agent's continuation utility, his expected payoff from working until completion or the deadline $T^t$.

Since this subgame only requires one more success, it is identical to the single-stage benchmark of \cite{green2016breakthroughs}.
They show that the principal's value function $V_M$ is characterized as follows:
\begin{equation}
	V_M(u_M^t) = W^1_{u_M^t/\phi}- u_M^t =  \left (\Pi - \dfrac{c}{\ls}  \right ) \left ( 1  - e^{-\frac{\ls}{\phi}u_M^t} \right ) - u_M^t . \label{eq_def_VS}
\end{equation}

\paragraph{Expected payoffs at time $0$}

Let $\mathcal{B} \equiv \{ \{\beta_t\}_{0 \le t \le T} : \beta_t \in \{0,1\} \}$ be the agent's admissible effort schedules before completion or the milestone. Given the route $a = \{a_t\}_{0 \le t \le T}$ and effort $\beta$, nothing has arrived by $\tau$ with probability $f(a,\beta;0,\tau)$, where $f(a,\beta; t, \tau) \equiv e^{- \ld \int_{t}^{\tau} a_s \beta_s ds - \ls \int_{t}^{\tau} (1-a_s) \beta_s ds }$, and completion and the milestone arrive at $\tau$ with densities $\ld a_\tau \beta_\tau f(a,\beta;0,\tau)$ and $\ls (1-a_\tau) \beta_\tau f(a,\beta;0,\tau)$. Given $\Gamma$ and $\beta$, and assuming the agent follows the recommendation in the updated contract, the time-$0$ expected payoffs of the principal and the agent are
\begin{align*}
	P_0 ( \beta, \Gamma ) \equiv & \int_{0}^{T} \left \{ ( \Pi - R_\tau) \ld a_\tau \beta_\tau + V_M(u_M^\tau ) \ls (1-a_\tau) \beta_\tau - c \right \} f(a,\beta;0,\tau) \, d\tau , \\
	U_0 ( \beta, \Gamma) \equiv & \int_{0}^{T} \left \{ R_\tau \ld a_\tau \beta_\tau + u_M^\tau \ls (1-a_\tau)\beta_\tau + \phi (1-\beta_\tau) \right \} f(a,\beta;0,\tau) \, d\tau .
\end{align*}
We write $\tilde{f}(a;t,\tau)$ for $f$ with $\beta \equiv 1$, and $\tilde{P}_0(\Gamma)$ and $\tilde{U}_0(\Gamma)$ for the payoffs when the agent follows the recommendation.

\paragraph{Incentive Compatibility}
Using the terms defined above, we define incentive compatibility (IC) of contracts as follows.

\begin{defn} \label{defn:IC}
	A contract $ \Gamma = \left \{ T, \{a_t, R_t, \hat{\Gamma}^t\}_{0\le t \le T}  \right \} $ is \textit{incentive compatible} if	
	$\tilde{U}_0 (\Gamma) \ge U_0 (\beta,\Gamma)$	for all $\beta \in \mathcal{B}$.
\end{defn}

The objective of the principal is to find a contract $ \Gamma $ that maximizes her ex ante expected payoff $ \tilde{P}_0 (\Gamma) $ subject to the incentive compatibility constraint and the limited liability constraints $ R_\tau \ge 0 $ for all $\tau \in [0,T]$ and $R^t_\tau \ge 0$ for all $t \in [0,T]$ and $\tau \in [t,T^t]$. Designate such a contract as an \textit{optimal contract}.

\subsubsection{The Agent's Problem \label{sec:agent_problem}}

Given a contract $\Gamma$, define the continuation utility when the interim milestone is delivered at $t$ as $u^t_M = \tilde{U}^t( \hat{\Gamma}^t )$ and the continuation utility at $t$ when neither the project is completed nor the interim milestone is delivered as
\begin{equation*}
	u_t = \tilde{U}_t (\Gamma) \equiv \int_{t}^{T} \left \{ R_\tau \cdot \ld a_\tau + u^\tau_M \cdot \ls(1-a_\tau)  \right \} \cdot \tilde{f}(a;t,\tau) d\tau .
\end{equation*}
Observe that
\begin{equation}
	0=  \dot {u}_t +  (R_t-u_t) \ld a_t + (u_M^t - u_t) \ls (1-a_t)  \tag{HJB$ _{PK} $}
	\label{eq_PK_0}
\end{equation}
where  $ \dot{u}_t \equiv du_t/dt $.

Conditions \eqref{eq:ICS} and \eqref{eq:ICD} combine into the pointwise condition \eqref{eq_IC} of Appendix~\ref{sec:proof_prop2_main}. The following lemma shows that it suffices for incentive compatibility as defined in Definition~\ref{defn:IC}.

\begin{lem}[Sufficient condition for incentive compatibility]\label{lem_u_HJB}
	Given a contract $ \Gamma $, suppose that there exists a differentiable process $ \{u_t\}_{0\le t \le T} $ satisfying \eqref{eq_PK_0} and $ u_T=0 $, and \eqref{eq_IC} holds for $0 \le t \le T$.
	Then, $\Gamma$ is incentive compatible.
\end{lem}

\begin{proof}[Proof of Lemma \ref{lem_u_HJB}]
	Fix $\beta \in \mathcal{B}$. By \eqref{eq_PK_0}, \eqref{eq:ICS} and \eqref{eq:ICD},
	\begin{equation*}
		\dfrac{d}{dt}\left [ - u_t f(a,\beta;0,t) \right ] \ge \left [ \left (R_t \ld {a}_t + u_M^t \ls(1 - {a}_t) \right )\beta_t + \phi (1- \beta_t) \right ] f(a,\beta;0,t),
	\end{equation*}
	with equality when $\beta \equiv 1$. Integrating over $[0,T]$ with $u_T = 0$ gives $u_0 \ge U_0(\beta,\Gamma)$, with equality at $\beta \equiv 1$; hence $\tilde{U}_0(\Gamma) = u_0 \ge U_0(\beta,\Gamma)$.
\end{proof}

\subsubsection{The Principal's Problem \label{sec:principal_problem}}
Let $V(u)$ denote the principal's value when the agent's continuation utility is $u$, with $V(0) = 0$. Expanding $V(u_{t+dt})$ over an interval of length $dt$ and using \eqref{eq_PK_0} gives the HJB equation \eqref{eq_principal_0_HJB} of Appendix~\ref{sec:proof_prop2_main}, with the objective $\mathcal{J}$ defined in \eqref{def:eq_J}. The following lemma justifies restricting effort and route assignments to $\{0,1\}$.

\begin{lem}[Bang-bang]\label{lem:bangbang}
	Suppose the agent's effort may take any value $\beta_t \in [0,1]$, and the principal's route assignment any value $a_t \in [0,1]$, interpreted as the intensity with which the direct route is worked, so that arrivals occur at rate $\ld \, a_t \beta_t$ on the direct route and $\ls ( 1 - a_t ) \beta_t$ on the staged route. Then:
	\begin{enumerate}[(a)]
		\item given any contract, the agent has an optimal effort process taking values in $\{0,1\}$; and
		\item the principal's value is unchanged if route assignments are restricted to $a_t \in \{0,1\}$, and public randomization over assignments does not improve upon it.
	\end{enumerate}
\end{lem}

\begin{proof}[Proof of Lemma \ref{lem:bangbang}]
	\textbf{(a)} Deriving the agent's Hamilton--Jacobi--Bellman equation as in the proof of Lemma \ref{lem_u_HJB}, but with the supremum taken over $[0,1]$,
	\begin{equation*}
		0 = \dot{U}_t + \sup_{\beta \in [0,1]} \left \{ \phi ( 1 - \beta ) + \beta \left [ ( R_t - U_t ) \ld \, a_t + ( u^t_M - U_t ) \ls ( 1 - a_t ) \right ] \right \} .
	\end{equation*}
	The maximand is affine in $\beta$, so the supremum is attained at $\beta = 0$ or $\beta = 1$; when the bracket equals $\phi$ every $\beta$ attains it, and $\beta = 1$ is among them.
	
	\noindent \textbf{(b)} Fix $u$ and $V$. By \eqref{def:eq_J}, $\mathcal{J} ( V(\cdot), R, u_M, a )$ is affine in $a$ for fixed $( R, u_M )$, and the constraint \eqref{eq_IC} is affine in $a$ as well. Hence
	\begin{equation*}
		g(a) \ \equiv \sup \left \{ \, \mathcal{J} ( V(\cdot), R, u_M, a ) \ : \ ( R, u_M ) \text{ satisfying } \eqref{eq_IC} \, \right \}
	\end{equation*}
	is a supremum of affine functions of $a$ and is therefore convex on $[0,1]$, so that $\sup_{a \in [0,1]} g(a) = \max \{ g(0), g(1) \}$: the maximum in \eqref{eq_principal_0_HJB} is attained at a pure assignment. Finally, a public randomization placing probability $\rho$ on the assignment $a'$ and $1-\rho$ on $a''$ delivers $\rho \, g(a') + ( 1 - \rho ) \, g(a'') \le \max \{ g(0), g(1) \}$, so randomizing over assignments cannot improve upon the best pure one.
\end{proof}

\subsubsection{Proof of Lemma \ref{lem_verification}}

Lemma~\ref{lem_verification}, stated in Appendix~\ref{sec:proof_prop2_main}, bounds the principal's payoff from any incentive-compatible contract by a solution of \eqref{eq_principal_0_HJB} subject to \eqref{eq_IC} with $V(0) = 0$.

\begin{proof}[Proof of Lemma \ref{lem_verification}]
	Fix a deterministic incentive-compatible contract $\Gamma$ with promised utility $u_t$, and let $\tilde{f}(a;0,t)$ be the probability that nothing has arrived by $t$. Evaluating \eqref{eq_principal_0_HJB} at the contract's terms and using \eqref{eq_PK_0} gives
	\begin{equation*}
		\frac{d}{dt} \big( - \tilde{f}(a;0,t)\, \tilde{V}(u_t) \big) \ge \tilde{f}(a;0,t) \big( (\Pi - R_t) \ld a_t + V_M(u_M^t) \ls (1-a_t) - c \big) .
	\end{equation*}
	Integrating over $[0,T]$ with $\tilde{f}(a;0,0) = 1$, $u_T = 0$ and $\tilde{V}(0) = 0$ yields $\tilde{V}(u_0) \ge \tilde{P}_0(\Gamma)$. This is the standard sufficiency argument for a deterministic control problem, applied to the state $(\tilde{f}, u)$ with value $\tilde{f}\,\tilde{V}(u)$. Proposition~\ref{prop:no_randomization} extends the bound to contracts that randomize.
\end{proof}

\subsection{Proofs of Lemmas \ref{lem_imple}--\ref{lem_LS_no_loss} \label{sec:omitted_B}}

\begin{proof}[Proof of Lemma \ref{lem_imple}]
	\textbf{(a)} Let $\Gamma_D(T)$ be the direct-only contract with deadline $T$, which pays $R_t = \phi ( T - t + 1/\ld )$. The process $u_t = \phi (T-t)$ satisfies $u_T = 0$ and \eqref{eq_PK_0} with $(R_t - u_t)\ld = \phi$, so it is the agent's continuation utility and $\tilde{U}_0(\Gamma_D(T)) = \phi T$. Since the two payoffs sum to the direct-only surplus, $\tilde{P}_0(\Gamma_D(T)) + \tilde{U}_0(\Gamma_D(T)) = \mathcal{W}^D(T)$, we have $\tilde{P}_0(\Gamma_D(u/\phi)) = \mathcal{W}^D(u/\phi) - u = V^D(u)$.

    \noindent \textbf{(b)} Let $\Gamma_{SD}(T_1,T)$ be the contract that switches from the staged to the direct route at $T_1$ and has deadline $T$. After a milestone at $t \le T_1$, the remaining contract is a single-stage contract at rate $\ls$ with deadline $T + 1/\ls$, so by the argument of part (a) it gives the agent $u_M^t = \phi(T + 1/\ls - t)$. Then $u_t = \phi(T-t)$ satisfies $u_T = 0$ and \eqref{eq_PK_0} with both incentive conditions binding, so $\tilde{U}_0(\Gamma_{SD}(T_1,T)) = \phi T$. The two payoffs sum to the one-switch surplus, $\tilde{P}_0(\Gamma_{SD}(T_1, T)) + \tilde{U}_0(\Gamma_{SD}(T_1, T)) = \mathcal{W}^{SD}_{T-T_1} (T, 1/\ls)$; setting $T = u/\phi$ and $T_1 = (u-u_1)/\phi$ gives the formula for $V^{SD}$ in (b).

    \noindent \textbf{(c)} A staged-only contract with deadline $T$ is the case $T_1 = T$ of part (b), so it implements $ (V^{SD}(u|0),u) $.

    \noindent \textbf{(d)} By construction, $\mathcal{W}^D$ satisfies \eqref{diffeq_direct} for all $T \ge 0$, and for any $u_1$, $\mathcal{W}^{SD}_{u_1/\phi}(\cdot, 1/\ls)$ satisfies \eqref{diffeq_staged} with $\Delta = 1/\ls$ for remaining time at least $u_1/\phi$.		
		Using the definitions of $V^D$, $V^{SD}$ and $V_M$, \eqref{eq_diffeq_VD} and \eqref{eq_diffeq_VSD} follow.
\end{proof}

\begin{proof}[Proof of Lemma \ref{lem:V_concave-and-1}]
	\textbf{(a)} Suppose that $\hat{u}_1 >0$, which implies that $ {1} / {\ls} < \bar{\Delta} $. Now set $\Delta = {1}/{\ls} $.
		In Lemma \ref{lem:switch_point},
		$\hat{T}$ is chosen to satisfy $\ld (\Pi - \mathcal{W}^D (\hat{T})) = \ls ( W^1_{\hat{T} + {1}/{\ls} } - \mathcal{W}^D(\hat{T})  )$ and $\ld (\Pi - \mathcal{W}^D (z) )> \ls (W^1_{z + {1}/{\ls}} - \mathcal{W}^D(z) )  $ for all $z < \hat{T}$.
		
		Using Lemma \ref{lem_imple} (d) and $\mathcal{W}^D(\hat{T}) = \mathcal{W}^{SD}_{\hat{T}} (\hat{T}, {1}/{\ls} ) $,
		we can derive that ${V^{SD}}'(\hat{u}_1|\hat{u}_1) = {V^{D}}'(\hat{u}_1)$ and ${V^{SD}}'(u | u) < {V^{D}}'(u)$ for all $u < \hat{u}_1$.
		
		When $\hat{u}_1=0$, and thereby ${1}/{\ls} \ge \bar{\Delta}$, it follows from \eqref{ineq_deadline} that
		$ {V^{SD}}'(\hat{u}_1|\hat{u}_1) \ge {V^D}'(\hat{u}_1)  $.
		
	\noindent \textbf{(b)} Since a longer deadline increases the expected social surplus, $\mathcal{W}^* (T, \Delta) $ is increasing in $T$. Therefore, $\mathcal{V}'(u) = \dot{\mathcal{W}}^* (u/\phi, 1/\ls) / \phi - 1 \ge -1$.
		
	\noindent \textbf{(c)} If $u \le \hat{u}_1$, $\mathcal{V}''(u) = {V^D}''(u) = - \left ( \Pi - c/\ld \right )(\ld^2/\phi^2) e^{- (\ld/\phi) u } <0$.

		Now assume that $u > \hat{u}_1$.
		By \eqref{diffeq_direct}, \eqref{diffeq_staged} and ${V^D}'(\hat{u}_1) \le {V^{SD}}' (\hat{u}_1|\hat{u}_1) $,
		\begin{equation}
			\mathcal{W}^D ({\hat{u}_1}/{\phi}) \le \Pi - \dfrac{c}{\ls - \ld} - \dfrac{\ls}{\ls - \ld} \left ( \Pi - \dfrac{c}{\ls} \right ) e^{- \frac{\ls}{\phi} \hat{u}_1 - 1}. 	\label{eq:concaveproof1}
		\end{equation}
		Using \eqref{eq_WSD}, we can derive the following through some algebra:
		\begin{align*}
			{V^{SD}}''(u|\hat{u}_1) = &  \left ( \dfrac{\ls}{\phi} \right )^2 e^{\frac{\ls}{\phi} (\hat{u}_1 -u)}\left [ \mathcal{W}^D( \tfrac{\hat{u}_1}{\phi} )- \left ( \Pi - \dfrac{2c}{\ls} \right ) +2 \left ( \Pi - \dfrac{c}{\ls} \right )  e^{- \frac{\ls}{\phi} \hat{u}_1 -1} \right ] \\
			& - \left ( \Pi - \dfrac{c}{\ls} \right ) \left ( \dfrac{\ls}{\phi} \right )^3 (u-\hat{u}_1) e^{- \frac{\ls}{\phi }(u+\frac{\phi}{\ls})}
		\end{align*}
		By plugging \eqref{eq:concaveproof1} in, we have
		\begin{align}
			{V^{SD}}''(u|\hat{u}_1) \le &  \left ( \dfrac{\ls}{\phi} \right )^2 e^{\frac{\ls}{\phi} (\hat{u}_1 -u)}\left [ \dfrac{\ls - 2\ld}{\ls (\ls - \ld)} c + \dfrac{\ls - 2\ld}{\ls - \ld} \left ( \Pi - \dfrac{c}{\ls} \right )  e^{-\frac{\ls}{\phi} \hat{u}_1 -1  } \right ]  \notag \\
			& - \left ( \Pi - \dfrac{c}{\ls} \right ) \left ( \dfrac{\ls}{\phi} \right )^3 (u-\hat{u}_1) e^{- \frac{\ls}{\phi }(u+\frac{\phi}{\ls})}. \label{eq:VSD2}
		\end{align}
		Then, from $\ls = 2\ld$, the bracketed term vanishes and $\mathcal{V}''(u) = {V^{SD}}''(u|\hat{u}_1) < 0 $ for all $u > \hat{u}_1$. 		
\end{proof}

\begin{proof}[Proof of Lemma \ref{lem_LS_no_loss}]
	We begin by showing $L^D (u,R) \le 0$ for all $R \ge u + {\phi}/{\ld} $.
	Observe that $\partial L^D / \partial R = - \ld (1 + \mathcal{V}'(u) ) \le 0$
	from Lemma \ref{lem:V_concave-and-1} (b).	
	Also note that
	\begin{align*}
		L^D(u, u + {\phi}/{\ld} ) 
		=& \ld (\Pi - \mathcal{W}^*({u}/{\phi}, {1}/{\ls}) ) - c - \dot{\mathcal{W}}^* ( {u}/{\phi} , {1}/{\ls}) \le 0 .
	\end{align*}
	The last inequality is due to \eqref{eq_HJB_W}. Therefore, $L^D(u,R) \le 0 $ for all $R \ge u+ {\phi}/{\ld} $.
	
	For $L^S$, observe that $\partial L^S / \partial u = - \ls (w-u) \mathcal{V}''(u) \ge 0$ for $u \neq \hat{u}_1$, since $\mathcal{V}$ is concave on each branch (Lemma \ref{lem:V_concave-and-1}(c)); as $\mathcal{V}'$ is continuous (part (a) of that lemma), $L^S$ is continuous and hence nondecreasing in $u$. Therefore, it is sufficient to check whether $L^S (u, u+ {\phi}/{\ls} ) \le 0 $ for all $u \ge 0 $.
	
	Note that for all $u \ge \hat{u}_1$, $L^S (u , u+ {\phi}/{\ls} ) = 0$ holds by \eqref{eq_diffeq_VSD}.
	Now, suppose that $u < \hat{u}_1 $,  thereby $\mathcal{V}(u) = V^D(u) $. Using \eqref{eq_diffeq_VSD} and Lemma \ref{lem:V_concave-and-1} (a), we have $L^S(u, u+ {\phi}/{\ls}) = \phi ( {V^{SD}}'(u|u) - {V^D}'(u) ) <0 $ for all $ u < \hat{u}_1$.
\end{proof}

\section{Omitted Proofs of Section \ref{sec_loss} \label{OAsec:proof_loss}}

This section follows the structure of Section~\ref{sec_loss}. Online Appendix~\ref{appendix_prop_planner_loss} treats the observable-effort problem of Section~\ref{sec_PP_loss}: two lemmas locate the inner and outer switches and prove Proposition~\ref{prop_planner_loss}. Online Appendix~\ref{oa:value_function_loss} constructs the principal's value function by rerunning the four-step argument of Appendix~\ref{sec:proof_prop2_main} with a third branch. Step~1, the HJB equation and Lemma~\ref{lem_verification}, carries over unchanged. Step~2 adds a two-switch branch to the candidates of Lemma~\ref{lem_imple} and locates the two switching points (Proposition~\ref{prop:value_function_loss}). Step~3 establishes concavity and rules out profitable deviations, after which Step~4 applies verbatim. Proposition~\ref{prop:value_function_loss} is the input to the proof of Theorem~\ref{thm:opt_contract_loss} in Appendix~\ref{oa:proof_thm_loss}. Online Appendix~\ref{oa:props34} locates the thresholds in terms of the primitives at the two extremes of the loss and proves Propositions~\ref{prop:opt_contract_small_eff_loss} and~\ref{prop:opt_contract_large_eff_loss}.

\subsection{Route Choice under an Exogenous Deadline \label{appendix_prop_planner_loss}}

Throughout this subsection we assume $\ld < \ls < 2 \ld$, i.e.\ $0 < \eta < 1$, and use the gap $\Lambda_z[w]$ of \eqref{eq:Lambda_functional}, the limits \eqref{eq:limits}, and the crossing property of Lemma~\ref{lem_crossing_rate} and Corollary~\ref{cor_no_return}, all in Appendix~\ref{app:crossing}.

The cutoffs in Proposition~\ref{prop_planner_loss} are
{\small
\begin{equation}\label{eq:Deltabar_eta}
	\bar{\Delta} (\eta, \pi) \equiv
	\begin{cases}
		\dfrac{1}{\ls} \log \left [ \dfrac{ (1+\eta) \pi - 1 }{ \eta \pi - 1 } \right ] , & \text{if } \eta \pi > 1 , \\
		\infty , & \text{otherwise} ,
	\end{cases}
\end{equation}}
and
{\small
\begin{equation}\label{eq:Deltastar}
	\Delta^{*} (\eta,\pi) \equiv
	\begin{cases}
		\dfrac{1}{\ls} \left \{ \log \left [ \dfrac{ (1+\eta) \left ( (1+\eta) \pi - 1 \right ) }{ \eta ( \pi - 1 ) } \right ] + \eta \log \left [ \dfrac{ 1 - \eta^2 }{ \eta^2 ( \pi - 1 ) } \right ] \right \} , & \text{if } \eta^2 \pi > 1 , \\
		\bar{\Delta} ( \eta , \pi ) , & \text{otherwise} ,
	\end{cases}
\end{equation}}
so that $\Delta^{*} (\eta,\pi) \le \bar{\Delta} (\eta,\pi)$, with equality if and only if $\eta^2 \pi \le 1$ (for $\eta^2\pi > 1$, write $r \equiv (1-\eta^2)/(\eta^2(\pi-1)) < 1$; then $\ls(\Delta^{*}-\bar{\Delta}) = \log(1+\eta-\eta r) + \eta\log r$, which vanishes at $r=1$ and is strictly increasing in $r$). At $\eta = 1$, $\bar{\Delta}(1,\pi)$ is the cutoff $\bar{\Delta}$ of Proposition~\ref{prop_benchmark_no_loss}.

The next two lemmas are Lemmas \ref{lem:switch_point} and \ref{lem:propagate} with $\ls = 2\ld$ relaxed. Neither of the two concavity properties they rely on uses the knife-edge restriction.

\begin{lem}[Locating the inner switch]\label{lem_planner_loss_WD}
	Suppose that $\ld < \ls < 2\ld$ and $\Delta \le \bar{\Delta}$. Then $\Lambda_{D}$ is strictly concave on $(0,1]$ and attains its maximum at
	\begin{equation}\label{eq:xstar_appendix}
		x^{*} \equiv \left [ \dfrac{ \ld ( \ls - \ld ) \left ( \Pi - \frac{c}{\ld} \right ) }{ \ls ( \ls \Pi - c ) } \cdot e^{ \ls \Delta } \right ]^{ \frac{\ld}{\ls - \ld} } .
	\end{equation}
	Moreover:
	\begin{enumerate}[(i)]
		\item if $\Delta \le \Delta^{*}(\eta,\pi)$, then $\Lambda_z [ \mathcal{W}^D ] \le 0$ for all $z \ge 0$, with equality at most once;
		\item if $\Delta > \Delta^{*}(\eta,\pi)$, there is a unique $\hat{x} \in (x^{*}, 1]$ with $\Lambda_{D}(\hat{x}) = 0$, and, setting $\hat{T} \equiv - \log (\hat{x}) / \ld \ge 0$, we have $\Lambda_z [ \mathcal{W}^D ] < 0$ for all $z < \hat{T}$, $\Lambda_{\hat{T}} [ \mathcal{W}^D ] = 0$, and $\Phi ( \hat{T} ) > 0$.
	\end{enumerate}
\end{lem}

\begin{proof}[Proof of Lemma \ref{lem_planner_loss_WD}]
	Differentiating \eqref{eq:Lambda_x} twice, $\Lambda_{D}''(x) = - ( \ls \Pi - c ) e^{-\ls \Delta} (\ls/\ld) ( \ls/\ld - 1 ) x^{\ls/\ld - 2} < 0$, where the sign uses $\ls > \ld$ and $\ls \Pi > \ld \Pi > c$ from \eqref{eq:bigPi}. Setting $\Lambda_{D}'(x) = 0$ and solving gives \eqref{eq:xstar_appendix}; since $\ls > \ld$ we have $\Lambda_{D}'(x) \rightarrow C \equiv (\ls - \ld) ( \Pi - c/\ld ) > 0$ as $x \rightarrow 0$, so $x^{*} > 0$ is the global maximizer. Evaluating \eqref{eq:Lambda_x} at the two ends of the domain gives $\Lambda_{D}(0) \equiv \lim_{x \rightarrow 0} \Lambda_{D}(x) = ((\ls - 2\ld)/\ld) c < 0$ and $\Lambda_{D}(1) = ( \ls \Pi - c ) ( 1 - e^{-\ls \Delta} ) - \ld \Pi$; $\Lambda_{D}(1) \le 0$ is precisely \eqref{ineq_deadline} reversed, i.e.\ $\Delta \le \bar{\Delta}$ with $\bar{\Delta}$ as in \eqref{eq:Deltabar_eta}.

    \noindent
	\textbf{The value at the maximum.} Write $\Lambda_{D} (x) = \Lambda_{D}(0) + C x - ( \ls \Pi - c ) e^{-\ls \Delta} x^{\ls / \ld}$. Stationarity at $x^{*}$ gives $( \ls \Pi - c ) e^{-\ls \Delta} ( x^{*} )^{\ls / \ld} = (\ld/\ls) C x^{*}$, so the power term collapses into the linear one and
	\begin{equation}\label{eq:L1star}
		\Lambda_{D} ( x^{*} ) = \Lambda_{D} (0) + \dfrac{\ls - \ld}{\ls} \, C \, x^{*}
		= \dfrac{\ls - 2\ld}{\ld} \, c + \dfrac{ ( \ls - \ld )^2 ( \ld \Pi - c ) }{ \ls \ld } \, x^{*} .
	\end{equation}
	Consequently $\Lambda_{D}(x^{*}) \le 0$ if and only if
	\begin{equation}\label{eq:xstar_bound}
		x^{*} \le \dfrac{ \ls ( 2 \ld - \ls ) c }{ ( \ls - \ld )^2 ( \ld \Pi - c ) } = \dfrac{ 1 - \eta^2 }{ \eta^2 ( \pi - 1 ) } .
	\end{equation}

    \noindent
	\textbf{Case (i).} Suppose first that $x^{*} \ge 1$. Then $\Lambda_{D}$ is strictly increasing on $(0,1)$, so $\Lambda_{D} (x) < \Lambda_{D}(1) \le 0$ there. Substituting $\eta$ and $\pi$ into \eqref{eq:xstar_appendix} and \eqref{eq:Deltabar_eta}, $x^{*} \ge 1$ and $\Delta \le \bar{\Delta}$ together give $(1+\eta) ( \eta \pi - 1 ) \le \eta ( \pi - 1 )$, that is $\eta^2 \pi \le 1$ (directly if $\eta \pi \le 1$, in which case $\bar{\Delta} = \infty$). By \eqref{eq:Deltastar} we then have $\Delta^{*} = \bar{\Delta} \ge \Delta$, so this case lies in (i).
	
	Suppose instead that $x^{*} < 1$ and $\Lambda_{D}(x^{*}) \le 0$. Then $\Lambda_{D}(x) \le \Lambda_{D}(x^{*}) \le 0$ for all $x$, with equality only possible at $x^{*}$. By \eqref{eq:xstar_bound}, raising both sides to the power $\eta$ and solving for $\Delta$, the inequality $\Lambda_{D} (x^{*}) \le 0$ is exactly $\Delta \le \Delta^{*} ( \eta, \pi )$ with $\Delta^{*}$ as in \eqref{eq:Deltastar} when $\eta^2\pi > 1$; when $\eta^2\pi \le 1$ the bound in \eqref{eq:xstar_bound} is at least $1 > x^{*}$, so $\Lambda_{D}(x^{*}) < 0$ and $\Delta \le \bar{\Delta} = \Delta^{*}$ both hold. In either case $\Lambda_z[\mathcal{W}^D] \le 0$ for all $z$, which is (i).

    \noindent
	\textbf{Case (ii).} If $\Delta > \Delta^{*}$ then, by the previous paragraph, $x^{*} < 1$ and $\Lambda_{D}(x^{*}) > 0 \ge \Lambda_{D}(1)$. Since $\Lambda_{D}$ is strictly decreasing on $[x^{*}, 1]$, it has a unique zero $\hat{x}$ there, and $\hat{x} > x^{*}$. Strict concavity and $\Lambda_{D}'(x^{*}) = 0$ give $\Lambda_{D}'(\hat{x}) < 0$, and $\Lambda_{D}(x) < 0$ for all $x \in ( \hat{x}, 1 ]$. Because $x = e^{-\ld z}$ is strictly decreasing in $z$, this says $\Lambda_z[\mathcal{W}^D] < 0$ for all $z < \hat{T}$, with equality at $\hat{T}$. Finally $\mathcal{W}^D$ satisfies \eqref{diffeq_direct} on $\mathbb{R}_+$, so Lemma \ref{lem_crossing_rate} applies at $\hat{T}$ and the chain rule gives $\Phi ( \hat{T} ) = (d/dz) \Lambda_z [ \mathcal{W}^D ] |_{z = \hat{T}} = - \ld \hat{x} \, \Lambda_{D}' ( \hat{x} ) > 0$.
\end{proof}

\begin{lem}[Locating the outer switch]\label{lem_planner_loss_WSD}
	Suppose that $\ld < \ls < 2\ld$ and that $Z \ge 0$ satisfies either $\Lambda_Z[\mathcal{W}^D] > 0$, or $\Lambda_Z[\mathcal{W}^D] = 0$ and $\Phi (Z) > 0$. Then $\Lambda_{SD}$ is strictly concave on $(0,1]$ and there is a unique $\check{y} \in (0,1)$ with $\Lambda_{SD} ( \check{y} ) = 0$. Setting $\check{T} \equiv Z - \log ( \check{y} ) / \ls > Z$, we have $\Lambda_z [ \mathcal{W}^{SD}_Z ] > 0$ for all $z \in (Z, \check{T})$, $\Lambda_{\check{T}} [ \mathcal{W}^{SD}_Z ] = 0$, and $\Phi ( \check{T} ) < 0$.
\end{lem}

\begin{proof}[Proof of Lemma \ref{lem_planner_loss_WSD}]
	Strict concavity is $\Lambda_{SD}''(y) = - (\ls - \ld) \kappa / y < 0$, and the limit in \eqref{eq:limits} is $\Lambda_Z[\mathcal{W}^D] + h = ((\ls - 2\ld)/\ls) c$, which is strictly negative because $\ls < 2\ld$.
	
	We first show that $\Lambda_{SD} (y) > 0$ for $y$ slightly below $1$. If $\Lambda_Z[\mathcal{W}^D] > 0$ this is immediate from $\Lambda_{SD}(1) = \Lambda_Z[\mathcal{W}^D]$ and continuity. If instead $\Lambda_Z[\mathcal{W}^D] = 0$, then $\mathcal{W}^{SD}_Z$ satisfies \eqref{diffeq_staged} on $[Z, \infty)$, so Lemma \ref{lem_crossing_rate} gives a derivative of $\Phi(Z) > 0$ at $Z$ and hence $\Lambda_z[\mathcal{W}^{SD}_Z] > 0$ for $z$ slightly above $Z$, which is the same statement since $y = e^{-\ls (z-Z)}$ is strictly decreasing in $z$.
	
	Because $\Lambda_{SD}$ is concave, the superlevel set $\{ y \in (0,1] : \Lambda_{SD}(y) \ge 0 \}$ is an interval. It contains a left neighborhood of $1$ and, by the limit above, excludes a right neighborhood of $0$; hence it equals $[ \check{y} , 1 ]$ for a unique $\check{y} \in (0,1)$, with $\Lambda_{SD} > 0$ on $(\check{y}, 1)$ and $\Lambda_{SD} < 0$ on $(0, \check{y})$. Translating back, $\Lambda_z[\mathcal{W}^{SD}_Z] > 0$ for $z \in (Z, \check{T})$ and vanishes at $\check{T}$.
	
	Finally, $\Lambda_{SD}$ is positive somewhere on $(\check{y},1)$, so $\check{y}$ lies strictly below the maximizer of $\Lambda_{SD}$ and strict concavity gives $\Lambda_{SD}'(\check{y}) > 0$. Applying Lemma \ref{lem_crossing_rate} at $\check{T}$ and the chain rule, $\Phi ( \check{T} ) = (d/dz) \Lambda_z [ \mathcal{W}^{SD}_Z ] |_{z = \check{T}} = - \ls \check{y} \, \Lambda_{SD}' ( \check{y} ) < 0$.
\end{proof}

It remains to extend the candidate beyond $\check{T}$. Let $\mathcal{W}^{DSD}_{Z_1, Z_2} (z, \Delta)$ denote the expected surplus of the two-switch policy that uses the direct route for $z < Z_1$, the staged route for $Z_1 \le z \le Z_2$, and the direct route again for $z > Z_2$. Solving \eqref{diffeq_direct} on $(Z_2, \infty)$ with the value $\mathcal{W}^{SD}_{Z_1} (Z_2, \Delta)$ at $Z_2$,
{\small
\begin{equation}\label{eq_WDSD}
	\mathcal{W}^{DSD}_{Z_1,Z_2} (z,\Delta) =
	\begin{cases}
		\mathcal{W}^{SD}_{Z_1} (z, \Delta) , & \text{if } z \le Z_2 , \\[10pt]
		\left ( \Pi - \dfrac{c}{\ld} \right ) - \left [ \left ( \Pi - \dfrac{c}{\ld} \right ) - \mathcal{W}^{SD}_{Z_1} (Z_2,\Delta) \right ] e^{ - \ld ( z - Z_2 ) } , & \text{if } z > Z_2 .
	\end{cases}
\end{equation}}

\begin{proof}[Proof of Proposition \ref{prop_planner_loss}]
	We construct $\hat{T}$ and $\check{T}$ and verify that $\mathcal{W}^{DSD}_{\hat{T}, \check{T}}$ solves \eqref{eq_HJB_W} on $\mathbb{R}_+$ with value $0$ at $z=0$. Neither threshold depends on $T$, because \eqref{eq_HJB_W} is stated in remaining time and its boundary condition is imposed at $z = 0$.
	
	\noindent \textbf{(a)} Suppose $\Delta \le \Delta^{*}$. Since $\Delta^{*} \le \bar{\Delta}$, Lemma \ref{lem_planner_loss_WD} applies and puts us in its case (i): $\Lambda_z[\mathcal{W}^D] \le 0$ for all $z$, so $\mathcal{W}^D$ solves \eqref{eq_HJB_W} on $\mathbb{R}_+$ by \eqref{diffeq_direct}. Put $\hat{T} = \check{T} = \infty$.
		
	\noindent \textbf{(b)} Suppose $\Delta^{*} < \Delta \le \bar{\Delta}$. Lemma \ref{lem_planner_loss_WD} case (ii) delivers $\hat{T} \ge 0$ with $\Lambda_{\hat{T}}[\mathcal{W}^D] = 0$ and $\Phi ( \hat{T} ) > 0$, which is the second hypothesis of Lemma \ref{lem_planner_loss_WSD} at $Z = \hat{T}$; that lemma then delivers $\check{T} \in ( \hat{T}, \infty )$.
		
	\noindent \textbf{(c)} Suppose $\Delta > \bar{\Delta}$. Set $\hat{T} = 0$. Since $\mathcal{W}^{D}(0) = 0$, we have $\Lambda_0[\mathcal{W}^D] = \ls W^1_{\Delta} - \ld \Pi > 0$ by \eqref{ineq_deadline}, so Lemma \ref{lem_planner_loss_WSD} applies at $Z = 0$ and delivers $\check{T} \in (0,\infty)$.
	
	In each case, write $w \equiv \mathcal{W}^{DSD}_{\hat{T}, \check{T}}( \cdot , \Delta)$. On $[0, \hat{T})$ and on $( \hat{T}, \check{T} )$ the branch of \eqref{eq_HJB_W} that $w$ follows attains the maximum, by Lemmas \ref{lem_planner_loss_WD} and \ref{lem_planner_loss_WSD}. On $( \check{T}, \infty )$, $w$ satisfies \eqref{diffeq_direct} from a zero of $\Lambda_z[w]$ at $\check{T}$, where $\Phi ( \check{T} ) < 0$ by Lemma \ref{lem_planner_loss_WSD}, so Corollary \ref{cor_no_return} gives $\Lambda_z[w] < 0$ and the direct branch attains the maximum again. At $\hat{T}$ and $\check{T}$ we have $\Lambda_z[w] = 0$, so the two branches agree and $w$ is differentiable; since $w(0) = 0$, verification gives $w(z) = W^{0,\Delta}_z$ for all $z \ge 0$.
	
	Fix a deadline $T$ and translate remaining time into calendar time through $t = T - z$. The optimal policy uses the direct route when $z < \hat{T}$ or $z > \check{T}$ and the staged route when $z \in ( \hat{T}, \check{T} )$, which is the two-switch policy of Definition \ref{defn_twoswitch} with $S_1 = \max \{ T - \check{T} , 0 \}$ and $S_2 = \max \{ T - \hat{T}, 0 \}$. The three cases above give the threshold values asserted in parts (a), (b) and (c) of the proposition.
\end{proof}

\subsection{The Value Function under Efficiency Loss\label{oa:value_function_loss}}

Throughout this subsection $0 < \eta < 1$ and $\pi > 1$. The results of Appendix \ref{OAsec:proof-opt-contract-noloss} and Online Appendix \ref{OAsec:recursive} that do not invoke $\ls = 2\ld$ remain available: in particular the incentive conditions of Lemma \ref{lem_u_HJB}, the verification bound of Lemma \ref{lem_verification}, and the implementation results of Lemma \ref{lem_imple}. What must be redone is the construction of the candidate value function, since the optimal policy now has three route regions rather than two.

Two conventions carry over from Online Appendix \ref{appendix_prop_planner_loss}. Under binding incentive conditions promised utility and remaining time are proportional, $u = \phi z$, and the extension is $\Delta = 1/\ls$; the staged advantage $\Lambda_{D}$ of \eqref{eq:Lambda_x} therefore reappears here, in the variable $x \equiv e^{- \ld u / \phi}$ and evaluated at $\Delta = 1/\ls$, as
\begin{equation}\label{eq:Lambda1_loss}
	\Lambda_{D} (x;\pi) = - \left \{ (\eta+1)\pi - 1 \right \} \cdot c \cdot e^{-1} x^{\eta+1} + \eta ( \pi - 1) \cdot c \cdot x - (1-\eta) \cdot c ,
\end{equation}
where the dependence on $\pi$ is displayed because the comparative statics of Online Appendix \ref{oa:props34} vary it. The object governing the outer threshold, $\tilde{\Lambda}_{SD}$ of \eqref{eq:Lambda2_loss} below, measures the advantage of the \textit{direct} route rather than the staged one, so its sign convention is opposite to that of $\Lambda_{D}$; this is why it is convex where $\Lambda_{D}$ is concave.

\subsubsection{A third branch}

Let $V^{DSD}(u \mid u_1, u_2)$ denote the principal's payoff under a two-switch contract with switching points $u_1 < u_2$ in promised utility.

\begin{lem}[Two-switch contracts]\label{lem_imple_loss}
	\begin{enumerate}[(a)]
		\item When $0 \le u_1 < u_2 < u$, the two-switch contract with intermediate deadlines $(u-u_2)/\phi$ and $(u-u_1)/\phi$ and final deadline $u/\phi$ implements $\left ( V^{DSD}(u \mid u_1,u_2), u \right )$, where
		\begin{align}
			V^{DSD}(u \mid u_1,u_2) \equiv & \left ( \Pi - \dfrac{c}{\ld} \right ) \left ( 1 - e^{\frac{\ld}{\phi}(u_2 - u)} \right ) + \left ( V^{SD}(u_2 \mid u_1) + u_2 \right ) e^{\frac{\ld}{\phi}(u_2-u)} - u .\label{eq_VDSD}
		\end{align}
		\item The following differential equation holds:
		\begin{equation}\label{eq_diffeq_VDSD}
			\phi \, {V^{DSD}}'(u \mid u_1,u_2) = \ld \left ( \Pi - \dfrac{\phi}{\ld} - u - V^{DSD}(u \mid u_1,u_2) \right ) - c .
		\end{equation}
	\end{enumerate}
\end{lem}

\begin{proof}[Proof of Lemma \ref{lem_imple_loss}]
	\textbf{(a)} Let $ \Gamma_{DSD}(T_1,T_2,T) $ denote a contract with two switches at $ T_1 = (u-u_2)/\phi $ and $ T_2 = (u-u_1)/\phi$ and a deadline $ T = u/\phi$. At time $ T_1 $, if the project has not been completed, the remaining contract is $ \Gamma_{SD}(T_2-T_1,T-T_1) $, and $U_0(\Gamma_{SD} (T_2 - T_1, T - T_1 )) = \phi (T- T_1) $ by Lemma \ref{lem_imple}(b). The agent's expected payoff at time $0$ is therefore
		\begin{align*}
			U_0(\Gamma_{DSD}(T_1,T_2,T)) = & \int_{0}^{T_1}\phi (T + {1}/{\ld} -\tau) \ld e^{-\ld \tau} d\tau + e^{-\ld T_1} U_0 (\Gamma_{SD}(T_2-T_1,T-T_1))\\
			=&  \phi T - \phi (T-T_1) e^{-\ld T_1} + e^{-\ld T_1} \phi (T-T_1) ~ = ~ \phi T = u.
		\end{align*}
		For the principal,
		\begin{align*}
			&P_0(\Gamma_{DSD}(T_1,T_2,T)) + U_0(\Gamma_{DSD}(T_1,T_2,T))\\
			=& \int_{0}^{T_1} (\Pi-c \tau) \ld e^{-\ld \tau } d\tau  - c T_1 e^{-\ld T_1} \\
			 &\quad +e^{-\ld T_1}\left ( P_0(\Gamma_{SD}(T_2-T_1,T-T_1))+U_0(\Gamma_{SD}(T_2-T_1,T-T_1)) \right ).
		\end{align*}
		By Lemma \ref{lem_imple}(b), $U_0(\Gamma_{SD} (T_2' , T_1' ) ) + P_0(\Gamma_{SD} (T_2' , T_1' )) =  V^{SD}( \phi T_1' \mid  \phi (T_1'- T_2') ) + \phi T_1'  $. Substituting $ T_1' = T- T_1$, $T_2' = T_2-T_1 $, $ \phi T_1 = u-u_2 $ and $\phi T_2 = u-u_1$, the right-hand side equals
        {\small
		\begin{equation*}
			\left ( \Pi - \frac{c}{\ld} \right ) (1 - e^{- \ld T_1}) + e^{- \ld T_1} \cdot \left \{ V^{SD}( u_2 \mid u_1  )  + u_2 \right \} = V^{DSD} (u \mid u_1, u_2) + u,
		\end{equation*}}
		so $ P_0(\Gamma_{DSD}(T_1,T_2,T)) = V^{DSD}(u \mid u_1,u_2) $.
		
	\noindent \textbf{(b)} Differentiating \eqref{eq_VDSD} and multiplying by $\phi$,
		\begin{align*}
			\phi {V^{DSD}}' (u \mid u_1, u_2) = & \ld \left ( \Pi - \dfrac{c}{\ld} \right ) e^{\frac{\ld}{\phi} (u_2 - u) }  - \ld \left ( V^{SD}(u_2 \mid u_1) + u_2 \right ) e^{\frac{\ld}{\phi} (u_2 - u) } - \phi 	\\
			= &   \ld \left ( \Pi - \dfrac{\phi}{\ld } - u -  V^{DSD} (u \mid u_1, u_2) \right )-c,
		\end{align*}
		which is \eqref{eq_diffeq_VDSD}. \qedhere
\end{proof}

The candidate value function is accordingly
\begin{equation}\label{eq:V_loss}
	\mathcal{V}(u) =
	\begin{cases}
		V^{D}(u) , & \text{if } 0 \le u \le \hat{u}_1 , \\
		V^{SD}(u \mid \hat{u}_1) , & \text{if } \hat{u}_1 < u \le \hat{u}_2 , \\
		V^{DSD}(u \mid \hat{u}_1, \hat{u}_2) , & \text{if } \hat{u}_2 < u ,
	\end{cases}
\end{equation}
with $0 \le \hat{u}_1 \le \hat{u}_2 \le \infty$ to be determined. Section \ref{sec:agency} is the case $\hat{u}_2 = \infty$, in which the third branch is never reached.

\subsubsection{The two switching points}

The thresholds are located by smooth pasting, exactly as in Online Appendix \ref{appendix_prop_planner_loss} but now in the promised-utility variable, with each $\hat{u}_i$ equal to $\phi$ times the corresponding threshold in remaining time.

\begin{prop}[Value function under efficiency loss]\label{prop:value_function_loss}
	Suppose $0 < \eta < 1$ and $\pi > 1$. There exist $\infty \ge \hat{u}_2 \ge \hat{u}_1 \ge 0$ such that
	\begin{enumerate}[(i)]
		\item ${V^{D}}'(u) > {V^{SD}}'(u \mid u)$ for all $0 \le u < \hat{u}_1$;
		\item ${V^{SD}}'(\hat{u}_1 \mid \hat{u}_1) \ge {V^{D}}'(\hat{u}_1)$, with ${V^{SD}}''(\hat{u}_1 \mid \hat{u}_1) > {V^{D}}''(\hat{u}_1)$ when the equality holds;
		\item ${V^{SD}}'(u \mid \hat{u}_1) > {V^{DSD}}'(u \mid \hat{u}_1, u)$ for all $\hat{u}_1 < u < \hat{u}_2$;
		\item ${V^{DSD}}'(\hat{u}_2 \mid \hat{u}_1,\hat{u}_2) = {V^{SD}}'(\hat{u}_2 \mid \hat{u}_1)$ and ${V^{DSD}}''(\hat{u}_2 \mid \hat{u}_1,\hat{u}_2) > {V^{SD}}''(\hat{u}_2 \mid \hat{u}_1)$;
		\item ${V^{DSD}}'(u \mid \hat{u}_1,\hat{u}_2) > (1/\phi) \left [ \ls \left ( V_M(u + \phi/\ls) - V^{DSD}(u \mid \hat{u}_1,\hat{u}_2) \right ) - c \right ]$ for all $u > \hat{u}_2$.
	\end{enumerate}
	With these thresholds, $\mathcal{V}$ of \eqref{eq:V_loss} is the principal's value function.
\end{prop}

Conditions (i)--(ii) locate $\hat{u}_1$ and are the promised-utility counterparts of Lemma \ref{lem_planner_loss_WD}; conditions (iii)--(iv) locate $\hat{u}_2$ and correspond to Lemma \ref{lem_planner_loss_WSD}; condition (v) says that the direct route remains optimal above $\hat{u}_2$, corresponding to Corollary \ref{cor_no_return}. Lemmas \ref{lem_Pi_A} and \ref{lem_Pi_M} deliver (i) and (ii) and construct the thresholds $\tilde{\pi}_S(\eta)$ and $\tilde{\pi}_M(\eta)$ used in Online Appendix \ref{oa:props34}; Lemma \ref{lem_V_BAB} delivers (iii) and (iv); Lemma \ref{lem_V_BAB_2} delivers (v). The final claim follows from Lemmas \ref{lem:V_concave_loss} and \ref{lem_verification}.

\begin{lem}[The threshold $\tilde{\pi}_S$]\label{lem_Pi_A}
	If $ \eta \le {1}/{(e-1)} $, the inequality $ {V^D}'(0)>{V^{SD}}'(0|0) $ always holds.
	If $ \eta  > {1}/{(e-1)} $, $ {V^D}'(0)>{V^{SD}}'(0|0) $ is equivalent to $\pi < \tilde{\pi}_S (\eta) \equiv (e-1)/(\eta (e-1) -1)$.
	Moreover, if $ \pi = \tilde{\pi}_S(\eta) $, then $ {V^D}'(0) = {V^{SD}}'(0|0) $ and $ {V^D}''(0)< {V^{SD}}''(0|0) $.
\end{lem}

\begin{proof}[Proof of Lemma \ref{lem_Pi_A}]
	By $V^D(0) =V^{SD}(0|0)=0$ and Lemma \ref{lem_imple}(d),
	\begin{align*}
		\phi {V^D}'(0) 		& = \ld \Pi - \phi - c, \\
		\phi {V^{SD}}'(0|0) & = \ls V_M( \tfrac{\phi}{\ls} ) - c = \ls \left (\Pi - \dfrac{c}{\ls}\right )(1- e^{-1}) - \phi - c.
	\end{align*}
	Therefore ${V^D}'(0) > {V^{SD}}'(0|0)$ is equivalent to $\left ( \eta (e-1) - 1 \right ) \ld \Pi < c(e - 1)$. When $ \eta \le 1/(e-1) $ the left-hand side is non-positive and the inequality always holds; when $\eta > 1/(e-1) $ it is equivalent to $\pi < \tilde{\pi}_S(\eta)$.
	
	Next assume $\eta > 1/(e-1) $ and $\pi = \tilde{\pi}_S(\eta)$. With some algebra, $\phi^2 {V^{SD}}''(0|0) - \phi^2 {V^{D}}''(0) = \ld c \, ( \eta^2 \pi - 1 ) = \ld c \left [ (e-1) \eta^2 - (e-1)\eta + 1 \right ] / \left [ (e-1)\eta - 1 \right ]$, which is positive since $(e-1)\eta(1-\eta) < 1$ and $\eta > 1/(e-1)$, so ${V^{SD}}''(0|0) > {V^D}''(0)$.
\end{proof}

No step of this proof uses $\eta < 1$: Lemma \ref{lem_Pi_A} holds for every $\ls > \ld$, and Section \ref{sec:scope} applies it with $\eta > 1$.

\begin{lem}[The threshold $\tilde{\pi}_M$]\label{lem_Pi_M}
	There exists $ \tilde{\pi}_M(\eta) \ge {2\ld}/{\ls} = 2/(\eta+1) $ with $ \tilde{\pi}_M(1) = 1 $ such that the following statements hold.
	\begin{enumerate}[(a)]
		\item If $ 1 \le \pi < \tilde{\pi}_M(\eta) $, then $ {V^D}'(u) > {V^{SD}}'(u|u) $ for all $ u \ge 0 $.
		\item Suppose that either (i) $ \eta \le {1}/{(e-1)} $ and $ \pi > \tilde{\pi}_M(\eta) $, or (ii) $ \eta > {1}/{(e-1)} $ and $ \tilde{\pi}_S(\eta) > \pi > \tilde{\pi}_M(\eta) $. Then there exists $ \hat{u}_1 > 0 $ such that $ {V^D}'(\hat{u}_1) = {V^{SD}}'(\hat{u}_1|\hat{u}_1) $, $ {V^D}''(\hat{u}_1) < {V^{SD}}''( \hat{u}_1 | \hat{u}_1 ) $, and $ {V^D}'(u) > {V^{SD}}'(u|u) $ for all $ u \in [0,\hat{u}_1) $.
	\end{enumerate}
\end{lem}

\begin{proof}[Proof of Lemma \ref{lem_Pi_M}]
	By \eqref{eq_diffeq_VD} and \eqref{eq_diffeq_VSD}, $\phi {V^{SD}}'(u|u) - \phi {V^D}'(u)$ equals $\Lambda_{D}(x;\pi)$ of \eqref{eq:Lambda1_loss} with $x = e^{-\ld u / \phi}$. Since $(\partial^2 \Lambda_{D}/\partial x^2)(x;\pi) = - (\eta+1)\eta \left \{ (\eta+1) \pi - 1 \right \}\cdot c \cdot e^{-1} x^{\eta-1} < 0$ for $\pi \ge 1$, the function $\Lambda_{D}$ is strictly concave in $x$. Let $ x^*(\pi) $ solve $ \max_{0 \le x \le 1} \Lambda_{D}(x;\pi) $. The first-order condition gives
	\begin{equation}\label{eq:xstar_u}
		x^*(\pi)  = \left [ \dfrac{\eta (\pi - 1)}{(\eta+1)\{ (\eta+1)\pi - 1 \} e^{-1} }  \right  ]^{\frac{1}{\eta}} .
	\end{equation}
	\footnote{When $ \pi \le ((\eta+1)e^{-1} - \eta)/((\eta+1)^2 e^{-1} - \eta) $ the maximizer is $ x^*(\pi) = 1 $. Since $ ((\eta+1)e^{-1}-\eta)/((\eta+1)^2 e^{-1}-\eta) < 1 $ for every $ \eta > 0 $, the interior solution applies whenever $ \pi \ge 1 $.}
	Define
	\begin{equation*}
		h(\pi) \equiv \Lambda_{D} (x^*(\pi); \pi) = K \left ( \dfrac{\pi -1}{ (\eta+1)\pi -1 } \right )^{\frac{1}{\eta}}(\pi - 1)\cdot c -(1-\eta)\cdot c ,
	\end{equation*}
	where $ K = (\eta^2/(\eta+1)) \left (\eta e/(\eta+1)\right )^{1/\eta} $. Then
	\begin{equation*}
		h \left ( \dfrac{2}{\eta+1} \right ) = (1-\eta)c \left [ \dfrac{\eta^2}{(\eta+1)^2} \left ( \dfrac{\eta (1-\eta) e}{(\eta+1)^2 } \right )^{\frac{1}{\eta}} - 1 \right ] <0
	\end{equation*}
	because $ \eta < 1 $ and $ \eta(1-\eta) e \le e/4 < 1 \le (\eta+1)^2 $. Moreover $ \lim_{\pi \rightarrow \infty} h(\pi) = \infty $ and
	\begin{equation*}
		h'(\pi) = \frac{K \pi (1+\eta) c}{\pi-1} \cdot \left ( \dfrac{\pi - 1}{ (\eta+1) \pi -1} \right )^{\frac{1}{\eta}+1}> 0 ,
	\end{equation*}
	so there is a unique $\pi \ge 2/(\eta+1)$ with $h(\pi) = 0$; denote it $\tilde{\pi}_M(\eta)$. At $\eta = 1$ we have $h(2/(\eta+1)) = h(1) = 0$, so $\tilde{\pi}_M(1) = 1$.
	
	\noindent \textbf{(a)} If $ 1 \le  \pi <\tilde{\pi}_M(\eta) $ then $ 0 > h(\pi) = \Lambda_{D}(x^*(\pi);\pi) \ge \Lambda_{D}(x;\pi) $ for all $ 0 \le x \le 1 $, which is $ {V^D}'(u)> {V^{SD}}'(u|u) $ for all $ u \ge 0 $.
		
	\noindent \textbf{(b)} Suppose first $ \eta \le 1/(e-1) $ and $ \pi > \tilde{\pi}_M(\eta) $, so $ h(\pi) = \Lambda_{D} (x^*(\pi);\pi) > 0 $. By Lemma \ref{lem_Pi_A}, $ \Lambda_{D}(1;\pi) = \phi ({V^{SD}}'(0|0) - {V^D}'(0)) < 0 $. Concavity of $ \Lambda_{D} $ and $ (\partial \Lambda_{D}/\partial x)(x^*(\pi);\pi) = 0 $ then give $ x_1 \in (x^*(\pi), 1] $ with $ \Lambda_{D}(x_1;\pi) = 0 $, $ (\partial \Lambda_{D}/\partial x)(x_1;\pi) <0 $, and $ \Lambda_{D}(x;\pi) <0 $ for all $ x \in (x_1, 1] $. Setting $ \hat{u}_1 \equiv -({\phi}/{\ld}) \log x_1 $ translates these into the three stated conditions.
		
		Suppose instead $ \eta > 1/(e-1) $. By the definition of $ \tilde{\pi}_S(\eta) $, if $ \pi \ge \tilde{\pi}_S(\eta) $ then $ \Lambda_{D} (1;\pi) \ge 0 $, whence $ h(\pi) \ge \Lambda_{D}(1;\pi) \ge 0 $ and $ \pi \ge \tilde{\pi}_M(\eta) $; therefore $ \tilde{\pi}_S(\eta) \ge \tilde{\pi}_M(\eta) $. If $ \tilde{\pi}_S(\eta) > \pi > \tilde{\pi}_M(\eta) $ then $ \Lambda_{D}(x^*(\pi);\pi) > 0 > \Lambda_{D}(1;\pi) $, and the same argument applies. \qedhere
\end{proof}

\begin{lem}[Locating the second switch point]\label{lem_V_BAB}
	Suppose that $\eta< 1$, $\pi > 1$, and either (i) $ {V^D}'(\hat{u}_1) < {V^{SD}}'(\hat{u}_1|\hat{u}_1) $, or (ii) $ {V^D}'(\hat{u}_1) = {V^{SD}}'(\hat{u}_1|\hat{u}_1) $ and $ {V^{D}}''(\hat{u}_1) < {V^{SD}}''(\hat{u}_1|\hat{u}_1) $. Then there exists a unique $ \hat{u}_2>\hat{u}_1 $ such that $ {V^{SD}}'(\hat{u}_2|\hat{u}_1) = {V^{DSD}}'(\hat{u}_2|\hat{u}_1,\hat{u}_2) $ and $ {V^{SD}}''(\hat{u}_2|\hat{u}_1) < {V^{DSD}}''(\hat{u}_2|\hat{u}_1,\hat{u}_2) $. Moreover $ {V^{SD}}'(u|\hat{u}_1) > {V^{DSD}}'(u|\hat{u}_1,u) $ for all $ u \in (\hat{u}_1,\hat{u}_2) $.
\end{lem}

\begin{proof}[Proof of Lemma \ref{lem_V_BAB}]
	Using \eqref{eq_diffeq_VDSD}, \eqref{eq_diffeq_VSD} and $V^{DSD}(u|\hat{u}_1,u) = V^{SD}(u|\hat{u}_1)$, the difference $\phi {V^{DSD}}'(u|\hat{u}_1, u) - \phi {V^{SD}}'(u|\hat{u}_1) $ equals
	\begin{equation*}
		\ld \Pi - \ls \left \{ V_M(u + {\phi}/{\ls}) + u + {\phi}/{\ls} \right \} + (\ls - \ld) (V^{SD}(u|\hat{u}_1) + u).
	\end{equation*}
	Proceeding as in \eqref{eq:Lambda2} and writing $y \equiv e^{-(\ls/\phi)(u-\hat{u}_1)} $, this becomes
	\begin{align}
		\begin{split}
			\tilde{\Lambda}_{SD} (y) ~\equiv~ \dfrac{1-\eta}{1+\eta}c + (\ls \Pi-c) e^{-1-\frac{\ls}{\phi} \hat{u}_1 } \left [ 1+\dfrac{\eta}{1+\eta} \log y \right ] y 
			+\eta \left [ \dfrac{1-\eta}{1+\eta}c - (\ld \Pi-c)e^{-\frac{\ld}{\phi}\hat{u}_1}\right ]y.&
		\end{split}
		\label{eq:Lambda2_loss}
	\end{align}
	By hypothesis $ \tilde{\Lambda}_{SD}(1) = \phi {V^{D}}'(\hat{u}_1) - \phi {V^{SD}}'(\hat{u}_1|\hat{u}_1) \le 0 $. In case (ii), $\tilde{\Lambda}_{SD}(1) = 0$, and its $u$-derivative at $\hat{u}_1$ equals $\phi({V^{D}}'' - {V^{SD}}'')(\hat{u}_1) < 0$, so $\tilde{\Lambda}_{SD} < 0$ just below $y = 1$. Differentiating twice, $\tilde{\Lambda}_{SD}''(y) = (\eta/(1+\eta))(\ls \Pi-c)e^{-1-(\ls/\phi) \hat{u}_1 } 1/y > 0$ since $ \Pi > c/\ld > c/\ls $, so $ \tilde{\Lambda}_{SD} $ is strictly convex; and $ \lim_{y \rightarrow 0} \tilde{\Lambda}_{SD}(y) = ((1-\eta)/(1+\eta))c > 0 $. Convexity then yields a unique $ y_2\in (0,1) $ with $\tilde{\Lambda}_{SD}(y) <0$ on $(y_2, 1)$, $ \tilde{\Lambda}_{SD}(y_2)=0 $, and $\tilde{\Lambda}_{SD}'(y_2) <0$. Setting $ \hat{u}_2 = \hat{u}_1 - (\phi/\ls)\log y_2 $ gives $ {V^{SD}}'(u | \hat{u}_1) > {V^{DSD}}'( u | \hat{u}_1, u ) $ for all $u \in (\hat{u}_1, \hat{u}_2)$ and equality at $\hat{u}_2$; and since $y$ is decreasing in $u$, $\tilde{\Lambda}_{SD}'(y_2) <0$ gives $ {V^{SD}}''(\hat{u}_2 | \hat{u}_1) < {V^{DSD}}''(\hat{u}_2| \hat{u}_1, \hat{u}_2 ) $.
\end{proof}

\begin{lem}[Propagating past the second switch point]\label{lem_V_BAB_2}
	Suppose that $ \pi > 1 $, $ {V^{SD}}'(\hat{u}_2|\hat{u}_1) = {V^{DSD}}'(\hat{u}_2|\hat{u}_1,\hat{u}_2) $ and $ {V^{SD}}''(\hat{u}_2|\hat{u}_1) < {V^{DSD}}''(\hat{u}_2|\hat{u}_1,\hat{u}_2) $. 
	Then, for all $u > \hat{u}_2$,
	\begin{equation*}
		\phi {V^{DSD}}'(u|\hat{u}_1,\hat{u}_2) > \ls \left( V_M(u + \phi/\ls) - V^{DSD}(u|\hat{u}_1,\hat{u}_2) \right) - c .
	\end{equation*}
\end{lem}

\begin{proof}[Proof of Lemma \ref{lem_V_BAB_2}]
	Differentiating \eqref{eq_diffeq_VSD} and \eqref{eq_diffeq_VDSD},
	\begin{align*}
		\phi {V^{SD}}''(u|\hat{u}_1) & = \ls \left ( V_M'\left ( u+ {\phi}/{\ls} \right ) + 1 \right ) - \ls \left ( {V^{SD}}'(u|\hat{u}_1)+1 \right ) ,  \\
		\phi {V^{DSD}}''(u|\hat{u}_1,\hat{u}_2) & =  - \ld \left ( { V^{DSD}}'(u|\hat{u}_1,\hat{u}_2) +1 \right ) ,
	\end{align*}
	so the hypotheses imply
	\begin{align}
		&& 	(\ls - \ld) (1+{V^{SD}}'(\hat{u}_2|\hat{u}_1)) & > \ls (V_M'(\hat{u}_2 + {\phi}/{\ls} ) + 1)  \notag \\[8pt]
		\iff && \eta (1+{V^{SD}}'(\hat{u}_2|\hat{u}_1)) & > (\eta+1) \left ( \dfrac{\ls \Pi - c}{\phi} \right ) e^{-\frac{\ls}{\phi}\hat{u}_2-1}. \label{ineq_VDSD}
	\end{align}
	Define $ \Lambda_{DSD} : [\hat{u}_2,\infty) \rightarrow \mathbb{R} $ by
	\begin{equation*}
		\Lambda_{DSD}(u) \equiv \ls \left [ V_M( u + {\phi}/{\ls} ) - V^{DSD}(u | \hat{u}_1,\hat{u}_2) \right ] - \phi {V^{DSD}}'(u|\hat{u}_1,\hat{u}_2) - c ,
	\end{equation*}
	so that
    \begin{equation*}
        \Lambda_{DSD}(u) = \left ( \eta -1 \right )c - (\ls \Pi - c) e^{-\frac{\ls}{\phi}\hat{u}_2-1} \cdot e^{\frac{\ls}{\phi}(\hat{u}_2-u)} 
		+ \eta \phi \left ( {V^{SD}}'(\hat{u}_2|\hat{u}_1) +1 \right )  e^{\frac{\ld}{\phi}(\hat{u}_2-u)} ,
    \end{equation*}
	and
	\begin{align*}
		\Lambda_{DSD}(\hat{u}_2) &= \ls \left [ V_M(\hat{u}_2+{\phi}/{\ls})-V^{SD}(\hat{u}_2|\hat{u}_1) \right ]-c - \phi {V^{DSD}}'(\hat{u}_2|\hat{u}_1,\hat{u}_2) \\
		& = \phi {V^{SD}}'(\hat{u}_2|\hat{u}_1) -  \phi {V^{DSD}}'(\hat{u}_2|\hat{u}_1,\hat{u}_2) = 0.
	\end{align*}
	Writing $ x \equiv e^{(\ld/\phi)(\hat{u}_2-u)} $,
	\begin{equation*}
		\tilde{\Lambda}_{DSD}(x) = (\eta-1)c - (\ls \Pi - c) e^{-\frac{\ls}{\phi}\hat{u}_2 -1}  x^{\eta+1} + \eta \phi \left ( {V^{SD}}'(\hat{u}_2|\hat{u}_1) +1 \right )x ,
	\end{equation*}
	with $ \tilde{\Lambda}_{DSD}(1) = \Lambda_{DSD}(\hat{u}_2) = 0 $. By \eqref{ineq_VDSD},
	\begin{equation*}
		\tilde{\Lambda}_{DSD}'(1) = -(\eta+1) (\ls \Pi-c) e^{-\frac{\ls }{\phi }\hat{u}_2 -1 } + \eta \phi \left ( {V^{SD}}'(\hat{u}_2|\hat{u}_1) +1 \right )>0 ,
	\end{equation*}
	and $ \tilde{\Lambda}_{DSD}''(x) = -(\eta+1)\eta (\ls \Pi-c) e^{-(\ls/\phi)\hat{u}_2 -1 }x^{\eta-1}<0 $. Hence $ \tilde{\Lambda}_{DSD}' > 0 $ on $(0,1)$, and since $ \tilde{\Lambda}_{DSD}(1) = 0 $ we get $ \tilde{\Lambda}_{DSD}(x) <0 $ for all $ x \in (0,1) $, which is the claim.
\end{proof}

\begin{proof}[Proof of Proposition \ref{prop:value_function_loss}]
	Conditions (i) and (ii) are Lemmas \ref{lem_Pi_A} and \ref{lem_Pi_M}: the former settles whether $\hat{u}_1 = 0$, and the latter constructs $\hat{u}_1 > 0$ when it is positive, together with the inequality ${V^D}' > {V^{SD}}'$ below it. Condition (iii) and the first half of (iv) are Lemma \ref{lem_V_BAB}, whose hypotheses are exactly (ii); the second half of (iv) is the same lemma's second-order conclusion. Condition (v) is Lemma \ref{lem_V_BAB_2}, whose hypotheses are exactly (iv). When $\pi < \tilde{\pi}_M(\eta)$, Lemma \ref{lem_Pi_M}(a) gives $\hat{u}_1 = \hat{u}_2 = \infty$, and (ii)--(v) are vacuous.
	
	For the final claim, let $\mathcal{V}$ be given by \eqref{eq:V_loss} with these thresholds. It satisfies $\mathcal{V}(0) = 0$. It is differentiable: each branch is differentiable on its interior, and where two branches meet the one-sided derivatives agree---at $\hat{u}_2$ by (iv), and at $\hat{u}_1$ by (ii), which holds with equality whenever $\hat{u}_1 > 0$ and is vacuous otherwise, since the first branch is then empty. It is concave by Lemma \ref{lem:V_concave_loss}. By \eqref{eq_diffeq_VD}, \eqref{eq_diffeq_VSD} and \eqref{eq_diffeq_VDSD}, $\mathcal{J}$ vanishes on each branch when evaluated at the binding-incentive terms, and by Lemma \ref{lem_LS_loss} it is non-positive at every feasible deviation; hence $\mathcal{V}$ solves \eqref{eq_principal_0_HJB} subject to \eqref{eq_IC}. Lemma \ref{lem_verification} then bounds the payoff of every incentive-compatible contract delivering $u$ by $\mathcal{V}(u)$, and Lemmas \ref{lem_imple} and \ref{lem_imple_loss} exhibit a contract attaining it.
\end{proof}

\subsubsection{Concavity and verification}

Two facts complete the argument, and neither uses the knife edge.

\begin{lem}[Concavity under efficiency loss]\label{lem:V_concave_loss}
	Suppose $\pi > 1$ and $0 < \eta < 1$. Then $\mathcal{V}$ in \eqref{eq:V_loss} is strictly concave.
\end{lem}

\begin{proof}[Proof of Lemma \ref{lem:V_concave_loss}]
	When $u < \hat{u}_1$, $\mathcal{V}''(u) = {V^{D}}''(u) < 0 $ by Lemma \ref{lem:V_concave-and-1}(c).
	
	When $\hat{u}_1 < u < \hat{u}_2$, the bound \eqref{eq:VSD2} still applies, since it uses only ${V^{D}}'(\hat{u}_1) \le {V^{SD}}'(\hat{u}_1|\hat{u}_1)$, which is Proposition \ref{prop:value_function_loss}(ii). Because $\ld < \ls < 2\ld$, $c > 0$ and $\Pi > c/\ls$, its bracketed term is strictly negative, and its last term is non-positive, so $\mathcal{V}''(u) = {V^{SD}}''(u|\hat{u}_1) < 0 $.
	
	When $u > \hat{u}_2$, differentiating \eqref{eq_VDSD} twice,
	\begin{equation*}
		{V^{DSD}}''(u|\hat{u}_1, \hat{u}_2) = - \left (\frac{\ld}{\phi}\right )^2 \cdot \left ( \Pi - \dfrac{c}{\ld} - ( V^{SD}(\hat{u}_2 \mid \hat{u}_1) + \hat{u}_2 ) \right ) e^{-\frac{\ld}{\phi}(u-\hat{u}_2)} ,
	\end{equation*}
	which is strictly negative: the total surplus $ V^{SD}(\hat{u}_2 \mid \hat{u}_1) + \hat{u}_2 $ is generated under a finite deadline, at which a project whose continuation is worth $\Pi - c/\ld > 0$ is abandoned with positive probability, so it falls strictly short of the first-best surplus $\Pi - {c}/{\ld}$. Since $\mathcal{V}'$ is continuous at $\hat{u}_1$ and $\hat{u}_2$ (Proposition \ref{prop:value_function_loss}(ii),(iv)) and strictly decreasing on each branch, $\mathcal{V}$ is strictly concave throughout.
\end{proof}

\begin{lem}[No profitable slack under efficiency loss]\label{lem_LS_loss}
	Suppose $\pi > 1$ and $0 < \eta < 1$. Then for every $u \ge 0$, $L^D(u,R) \le 0$ for all $R \ge u + \phi/\ld$, and $L^S(u,w) \le 0$ for all $w \ge u + \phi/\ls$.
\end{lem}

\begin{proof}[Proof of Lemma \ref{lem_LS_loss}]
	As in the case without efficiency loss, $\mathcal{V}(u)+u$ is increasing in $u$, so $\mathcal{V}'(u) \ge -1$ and $ \partial L^D/\partial R \le 0 $. It therefore suffices to show $L^D(u, u+ {\phi}/{\ld}) \le 0$ for all $u\ge 0$. From \eqref{eq_diffeq_VD}, \eqref{eq_diffeq_VSD} and \eqref{eq_diffeq_VDSD},
	\begin{equation*}
		L^D(u , u + {\phi}/{\ld}) = \begin{cases}
			0,		&	\text{if } u \le \hat{u}_1 \ \text{ or } u \ge \hat{u}_2,		\\
			\phi {V^{DSD}}'(u|\hat{u}_1,u) - \phi {V^{SD}}'(u|\hat{u}_1),		&	\text{if } u \in (\hat{u}_1, \hat{u}_2),
		\end{cases}
	\end{equation*}
	which is non-positive because $\hat{u}_1$ and $\hat{u}_2$ satisfy ${V^{DSD}}'(u|\hat{u}_1,u) < {V^{SD}}'(u|\hat{u}_1)$ on $(\hat{u}_1, \hat{u}_2)$ by Lemma \ref{lem_V_BAB}.
	
	Likewise, $\partial L^S/\partial u = - \ls (w-u) \mathcal{V}''(u) \ge 0$ for $u \notin \{ \hat{u}_1, \hat{u}_2 \}$, since $\mathcal{V}$ is concave on each branch (Lemma \ref{lem:V_concave_loss}); as $\mathcal{V}'$ is continuous (Proposition \ref{prop:value_function_loss}(ii),(iv)), $L^S$ is continuous and hence nondecreasing in $u$. It therefore suffices to show $L^S(u , u + {\phi}/{\ls}) \le 0 $ for all $u \ge 0$. Here
	\begin{equation*}
		L^S(u , u + {\phi}/{\ls}) = \begin{cases}
			\phi {V^{SD}}'(u|u) - \phi {V^D}'(u),		&	\text{if } u \le \hat{u}_1 ,		\\
			0,		&	\text{if } u \in (\hat{u}_1, \hat{u}_2),	\\
			\begin{array}{r}
				\ls ( V_M(u+ {\phi}/{\ls}) - V^{DSD}(u|\hat{u}_1, \hat{u}_2) ) \\
				-c -\phi {V^{DSD}}'(u|\hat{u}_1,\hat{u}_2),
			\end{array} &	\text{if } u \ge \hat{u}_2,
		\end{cases}
	\end{equation*}
	which is non-positive by Lemma \ref{lem_Pi_M} on the first branch and Lemma \ref{lem_V_BAB_2} on the third.
\end{proof}

\subsection{Extreme Efficiency Losses\label{oa:props34}}

Theorem \ref{thm:opt_contract_loss} classifies the optimal contract by the position of $\overline{u}$ relative to $\hat{u}_1$ and $\hat{u}_2$, but leaves all three quantities implicit. This subsection locates them in terms of the primitives at the two extremes of the efficiency loss. Three lemmas do the work: two compare $\overline{u}$ with $\hat{u}_2$, in opposite directions and under opposite hypotheses, and the third compares $\overline{u}$ with $\hat{u}_1$. Since $\mathcal{V}$ is concave, each comparison reduces to a sign condition on $\mathcal{V}'$ evaluated at a threshold, which is what the three lemmas exploit.

Throughout, $\tilde{\pi}_S(\eta)$ of Lemma \ref{lem_Pi_A} is the return above which the staged route survives to the deadline ($\hat{u}_1 = 0$), and $\tilde{\pi}_M(\eta)$ of Lemma \ref{lem_Pi_M} the return above which the staged route is used at all ($\hat{u}_1 < \infty$).

\begin{lem}[Second switch reached]\label{lem_u2_large_efficiency_loss}
	$\hat{u}_2 < \overline{u}$ if $\pi > \tilde{\pi}_M(\eta)$ and $\eta \le c/(c+\phi)$.
\end{lem}

\begin{proof}[Proof of Lemma \ref{lem_u2_large_efficiency_loss}]
	Since $ \mathcal{V} $ is strictly concave, $ \hat{u}_2 < \overline{u} $ is equivalent to $ 0 < \mathcal{V}'(\hat{u}_2) = {V^{SD}}'(\hat{u}_2 | \hat{u}_1) = {V^{DSD}}'(\hat{u}_2 | \hat{u}_1, \hat{u}_2 ) $, and by \eqref{eq_diffeq_VDSD} the last inequality is $\ld ( \hat{u}_2+V^{SD}( \hat{u}_2 | \hat{u}_1 ) ) < \ld \Pi - c- \phi$.
	Since $ {V^{SD}}'(\hat{u}_2|\hat{u}_1) = {V^{DSD}}'(\hat{u}_2|\hat{u}_1,\hat{u}_2) $ and $ V^{DSD}(\hat{u}_2|\hat{u}_1,\hat{u}_2) = V^{SD}(\hat{u}_2|\hat{u}_1) $, equations \eqref{eq_diffeq_VD} and \eqref{eq_diffeq_VSD} give
    \begin{equation*}
        \ld \left (\Pi - \hat{u}_2 - V^{SD}(\hat{u}_2|\hat{u}_1) \right ) = \ls  \left ( V_M \left (\hat{u}_2+{\phi}/{\ls}\right ) + \hat{u}_2 + {\phi}/{\ls} \right ) - \ls\left ( V^{SD}(\hat{u}_2|\hat{u}_1)+\hat{u}_2 \right ) .
    \end{equation*}
	Substituting \eqref{eq_def_VS},
	\begin{align*}
		&&		(\ls- \ld) \left ( V^{SD}(\hat{u}_2|\hat{u}_1) + \hat{u}_2 \right ) = & \ls\left ( \Pi - \dfrac{c}{\ls} \right ) \left ( 1 - e^{-\frac{\ls}{\phi}\hat{u}_2 -1 }\right ) - \ld \Pi \\
		\iff &&  \eta \ld \left (V^{SD}(\hat{u}_2|\hat{u}_1)+\hat{u}_2 \right ) = & \eta \ld \Pi -c - (\ls \Pi - c) e^{-\frac{\ls}{\phi}\hat{u}_2 -1 } ,
	\end{align*}
	so that this inequality is equivalent to $\eta (c+\phi) - c < (\ls \Pi - c) \, e^{-\ls \hat{u}_2 / \phi - 1}$.
	The right-hand side is strictly positive because $ \Pi > {c}/{\ld} > {c}/{\ls} $, and the left-hand side is non-positive because $ \eta \le {c}/{(c+\phi)} $. The inequality therefore holds, and $ \hat{u}_2 < \overline{u} $.
\end{proof}

\begin{lem}[Second switch not reached]\label{lem_u2_small_efficiency_loss}
	If $\eta > \sqrt{c/(c+\phi)}$, then $\hat{u}_2 \ge \overline{u}$.
\end{lem}

\begin{proof}[Proof of Lemma \ref{lem_u2_small_efficiency_loss}]
	Following the computation in the proof of Lemma \ref{lem_u2_large_efficiency_loss}, $ \hat{u}_2 \ge \overline{u} $ is equivalent to
	\begin{equation}\label{eq_u_2_small}
		\overline{y} \equiv \dfrac{(\eta-1)c +\eta \phi}{(\ls \Pi - c) e^{-\frac{\ls}{\phi} \hat{u}_1 -1 } } \ge e^{\frac{ \ls }{\phi} (\hat{u}_1-\hat{u}_2)} = \hat{y}_2 ,
	\end{equation}
	where, by the proof of Lemma \ref{lem_V_BAB}, $ \hat{y}_2 $ is the root of $ \tilde{\Lambda}_{SD} $ in $(0,1)$. Since $ \hat{u}_2 \ge \hat{u}_1 $, the inequality holds trivially if $ \overline{y} \ge 1 $, so assume $ \overline{y}<1 $. Because $ \tilde{\Lambda}_{SD} $ is strictly convex with $ \tilde{\Lambda}_{SD} (1) \le 0 $, the inequality $ \tilde{\Lambda}_{SD}(\overline{y}) \le 0 $ implies \eqref{eq_u_2_small}.
	
	Writing $\hat{x}_1 \equiv e^{-(\ld/\phi) \hat{u}_1 }$ and using \eqref{eq:Lambda1_loss}, rewrite $\tilde{\Lambda}_{SD}$ of \eqref{eq:Lambda2_loss} as
	\begin{equation*}
		\tilde{\Lambda}_{SD}(y ) = \dfrac{1-\eta}{1+\eta}c - \Lambda_{D}(\hat{x}_1 )\, y +
		\left [ - \dfrac{1-\eta}{1+\eta}c+\dfrac{\eta}{1+\eta}(\ls \Pi-c) e^{-\frac{\ls }{\phi}\hat{u}_1- 1}\log y \right ]y ,
	\end{equation*}
	where $ \Lambda_{D}(\hat{x}_1) \ge 0 $ by Proposition \ref{prop:value_function_loss}(ii). Substituting the definition of $ \overline{y} $,
	\begin{equation*}
		\tilde{\Lambda}_{SD}(\overline{y}) = \dfrac{1-\eta}{1+\eta}c ( 1 - \overline{y} ) - \Lambda_{D}(\hat{x}_1) \overline{y} + \dfrac{\eta}{1+\eta}\left ( (\eta-1)c+\eta \phi \right ) \log \overline{y} .
	\end{equation*}
	It therefore suffices to show that
	\begin{equation*}
		G(y) \equiv \dfrac{1-\eta}{1+\eta}c (1-{y}) - \Lambda_{D}(\hat{x}_1) {y} + \dfrac{\eta}{1+\eta}\left ( (\eta-1)c+\eta \phi \right ) \log {y}
	\end{equation*}
	satisfies $G(y) \le 0$ for all $y < 1$. Write $B \equiv (\eta-1)c + \eta\phi$, which is positive because $\eta > \sqrt{c/(c+\phi)} > c/(c+\phi)$. Then $G''(y) = -\eta B/((1+\eta)y^2) < 0$ and $G'(y) \rightarrow \infty$ as $y \rightarrow 0$. If $G'(1) \ge 0$, $G$ is increasing on $(0,1]$ and $G(y) \le G(1) = -\Lambda_{D}(\hat{x}_1) \le 0$. Otherwise $G$ peaks at the $y_0 \in (0,1)$ with $G'(y_0) = 0$, and substituting this condition, $G(y_0) = \left( c - \eta^2(c+\phi) + \eta B \log y_0 \right)/(1+\eta) < 0$, since $\eta^2(c+\phi) > c$ and $y_0 < 1$. Hence $ \tilde{\Lambda}_{SD}(\overline{y})\le 0 $ and $ \hat{u}_2 \ge \overline{u} $.
\end{proof}

\begin{lem}[The threshold $\tilde{\pi}_D$]\label{lem_Pi_D}
	Suppose $\eta > \overline{\eta}$. There exists $\tilde{\pi}_D(\eta) \in \left ( \tilde{\pi}_M(\eta), \tilde{\pi}_S(\eta) \right )$ such that $\hat{u}_1 < \overline{u}$ if and only if $\pi > \tilde{\pi}_D(\eta)$.
\end{lem}

\begin{proof}[Proof of Lemma \ref{lem_Pi_D}]
	Since $\eta > \overline{\eta} \ge {1}/{(e-1)}$, the threshold $\tilde{\pi}_S (\eta)$ exists. If $\pi \ge \tilde{\pi}_S (\eta) $ then $\hat{u}_1 =0$ by Lemma \ref{lem_Pi_A}, and $\tilde{\pi}_S(\eta) = (e-1)/((e-1)\eta-1) \ge (e-1)/(e-2) > 2 \ge (c+\phi)/c = \pi_F$,
	so the project is feasible, $ \overline{u} > 0 $, and $ \overline{u} > \hat{u}_1 $.
	
	Now suppose $ \tilde{\pi}_M(\eta) < \pi < \tilde{\pi}_S(\eta) $. Since $ \mathcal{V} $ is strictly concave, $ \hat{u}_1< \overline{u} $ is equivalent to $ 0 < \mathcal{V}'(\hat{u}_1) = {V^D}'(\hat{u}_1) $, which in turn is equivalent to $\phi/(\ld \Pi - c) < e^{-\ld \hat{u}_1/\phi} = \hat{x}_1$, where $ \hat{x}_1 $ is the root of $\Lambda_{D}(x) = 0 $ identified in Lemma \ref{lem_Pi_M}. The hypothesis $ \tilde{\pi}_M(\eta) < \pi < \tilde{\pi}_S(\eta) $ gives $\Lambda_{D}(1) < 0 < \Lambda_{D} ( x^{*} ) $ with $x^{*} $ as in \eqref{eq:xstar_u}.
	
	Two cases satisfy this inequality: (i) $ x^{*} > \phi/(\ld \Pi - c) $; and (ii) $ \phi/(\ld \Pi - c) \ge x^{*} $ together with $ \Lambda_{D}( \phi/(\ld \Pi - c) )>0 $. Case (i) is equivalent to $ \Lambda_{D}' ( \phi/(\ld \Pi - c) ) >0 $, which by algebra is
	\begin{equation}\label{ineq_Pi_D_1}
		\dfrac{(\eta+1)\pi-1}{(\pi  - 1)^{\eta+1}}<\dfrac{\eta e}{\eta+1}\phi^{-\eta}c^\eta ,
	\end{equation}
	and case (ii) is equivalent to $ \Lambda_{D}'( \phi/(\ld \Pi - c) ) \le 0 $ and $ \Lambda_{D}( \phi/(\ld \Pi - c) ) >0 $, that is
	\begin{equation}\label{ineq_Pi_D_2}
		\dfrac{\eta e}{\eta+1}\phi^{-\eta}c^\eta \le \dfrac{(\eta+1)\pi-1}{(\pi-1)^{\eta+1}}< \left ( \eta(c+\phi)-c \right )e \phi^{-\eta - 1 } c^\eta .
	\end{equation}
	By the proof of Lemma \ref{lem_Pi_M}, the condition $ \pi> \tilde{\pi}_M(\eta) $ is equivalent to
	\begin{equation}\label{ineq_Pi_D_3}
		\dfrac{(\eta+1)\pi-1}{(\pi-1)^{\eta+1}}< \left ( \dfrac{\eta^2}{1-\eta^2} \right )^\eta \dfrac{\eta e}{1+\eta} .
	\end{equation}
	Using $ \eta> \sqrt{c/(c+\phi)} $, simple algebra gives
	\begin{equation*}
		\dfrac{\eta e}{\eta+1}\phi^{-\eta}c^\eta < (\eta(c+\phi)-c)e \phi^{-\eta-1}c^\eta< \left ( \dfrac{\eta^2}{1-\eta^2} \right )^\eta \dfrac{\eta e}{1+\eta} ,
	\end{equation*}
	so one of \eqref{ineq_Pi_D_1} and \eqref{ineq_Pi_D_2} holds if and only if the single inequality $((\eta+1)\pi-1)/(\pi-1)^{\eta+1}< \left ( \eta(c+\phi)-c \right )e \phi^{-\eta-1}c^\eta$ holds, and that inequality implies \eqref{ineq_Pi_D_3}. Its left-hand side is strictly decreasing in $\pi$ (its logarithmic derivative is $(\eta+1)/((\eta+1)\pi-1) - (\eta+1)/(\pi-1) < 0$) and falls from $\infty$ to $0$ as $\pi$ rises from $1$, while its right-hand side is a positive constant because $\eta > c/(c+\phi)$. Let $ \tilde{\pi}_D(\eta) $ be the unique value of $ \pi $ at which the two sides are equal, so that the inequality holds if and only if $\pi > \tilde{\pi}_D(\eta)$, and hence $ \hat{u}_1 <\overline{u} $ if and only if $ \pi>\tilde{\pi}_D(\eta) $. Then $ \tilde{\pi}_D(\eta)>\tilde{\pi}_M(\eta) $, since the right-hand side of the single inequality lies strictly below that of \eqref{ineq_Pi_D_3} and the common left-hand side is strictly decreasing. Finally, $ \tilde{\pi}_D(\eta) < \tilde{\pi}_S(\eta) $: as $\pi \uparrow \tilde{\pi}_S(\eta)$, $\Lambda_{D}(1;\pi) \uparrow 0$ and so $\hat{x}_1 \uparrow 1$, while $\phi/(\ld \Pi - c) < 1$ because $\tilde{\pi}_S(\eta) > \pi_F$; hence $\hat{u}_1 < \overline{u}$ for $\pi$ close to $\tilde{\pi}_S(\eta)$.
\end{proof}

\begin{proof}[Proof of Proposition \ref{prop:opt_contract_small_eff_loss}]
	Suppose $\eta \in (\overline{\eta},1)$. Since $\overline{\eta} \ge \sqrt{c/(c+\phi)}$, Lemma \ref{lem_u2_small_efficiency_loss} gives $\hat{u}_2 \ge \overline{u}$, so the contract never enters the upper direct region and the last two rows of Table \ref{tab:taxonomy} are unavailable. The third row is then the only possibility when $\hat{u}_1 = 0$, and the second and fourth the only possibilities when $\hat{u}_1 > 0$; in particular at most one switch occurs.
	
	As $\overline{\eta} \ge 1/(e-1)$, $\tilde{\pi}_S(\eta)$ exists. When $\pi \ge \tilde{\pi}_S(\eta)$ we have $\hat{u}_1 = 0$ (Lemma \ref{lem_Pi_A}), so by Theorem \ref{thm:opt_contract_loss}(b) the contract is staged-only. When $\pi < \tilde{\pi}_S(\eta)$ we have $\hat{u}_1 > 0$, and Lemma \ref{lem_Pi_D} supplies $\tilde{\pi}_D(\eta) < \tilde{\pi}_S(\eta)$ with $\hat{u}_1 < \overline{u}$ precisely when $\pi > \tilde{\pi}_D(\eta)$. The contract is therefore one-switch for $\pi \in (\tilde{\pi}_D(\eta), \tilde{\pi}_S(\eta))$ and direct-only for $\pi \in (\pi_F, \tilde{\pi}_D(\eta))$.
	
	Finally $\tilde{\pi}_D(\eta) > \pi_F$. By the proof of Lemma \ref{lem_Pi_D}, $\tilde{\pi}_D(\eta)$ is the unique solution of $q(\pi) = \left ( \eta(c+\phi)-c \right ) e \phi^{-\eta-1} c^{\eta}$, where $q(\pi) \equiv ((\eta+1)\pi-1)/(\pi-1)^{\eta+1}$ is strictly decreasing. At $\pi = \pi_F$ we have $\pi - 1 = \phi/c$, so $q(\pi_F) = \left ( \eta c + (\eta+1)\phi \right ) \phi^{-\eta-1} c^{\eta}$, which exceeds the right-hand side if and only if $e c + \phi > (e-1)\eta(c+\phi)$. This holds because $\eta < 1$ and $(e-2)\phi < c$. Hence $q(\pi_F) > q(\tilde{\pi}_D(\eta))$, that is, $\tilde{\pi}_D(\eta) > \pi_F$.
\end{proof}

\begin{proof}[Proof of Proposition \ref{prop:opt_contract_large_eff_loss}]
	Let $\eta < \underline{\eta}$. As $\underline{\eta} \le c/(c+\phi)$, Lemma \ref{lem_u2_large_efficiency_loss} applies whenever $\pi > \tilde{\pi}_M(\eta)$ and gives $\hat{u}_2 < \overline{u}$: the contract reaches the upper direct region.
	
	Since $\underline{\eta} \le 1/(e-1)$, Lemma \ref{lem_Pi_A} shows that the staged route is never preferred at the deadline, so $\hat{u}_1 > 0$ whenever the staged route is used at all. Two cases remain.
	
	If $\pi \le \tilde{\pi}_M(\eta)$, the staged route is never used and $\hat{u}_1 = \hat{u}_2 = \infty$; the second row of Table \ref{tab:taxonomy} applies and the contract is direct-only.
	
	If $\pi > \tilde{\pi}_M(\eta)$, then $0 < \hat{u}_1 < \hat{u}_2 < \overline{u}$, which is the sixth row of Table \ref{tab:taxonomy}: a two-switch contract with intermediate deadlines $T - \hat{u}_2/\phi$ and $T - \hat{u}_1/\phi$.

It remains to show that $\tilde{\pi}_M(\eta) > \pi_F$. By \eqref{ineq_Pi_D_3}, $\pi > \tilde{\pi}_M(\eta)$ if and only if $q(\pi) \equiv ((\eta+1)\pi-1)/(\pi-1)^{\eta+1}$ lies below $(\eta^2/(1-\eta^2))^{\eta} \, \eta e/(1+\eta)$, and $q$ is strictly decreasing (proof of Lemma \ref{lem_Pi_D}). Since $\eta < \underline{\eta} \le 1/(e-1)$, both $\eta^2/(1-\eta^2) < 1$ and $\eta e/(1+\eta) < 1$, so this bound is below $1$. At $\pi = \pi_F$ we have $\pi - 1 = \phi/c$, so $q(\pi_F) = \left ( \eta c + (\eta+1)\phi \right ) \phi^{-1} (c/\phi)^{\eta} > 1$, because $\phi < c$. Hence $q(\pi_F) > q(\tilde{\pi}_M(\eta))$, that is, $\tilde{\pi}_M(\eta) > \pi_F$.
\end{proof}

\section{Randomized Contracts\label{OAsec:randomization}}

This section establishes Theorems \ref{thm:opt_contract_no_loss} and \ref{thm:opt_contract_loss} against a contract space in which the principal may randomize and need not disclose the realization to the agent. Throughout, $\mathcal{V}$ is the value function of Proposition \ref{prop:value_function_no_loss} when $\ls = 2\ld$, and of Proposition \ref{prop:value_function_loss} when $\ld < \ls < 2\ld$ and $\pi > 1$. Only the upper bound requires the enlarged space: the contracts exhibited in Appendices \ref{sec:implementation} and \ref{oa:value_function_loss} are deterministic and deliver $\mathcal{V}(u)$, so attainment is unaffected.

\paragraph{Contracts.}
As in Section \ref{sec_setup}, the principal commits at $t = 0$, the agent's outside option is zero, and contracts recommend full effort at every date. To allow randomization we endow the contract with a \textit{randomization device}: a random variable $\omega$, drawn at $t=0$ from a probability space $(\Omega, \mathcal{F}, \mu)$ independently of everything the agent does. A \textit{contract} is then a family of Section \ref{sec_setup} contracts, one per realization,
\begin{equation}\label{eq:contract}
	\Gamma \equiv \left \{\, \mu , \ \left \{ T(\omega), \ \left \{ a_t(\omega), \ R_t(\omega), \ \hat{\Gamma}^t(\omega) \right \}_{0 \le t \le T(\omega)} \right \}_{\omega \in \Omega} \,\right \},
\end{equation}
with any delivery inconsistent with the assigned route terminating the contract without payment, as there. A contract is \textit{deterministic} if $\mu$ is degenerate.

The formulation is more permissive than it may appear. A soft deadline---termination at a random date, as in \cite{green2016breakthroughs}---is the case in which $T(\omega)$ is non-degenerate and the agent learns its realization only by being terminated; randomization over routes, payments or the length of the extension is likewise a special case. Because $\omega$ is drawn once and for all at $t=0$, devices that unfold gradually are covered too: a sequence of later randomizations is a single draw of the whole path, revealed as the contract proceeds. Because $\omega$ need not be disclosed, the enlarged space is necessary rather than decorative (Remark \ref{remark_mix_contract}).\footnote{We are grateful to a referee for pressing this point.} The agent observes the route he is asked to work on and whether the contract is still running; beyond that, what he learns is whatever those observations reveal. Write $\mathcal{H}_t$ for the public history of deliveries, route assignments and survival up to $t$, and $\mu_t \equiv \mu ( \cdot \mid \mathcal{H}_t )$ for his posterior over the device. The argument has three parts: Appendix \ref{OAsec:beliefs} shows that $\mu_t$ is unaffected by the agent's own deviations, Appendix \ref{OAsec:IC_means} uses this to show that incentive compatibility constrains only conditional means, and Appendix \ref{OAsec:verification} extends the verification argument, the new content being two terms that concavity signs.

\subsection{Beliefs and Deviations\label{OAsec:beliefs}}

An \textit{effort strategy} is an $\mathcal{H}$-adapted process $\beta = \{ \beta_s \}$ together with a choice of route at each date; write $\mathbb{P}^{\beta}$ for the law it induces jointly with $\mu$.

\begin{lem}[Beliefs are deviation-proof]\label{lem:belief_invariance}
	For every effort strategy $\beta$ and every $t$, the posterior $\mu_t$ is the same under $\mathbb{P}^{\beta}$ as under the recommended strategy, $\mathbb{P}^{1}$, on every history that has positive probability under both.
\end{lem}

\begin{proof}
	Fix a public history $h_t$ with no delivery, assignment path $a_{[0,t]}$, and the contract still running. Its likelihood under $(\omega, \beta)$ is
	\begin{equation*}
		\mathbb{P} \left ( h_t \mid \omega, \beta \right ) = \underbrace{\mathbf{1} \left \{ a_{[0,t]} (\omega) = a_{[0,t]} , \ T(\omega) \ge t \right \}}_{\textstyle \equiv \, g(h_t, \omega)} \cdot \underbrace{\exp \left ( - \int_0^t \lambda ( a_s ) \, \beta_s \, ds \right )}_{\textstyle \equiv \, f(h_t, \beta)} ,
	\end{equation*}
	where $\lambda(a_s) \in \{ \ld, \ls \}$ is the arrival rate of the route worked at $s$. The first factor depends on $\omega$ but not on $\beta$; the second depends on $\beta$ but not on $\omega$, because the assignment path is part of $h_t$ and hence known to the agent. By Bayes' rule,
	\begin{equation*}
		\mu_t ( \omega ) = \dfrac{ g(h_t,\omega) \, f(h_t,\beta) \, \mu ( d\omega ) }{ \int_{\Omega} g(h_t, \omega') \, f(h_t,\beta) \, \mu ( d\omega' ) } = \dfrac{ g(h_t,\omega) \, \mu ( d\omega ) }{ \int_{\Omega} g(h_t, \omega') \, \mu ( d\omega' ) } ,
	\end{equation*}
	and $f$ cancels. Histories with a delivery are terminal for this problem: completion ends the game, and a milestone starts the continuation contract $\hat{\Gamma}^t$, to which the same argument applies verbatim. \qedhere
\end{proof}

The lemma does not say the agent learns nothing about $\omega$: survival rules out realizations with $T(\omega) < t$, and each assignment rules out those inconsistent with it. It says he learns nothing \textit{extra} by deviating. Arrival rates depend on his effort but not on the device, contractual terms depend on the device but not on his effort, and the one channel through which the device could affect arrival rates---the assigned route---is observed. Shirking therefore slows the project without revealing which contract he is in, which is what closes the pooling channel described in Remark~\ref{remark_mix_contract}.

\subsection{Incentive Compatibility in Conditional Means\label{OAsec:IC_means}}

Define promised utility and the conditional means of the contractual terms, all expectations under the recommended strategy:
\[
u_t \equiv \mathbb{E} \left [ \text{continuation utility} \mid \mathcal{H}_t \right ], \qquad \overline{R}_t \equiv \mathbb{E} \left [ R_t (\omega) \mid \mathcal{H}_t \right ], \qquad \overline{u}^t_M \equiv \mathbb{E} \left [ u^t_M (\omega) \mid \mathcal{H}_t \right ].
\]

\begin{lem}[Incentive compatibility in conditional means]\label{lem:IC_random}
	A contract $\Gamma$ is incentive compatible if and only if, at every $t$ and every history reached with positive probability,
	\begin{equation}\label{eq:IC_random}
		\overline{R}_t \ge u_t + \dfrac{\phi}{\ld}
		\quad \text{if } a_t = 1 , \qquad
		\overline{u}^t_M \ge u_t + \dfrac{\phi}{\ls}
		\quad \text{if } a_t = 0 .
	\end{equation}
\end{lem}

\begin{proof}
	Consider a one-shot deviation at $t$ on the direct route. By Lemma \ref{lem:belief_invariance} the agent's posterior at completion is still $\mu_t$, since completion is driven by his own effort and carries no information about the randomization device $\omega$, so his expected payment on completing is $\overline{R}_t$. The comparison is then that of Section \ref{sec:promised_utility} with $\overline{R}_t$ in place of $R_t$, giving the first inequality; the second is identical with $\ls$ and $\overline{u}^t_M$.
	
	That one-shot deviations suffice follows from Lemma \ref{lem:belief_invariance}: the agent's beliefs after any deviation coincide with his beliefs on path, so the continuation problem he faces after deviating is the one he faces without deviating. The requisite integrability is automatic---payments are nonnegative and the agent's total expected payoff is $u_0 < \infty$, so each component of $U_0(\Gamma)$ is bounded in expectation by $u_0$, and contracts with $\mathbb{E} [ T(\omega) ] = \infty$ may be excluded as they deliver the principal $-\infty$. Route deviations are deterred by the off-path punishment specified above, realization by realization and hence in expectation.
\end{proof}

\subsection{Verification\label{OAsec:verification}}

As $u_t$ is a conditional expectation adapted to $\mathcal{H}$, its pre-milestone dynamics are those of the deterministic problem in conditional means plus a martingale:
\begin{equation}\label{eq:u_dynamics_random}
	d u_t = - \left [ ( \overline{R}_t - u_t ) \ld \, a_t + ( \overline{u}^t_M - u_t ) \ls ( 1 - a_t ) \right ] dt + d N_t ,
\end{equation}
with drift \eqref{eq_PK_0} at $\overline{R}_t$ and $\overline{u}^t_M$, where $N$ is a mean-zero martingale collecting revisions to the agent's beliefs about $\omega$ and the jump to zero on termination. If $\mu$ is degenerate, $N$ vanishes and \eqref{eq:u_dynamics_random} reduces to $\dot{u}_t = - \phi$ under binding incentives.

\begin{prop}[Randomization does not help]\label{prop:no_randomization}
	Every contract $\Gamma$ in \eqref{eq:contract} satisfying \eqref{eq:IC_random} and delivering $u_0$ has $P_0 ( \Gamma ) \le \mathcal{V} ( u_0 )$.
\end{prop}

\begin{proof}
	Let $M_t$ denote the principal's accumulated payoff up to $t$ plus her value at the agent's promised utility---$\mathcal{V}(u_t)$ before the milestone, $V_M(u_t)$ after it, and zero once the contract has ended---so that $M_0 = \mathcal{V}(u_0)$ and $\mathbb{E} [ M_{\infty} ] = P_0(\Gamma)$. We show that $M$ is a supermartingale; optional stopping then gives $\mathbb{E} [ M_\infty ] \le M_0$, which is the claim. By \eqref{eq:u_dynamics_random}, the drift of $M$ before the milestone has three terms.
	
	\smallskip
	\noindent\textit{(i) The deterministic drift.} Together with the flow cost and the jumps at deliveries, this is exactly the expression appearing in the proof of Lemma \ref{lem_verification}, evaluated at $\overline{R}_t$ and $\overline{u}^t_M$: the completion payoff is linear in $R_t(\omega)$, and since a delivery carries no information about $\omega$ (Lemma \ref{lem:belief_invariance}), the agent's promised utility just after the milestone is $\overline{u}^t_M$. By Lemma \ref{lem:IC_random} those means satisfy the same constraints as in the deterministic problem, so the HJB inequality for $\mathcal{V}$ (Lemma \ref{lem_LS_no_loss} or \ref{lem_LS_loss}) makes the term non-positive.
	
	\smallskip
	\noindent\textit{(ii) Belief revisions.} Let $\xi$ be an increment of $N$ from a belief revision, so that $\mathbb{E} [ \xi \mid \mathcal{H}_t ] = 0$. By the tangent-line characterization of concavity (Lemmas \ref{lem:V_concave-and-1} and \ref{lem:V_concave_loss}), $\mathbb{E} \left [ \mathcal{V} ( u_t + \xi ) \mid \mathcal{H}_t \right ] - \mathcal{V} ( u_t ) \le \mathcal{V}' ( u_t ) \cdot \mathbb{E} \left [ \xi \mid \mathcal{H}_t \right ] = 0 $.
	
	\smallskip
	\noindent\textit{(iii) Termination.} Suppose the contract terminates at hazard $h_t \ge 0$. Termination sends both continuation values to zero, and compensating the resulting jump adds $h_t u_t$ to the drift of $u$. The net contribution is $h_t [ u_t \, \mathcal{V}'(u_t) + \mathcal{V}(0) - \mathcal{V}(u_t) ] \le 0$,
	because $\mathcal{V}(0) = 0$ and concavity gives $\mathcal{V}(0) \le \mathcal{V}(u_t) - u_t \mathcal{V}'(u_t)$.

	\smallskip
	After the milestone the problem is the single-stage problem of \cite{green2016breakthroughs}, with $V_M$ of \eqref{eq_def_VS} in place of $\mathcal{V}$: $V_M$ is concave, $V_M(0) = 0$, $V_M' \ge -1$, and $V_M$ satisfies the single-stage HJB equation, so the same three terms are non-positive there.
	All three terms are non-positive, so $M$ is a supermartingale. 
\end{proof}

\begin{cor}[Soft deadlines]\label{cor:soft_deadline}
	No contract that terminates the agent at a random date improves upon the optimal contracts of Theorems \ref{thm:opt_contract_no_loss} and \ref{thm:opt_contract_loss}.
\end{cor}

\begin{proof}
	A soft deadline is the case of \eqref{eq:contract} in which $T(\omega)$ is non-degenerate, and is covered by term (iii) above.
\end{proof}

\section{Proofs for Section \ref{sec:hidden}\label{sec:proofs_hidden}}

This section proves the results of Section~\ref{sec:hidden}: Proposition~\ref{prop:unobservable} in Online Appendix~\ref{OAsec:unobservable}, Proposition~\ref{prop:private_milestone} in Online Appendix~\ref{sec:proof_private_milestone}, and Proposition~\ref{prop:route_deviation} in Online Appendix~\ref{sec:proof_route_deviation}.

\subsection{Proof of Proposition \ref{prop:unobservable}\label{OAsec:unobservable}}

Measure time in units of $1/\ld$ and money in units of $c/\ld$. This rescales all payoffs by a common positive constant and is therefore without loss of generality. Then $\ld = c = 1$, $\ls = 2$ and $\Pi = \pi$, and $\phi$ stands for $\phi/c < 1$. As in the main text, contracts are deterministic and recommend full effort.

\paragraph{Plans and surplus.} Nothing is observed before completion, which ends the relationship, so a contract's route assignment $a(t) \in \{S, D\}$ and the agent's effort are functions of calendar time. Stage-one progress persists while the direct route is assigned; if it were lost instead, every bound below would still hold, and the plans that attain them would be unaffected. Let $q_0(t)$ and $q_1(t)$ be the probabilities that the project is unfinished at $t$ and the first stage is not done, respectively done. Under full effort, $q(0) = (1,0)$,
\begin{align*}
	\text{staged:}&\quad \dot q_0 = -2q_0, \quad \dot q_1 = 2q_0 - 2q_1, \quad r^S = 2\pi q_1 - q_0 - q_1, \\
	\text{direct:}&\quad \dot q_0 = -q_0, \quad\ \ \dot q_1 = -q_1, \qquad\quad\ \ r^D = (\pi - 1)(q_0 + q_1),
\end{align*}
where $r^a$ is the flow surplus, and a plan's expected surplus is $J(a) = \int_0^T r^{a(t)}\,dt$. With $z$ units of time remaining, a unit of probability mass earns $D(z) \equiv \mathcal{W}^D(z) = (\pi - 1)(1 - e^{-z})$ on the direct route, and on the staged route $S_1(z) \equiv W^1_z = (\pi - 1/2)(1 - e^{-2z})$ once the first stage is done and $S_0(z) \equiv \mathcal{W}^S(z,0) = (\pi - 1)(1 - e^{-2z}) - (2\pi - 1)z e^{-2z}$ before. These satisfy $D' = \pi - 1 - D$, $S_1' = 2(\pi - S_1) - 1$ and $S_0' = 2(S_1 - S_0) - 1$.

\begin{lem}[Properties]\label{lem:OA_unobs_props}
	Let $k = 2\pi - 1$ and $\bar z = \pi/k$. For every $z > 0$:
	\begin{enumerate}[(a)]
		\item $D < S_1 < \pi$ and $S_0 < S_1$;
		\item $S_0 - D$ has the sign of $\psi(z) \equiv (\pi - 1)(e^z - 1) - kz$, which is negative on $(0, T_u)$ and positive on $(T_u, \infty)$ for a unique $T_u > \bar z$;
		\item $S_0 + S_1 > 2D$;
		\item if $z < \bar z$, then $\alpha(z)(S_1 - D) < \beta(z)(D - S_0)$, where $\alpha(z) = e^{-2z}(\pi - kz)$ and $\beta(z) = 1/2 + (\pi - 1/2)e^{-2z}$.
	\end{enumerate}
\end{lem}

\begin{proof}
	(a) $S_1 - D = (1 - e^{-z})\big[1/2 + (\pi - 1/2)e^{-z}\big]$ and $S_1 - S_0 = (1 - e^{-2z})/2 + kz e^{-2z}$.

	(b) $e^{2z}(S_0 - D) = \psi(z)$, and $\psi(0) = 0$, $\psi'(0) = -\pi$, $\psi'' > 0$. For $T_u > \bar z$, let $u = \bar z \in (1/2, 1)$, so that $\pi = u/(2u - 1)$. Then $\psi(u) < 0$ is equivalent to $(\pi - 1)(e^u - 1) < \pi$, that is, to $(1 - u)e^u < 1$, which holds because $(1 - u)e^u$ decreases from $1$.

	(c) $e^{2z}(S_0 + S_1 - 2D) = e^{2z}/2 + 2(\pi - 1)e^z - (2\pi - 3/2) - kz$, which vanishes with its derivative at $z = 0$ and is convex.

	(d) Let $y = e^z$. A direct computation gives $2y^4\big[\beta(D - S_0) - \alpha(S_1 - D)\big] = \Phi$, where
	\[
		\Phi \equiv kzy(2y + k - 1) - \tfrac12 (y - 1)\big[(k - 1)y^2 + (k + 1)y + 2k^2\big].
	\]
	Since $z > 2(y - 1)/(y + 1)$, $\Phi > (y - 1)^2 Q(y)/\big(2(y + 1)\big)$, where $Q(y) = -(k - 1)y^2 + (5k + 1)y + 2k^2$ is concave with $Q(1) > 0$ and $Q(e) > 0$. As $\bar z < 1$, $y \in (1, e)$, so $\Phi > 0$.
\end{proof}

\begin{lem}[Surplus]\label{lem:OA_unobs_surplus}
	Every plan on $[0,T]$ satisfies $J(a) \le \max\{S_0(T), D(T)\}$. If $S_0(T) \ne D(T)$, equality holds only if the plan assigns a single route almost everywhere.
\end{lem}

\begin{proof}
	For $q \ge 0$, $q \ne 0$, let $F_S(z,q) = q_0 S_0(z) + q_1 S_1(z)$ and $F_D(z,q) = (q_0 + q_1)D(z)$ be the surpluses from staging, respectively going direct, from state $(z,q)$ until the deadline. For a route $a$, let $L^a F \equiv -\partial_z F + \nabla_q F \cdot \dot q^a + r^a$. The equations for $D$, $S_0$ and $S_1$ give $L^S F_S = L^D F_D = 0$ and
	\[
		L^D F_S = q_0\alpha - q_1\beta, \qquad L^S F_D = (\pi - D)(q_1 - q_0).
	\]
	We claim that, for $z > 0$: (i) if $F_S \ge F_D$, then $L^D F_S < 0$; (ii) if $F_D \ge F_S$, then $q_1 < q_0$, so $L^S F_D < 0$. For (ii), if $q_1 \ge q_0$, then $F_S/(q_0 + q_1) \ge (S_0 + S_1)/2 > D$ by Lemma~\ref{lem:OA_unobs_props}(a) and (c). For (i), if $q_0 = 0$, then $L^D F_S = -q_1\beta < 0$. Let $q_0 > 0$. If $z \ge \bar z$, then $\alpha \le 0$, and $q_1 = 0$ would require $S_0 \ge D$, hence $z \ge T_u > \bar z$ and $\alpha < 0$; either way $L^D F_S < 0$. If $z < \bar z$, then $S_0 < D < S_1$, and $F_S \ge F_D$ gives $q_1(S_1 - D) \ge q_0(D - S_0)$, so by Lemma~\ref{lem:OA_unobs_props}(d), $q_1\beta(S_1 - D) \ge q_0\beta(D - S_0) > q_0\alpha(S_1 - D)$, that is, $q_1\beta > q_0\alpha$.

	Fix a plan, let $g_i(t) = F_i(T - t, q(t))$ and $g = \max\{g_S, g_D\}$. Then $g$ is absolutely continuous, and almost everywhere $g' = g_i'$ for a branch $i$ with $g_i = g$. Since $g_i' = L^{a(t)}F_i - r^{a(t)}$, the claim gives $g' + r^{a(t)} \le 0$, with equality only if $a(t)$ is the active branch's own route. Integrating, $J(a) \le g(0) - g(T) = \max\{S_0(T), D(T)\}$. (If progress is lost at a switch, mass moves from $q_1$ to $q_0$, which leaves $F_D$ unchanged and lowers $F_S$, so $g$ cannot jump up.)

	For the equality claim, equality requires, almost everywhere, staging where $g_S > g_D$ and the direct route where $g_D > g_S$; ties occupy a null set, since at a tie both $L^a F_S = 0$ and $L^a F_D = 0$ would be needed. Let $h = g_S - g_D$. If $S_0(T) > D(T)$, then $h(0) > 0$. While the plan stages, $h' = (\pi - D)(q_0 - q_1)$, which is positive near any point where $h = 0$, by (ii). So $h$ cannot reach zero, and the plan stages throughout. If $S_0(T) < D(T)$, then $h(0) < 0$. While the plan is direct, $q_1 = 0$ and $h = q_0\,(S_0 - D)(T - t) < 0$ by Lemma~\ref{lem:OA_unobs_props}(b), so the plan is direct throughout.
\end{proof}

\begin{lem}[Rent]\label{lem:OA_unobs_rent}
	A contract with deadline $T$ gives the agent at least $\phi T$. The following contracts implement full effort and give him exactly $\phi T$: the direct-only contract paying $R_t = \phi(T - t) + \phi$ upon completion at $t$, and the staged-only contract paying $R_t = \phi(T - t) + b(T)$, where $b(T) = \phi\, m(T)/F(T)$. Here $F(w) = 1 - (1 + 2w)e^{-2w}$ and $m(w) = \int_0^w (1 - F) = 1 - e^{-2w} - we^{-2w}$ are the staged route's completion probability and expected time in operation after $w$ units of effort.
\end{lem}

\begin{proof}
	Shirking throughout yields $\phi T$. Under $R_t = \phi(T - t) + b$, since $\phi\,\mathbb{E}\big[(T - \tau)\mathbf{1}\{\tau \le T\} + \tau \wedge T\big] = \phi T$ for the completion time $\tau$, the agent's payoff is
	\[
		\phi T + b\Pr(\tau \le T) - \phi\,\mathbb{E}\big[\text{effort exerted before } \tau \wedge T\big].
	\]
	Measured in units of effort, the completion time on each route has a fixed distribution, so this payoff depends on the effort plan only through total effort $W \le T$. On the direct route it equals $\phi T + (b - \phi)(1 - e^{-W})$, which is $\phi T$ when $b = \phi$. On the staged route it equals $\phi T + bF(W) - \phi m(W)$, whose derivative $(1 - F(W))\big(b\,h(W) - \phi\big)$, with increasing hazard $h(w) = 4w/(1 + 2w)$, changes sign at most once, from negative to positive. The agent's best choice is therefore $W = 0$ or $W = T$, and $b = b(T)$ makes both yield $\phi T$.
\end{proof}

\begin{proof}[Proof of Proposition~\ref{prop:unobservable}]
	(a) A contract with deadline $T$ and plan $a$ gives the principal $J(a) - U \le \max\{S_0(T), D(T)\} - \phi T$, by Lemmas~\ref{lem:OA_unobs_surplus} and~\ref{lem:OA_unobs_rent}, and the contracts of Lemma~\ref{lem:OA_unobs_rent} attain this bound with a single route. The optimal value is therefore $\max\{V^S, V^D\}$, with $V^S = \max_T [S_0(T) - \phi T]$ and $V^D = \max_T [D(T) - \phi T]$, and by Lemma~\ref{lem:OA_unobs_surplus} the optimal contract assigns a single route.

	(b) Let $\pi_U = \inf\{\pi : V^S \ge V^D\}$. Suppose $V^S \ge V^D$ at some $\pi > \pi_F$. Then $V^D > 0$, so $V^S$ is attained at some $T^* > 0$. With an observable milestone, the staged-only contract with deadline $T^*$ earns $\mathcal{W}^S(T^*, 1/\ls) - \phi T^*$ (Proposition~\ref{prop:value_function_no_loss}). By \eqref{eq_WS_def} this exceeds $S_0(T^*) - \phi T^* = V^S \ge V^D$, and $V^D$ is also the value of the best direct-only contract when the milestone is observable. So the direct-only contract is not optimal there, and $\pi > \pi_D$ by Theorem~\ref{thm:opt_contract_no_loss}. Since $V^S - V^D$ is continuous in $\pi$, this applies at $\pi_U$, so $\pi_U > \pi_D$, and the direct route throughout is optimal for $\pi_F < \pi < \pi_U$.

	For high returns, $D(T) - \phi T$ is maximized at $T_D = \log\big((\pi - 1)/\phi\big)$, with $V^D = \pi - 1 - \phi - \phi T_D$. At $T' = (T_D + \log T_D)/2$, using $\rho \equiv k/(\pi - 1) \le 3$ for $\pi \ge 2$,
	\[
		S_0(T') - \phi T' - V^D = \phi\Big[1 - \frac{1}{T_D} - \rho\,\frac{T'}{T_D} + T_D - T'\Big] \ge \phi\Big[\frac{T_D - \log T_D}{2} - \frac12 - \frac{1}{T_D} - \frac{3\log T_D}{2T_D}\Big],
	\]
	which tends to infinity with $\pi$. Hence $V^S > V^D$ for all large $\pi$: $\pi_U$ is finite, and the staged route throughout is optimal for all sufficiently large $\pi$.
\end{proof}

Figure~\ref{fig:OA_unobs} plots $\pi_U$ against $\phi/c$, together with $\pi_F$, $\pi_D$ and $\pi_S$. In every case we compute, $V^S - V^D$ changes sign once in $\pi$, so the staged route throughout is optimal for all $\pi > \pi_U$, and $\pi_U$ exceeds $\pi_S$ once $\phi/c$ is above about $0.30$.

\begin{figure}[t]
	\centering
	\begin{tikzpicture}[x=10cm, y=1.45cm,scale=.8]
		\draw[->,black!70] (0,0) -- (1.06,0) node[right,font=\small,black] {$\phi/c$};
		\draw[->,black!70] (0,0) -- (0,3.85) node[above,font=\small,black] {$\pi$};
		\foreach \x in {0,0.2,0.4,0.6,0.8,1} \draw[black!70] (\x,0) -- (\x,-0.06) node[below,font=\scriptsize,black] {\x};
		\foreach \y/\lab in {0/1,1/2,2/3,3/4} \draw[black!70] (0,\y) -- (-0.012,\y) node[left,font=\scriptsize,black] {\lab};
		\draw[dotted,black!60] (0.2957,0) -- (0.2957,1.3922);
		\draw[thick,densely dotted,black!55] (0,0) -- (0.99,0.99);
		\draw[very thick,blue,domain=0:0.99,samples=80,smooth] plot (\x,{(exp(1)+\x+sqrt(\x*(exp(1)+\x)))/exp(1)-1});
		\draw[very thick,dashed,red] (0,1.3922) -- (0.99,1.3922);
		\draw[line width=1.6pt,black] plot coordinates {(0.002,0.086)(0.005,0.134)(0.010,0.190)(0.020,0.271)(0.030,0.337)(0.040,0.395)(0.050,0.448)(0.080,0.591)(0.110,0.718)(0.140,0.837)(0.170,0.951)(0.200,1.060)(0.230,1.166)(0.260,1.270)(0.290,1.373)(0.320,1.474)(0.350,1.573)(0.380,1.672)(0.410,1.769)(0.440,1.866)(0.470,1.962)(0.500,2.058)(0.530,2.153)(0.560,2.248)(0.590,2.342)(0.620,2.436)(0.650,2.529)(0.680,2.622)(0.710,2.715)(0.740,2.808)(0.770,2.900)(0.800,2.992)(0.830,3.084)(0.860,3.176)(0.890,3.268)(0.920,3.359)(0.950,3.451)(0.980,3.542)(0.990,3.572)};
		\node[right,font=\small] at (0.99,3.5724) {$\pi_U$};
		\node[right,font=\small,red] at (0.99,1.3922) {$\pi_S$};
		\node[right,font=\small,blue] at (0.99,1.13) {$\pi_D$};
		\node[right,font=\small,black!60] at (0.99,0.93) {$\pi_F$};
	\end{tikzpicture}
	\caption{Thresholds with and without an observable milestone ($\ls = 2\ld$)}
	\label{fig:OA_unobs}
\end{figure}

\subsection{Proof of Proposition \ref{prop:private_milestone}\label{sec:proof_private_milestone}}

\begin{proof}
	\textit{Delay is free.} Under binding incentive conditions every delivery is worth the promise outstanding at the date it is presented plus a premium: $u_\tau + \phi/\ls$ for a milestone, and $u_\tau + \phi/\lambda$ for a finished project, where $\lambda$ is the rate of the route whose schedule is in force. Suppose the agent holds an output from $s$ and presents it at $\tau > s$, shirking in between. Since $\dot{u}_t = -\phi$, he collects $\phi ( \tau - s ) + u_\tau + \phi/\lambda = u_s + \phi/\lambda$, the value of presenting at $s$. If instead he holds a milestone while working the second stage, completion lets him present both outputs for $u_\tau + 2\phi/\ls$, which is $\phi/\ls$ more than holding the milestone alone; at rate $\ls$ this is a flow of $\phi$, exactly what shirking earns. An output carried into a phase in which it is inconsistent with the assigned route terminates the contract and is worth nothing. Delay therefore never gains.
	
	\textit{Never revealing.} An unrevealed milestone pays only through completion, and completion without a milestone on record is paid only while the direct route is assigned. Let $M(z)$ be the value to the agent of holding an unrevealed milestone while the direct route is assigned with $z$ units of time remaining, when completion pays $R(z) = \phi ( z + 1/\ld )$. Then $M'(z) = \max \{ \ls ( R(z) - M(z) ), \phi \}$ with $M(0) = 0$,
	and, the first branch attaining the maximum throughout, the milestone is worth $M(z) - \phi z = \phi \eta ( 1 - e^{-\ls z} ) / \ls < \phi / \ls$ over the shirk-out value $\phi z$,
	since $\eta \le 1$, whereas revealing it is worth $\phi/\ls$. If the milestone arrives in a staged phase, holding it until a later direct phase earns shirking in the interim and then this same amount, so revealing is strictly better there too; if no direct phase follows, an unrevealed milestone is worth nothing. On-path behavior is therefore unchanged, and so is the principal's payoff.
\end{proof}

\subsection{Proof of Proposition \ref{prop:route_deviation}\label{sec:proof_route_deviation}}

\begin{proof}
	\textbf{(a)} By the delay step in the proof of Proposition \ref{prop:private_milestone}, producing route $k$'s output at $s$ and presenting it when it is called for is worth $u_s + \phi/\lambda_k$. The flow value of working route $k$ at $t$ is then $\lambda_k \left ( u_t + \phi/\lambda_k - u_t \right ) = \phi$, which is also the flow value of working route $j$ and of shirking. Holding route $k$'s output does not stop him from delivering the assigned route's: if he holds a finished project during a staged phase and then obtains a milestone, he can present both for $u + 2\phi/\ls$ rather than $u + \phi/\ld$ for the project alone, a gain of $\phi(1-\eta)/\ls$, which at rate $\ls$ is a flow of $\phi(1-\eta) \le \phi$.
	
	\noindent \textbf{(b)} If $k$ is the direct route and $j$ the staged one, a completed project is paid only if presented after a milestone, which the agent must still obtain on the staged route. Solving as for $M$, holding it is worth $\phi(1-e^{-\ls z})/\ls$ over $\phi z$, so working $k$ has flow value at most $\phi\ld/\ls < \phi$. If $k$ is the staged route and $j$ the direct one, a milestone produced now is held as in the proof of Proposition \ref{prop:private_milestone}, and by that proof the flow value of working route $k$ with $z$ units of time remaining is $\ls ( M(z) - \phi z ) = \phi \eta ( 1 - e^{-\ls z} ) < \phi$.
\end{proof}

\section{Scope of the Assumptions\label{OAsec:scope}}

This section supports the discussion in Section~\ref{sec:scope}: discounting (Online Appendix~\ref{OAsec:discounting}), more than two stages (Online Appendix~\ref{OAsec:stages}) and restarts (Online Appendix~\ref{OAsec:restarts}).

\subsection{Discounting\label{OAsec:discounting}}

This subsection supports the discussion of discounting in Section \ref{sec:scope}. Both parties discount at a common rate $r > 0$, and we fix $\ls = 2\ld$, so that staging is technologically innocuous and Theorem \ref{thm:opt_contract_no_loss} describes the contract at $r = 0$; any departure from it is due to impatience. Incentive compatibility is unaffected, but the reduction that organizes the main analysis fails, so we solve the problem numerically.

\paragraph{What changes}

Working route $j$ over $[t, t+dt)$ still delivers $\lambda_j ( R_t - u_t ) \, dt$ against $\phi \, dt$ from shirking, so \eqref{eq:ICD} and \eqref{eq:ICS} hold as stated and the premium for a delivery remains $\phi/\lambda_j$. What changes is the law of motion for promised utility. Discounting adds a return on the outstanding promise, so binding incentives now give $\dot{u}_t = r \, u_t - \phi$,
and the deadline at which promised utility reaches zero is $T(u) = - (1/r) \log ( 1 - r u / \phi )$,
which is finite only for $u < \phi/r$ and converges to $u/\phi$ as $r \rightarrow 0$. Promised utility remains a clock, but one that runs at a rate depending on how much is owed.

The extension is therefore no longer a constant. Delivering the milestone still raises promised utility by $\phi/\ls$, but the time this buys is
\begin{equation}\label{eq:Delta_r}
	\Delta (u) = T \left ( u + \tfrac{\phi}{\ls} \right ) - T(u) = - \dfrac{1}{r} \log \left [ 1 - \dfrac{r / \ls}{1 - r u / \phi} \right ] ,
\end{equation}
which is increasing in $u$ and tends to $1/\ls$ as $r \rightarrow 0$. Because \eqref{eq:value_function} prices the extension at $1/\ls$ independently of the state, it no longer holds, and the principal's problem cannot be read off the observable-effort benchmark. We therefore solve the HJB equations for $\mathcal{V}$ and $V_M$ directly, with the route chosen pointwise as in \eqref{eq_principal_0_HJB}.

\paragraph{Why discounting favors the direct route}

Consider the two routes with no deadline. If completion occurs at a random date $\tau$, the expected discounted surplus is $(\Pi + c/r) \, \mathbb{E} [ e^{-r\tau} ] - c/r$, so the route with the larger expected discount factor yields the larger surplus. That factor is $\ld/(\ld + r)$ on the direct route and $\left ( \ls/(\ls + r) \right )^2$ on the staged route. The two routes have the same expected completion time, yet the direct route has the larger factor for every $r > 0$, since $(2\ld + r)^2 > 4\ld(\ld + r)$. Far from the deadline, where the deadline effect has washed out, discounting thus plays the role that an efficiency loss plays in Section \ref{sec_loss}, and it generates the same outer direct region.

\begin{table}[t]
	\centering
	\caption{Form of the optimal contract under discounting ($\ls = 2\ld$, $c=1$, $\phi = 0.5$)}
	\label{tab:discounting}
	\begin{tabular}{ccccc}
		\hline
		& \multicolumn{4}{c}{\textbf{Discount rate} $r$} \\
		\cline{2-5}
		$\pi$ & $0$ & $0.10$ & $0.20$ & $0.40$ \\
		\hline
		$1.8$ & one-switch  & one-switch  & one-switch & direct-only \\
		$2.0$ & one-switch  & one-switch  & one-switch & two-switch \\
		$2.4$ & staged-only & one-switch  & one-switch & two-switch \\
		$3.0$ & staged-only & staged-only & staged-only & reversed one-switch \\
		$4.0$ & staged-only & staged-only & staged-only & reversed one-switch \\
		\hline
	\end{tabular}
\end{table}

\paragraph{Numerical results}

At $r = 0$ the outer threshold is absent, $\hat{u}_2 = \infty$; any positive discount rate makes it finite. As $r$ rises, both $\hat{u}_2(r)$ and the optimal promised utility $\overline{u}(r)$ decline---a more impatient principal buys less time---but the outer threshold falls much faster; at $\ld = 1$, $\ls = 2$, $c = 1$, $\phi = 0.5$ and $\pi = 3$ the two cross at $r^{*} \approx 0.334$. Below $r^{*}$ the outer direct region exists but is never reached: the principal does not buy enough time for it to matter, and the contract looks exactly as it does under patience. Above $r^{*}$ the contract begins on the direct route and turns to staging as the deadline approaches. This is the reversed one-switch contract of Table \ref{tab:taxonomy}, a form that Theorem \ref{thm:opt_contract_no_loss} excludes.

Table \ref{tab:discounting} records the form of the optimal contract across project returns and discount rates. Every cell is one of the six forms of Table \ref{tab:taxonomy}: discounting relabels the parameter regions but generates nothing new. The two-switch and reversed one-switch contracts, which require $\eta < 1$ under patience, arise here at $\eta = 1$ once the principal is impatient enough.

Two comparative statics are worth noting. Staging survives impatience best when the project return is high: at $\pi = 2.4$ a discount rate of $0.10$ is already enough to reintroduce the direct route near the deadline, while at $\pi = 3$ the contract is staged-only up to $r^{*}$. And the direction of the switch reverses as $r$ grows: at moderate returns the contract stages first and turns direct, as under patience, whereas at high returns and high $r$ it does the opposite. The reason is that a high return buys a long deadline, and a long deadline is where impatience penalizes staging most.

\subsection{More Than Two Stages\label{OAsec:stages}}

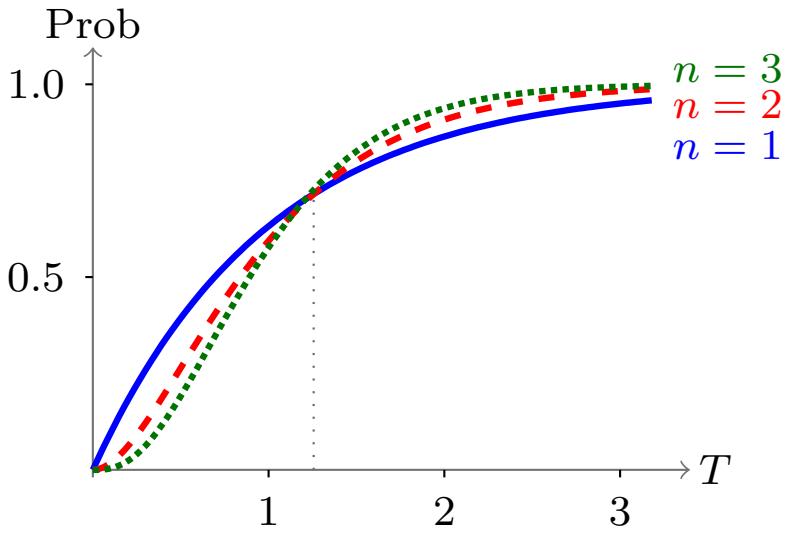
\begin{figure}[t]
	\centering
	\begin{subfigure}[b]{.60\textwidth}
		\centering
		\begin{tikzpicture}
			\draw[->,black!55] (0,0.205) -- (3.95,0.205) node[right,font=\scriptsize,black,inner sep=1.5pt] {$T$};
			\draw[->,black!55] (0,0.155) -- (0,3.00) node[above,font=\scriptsize,black,inner sep=1.5pt] {Prob};
			\draw (1.1625,0.205) -- (1.1625,0.155) node[below,font=\scriptsize] {1};
			\draw (2.3250,0.205) -- (2.3250,0.155) node[below,font=\scriptsize] {2};
			\draw (3.4875,0.205) -- (3.4875,0.155) node[below,font=\scriptsize] {3};
			\draw (0,1.480) -- (-0.05,1.480) node[left,font=\scriptsize] {0.5};
			\draw (0,2.755) -- (-0.05,2.755) node[left,font=\scriptsize] {1.0};
			\draw[dotted,black!60] (1.4606,0.205) -- (1.4606,2.05);
			\draw[very thick,blue] plot coordinates {(0.000,0.205)(0.035,0.280)(0.070,0.354)(0.105,0.424)(0.140,0.493)(0.174,0.560)(0.209,0.625)(0.244,0.688)(0.279,0.749)(0.314,0.808)(0.349,0.866)(0.384,0.922)(0.419,0.976)(0.453,1.029)(0.488,1.080)(0.523,1.129)(0.558,1.177)(0.593,1.224)(0.628,1.269)(0.663,1.313)(0.698,1.356)(0.732,1.397)(0.767,1.437)(0.802,1.476)(0.837,1.514)(0.872,1.550)(0.907,1.586)(0.942,1.621)(0.977,1.654)(1.011,1.687)(1.046,1.718)(1.081,1.749)(1.116,1.779)(1.151,1.807)(1.186,1.835)(1.221,1.863)(1.256,1.889)(1.290,1.915)(1.325,1.939)(1.360,1.964)(1.395,1.987)(1.430,2.010)(1.465,2.032)(1.500,2.053)(1.535,2.074)(1.569,2.094)(1.604,2.113)(1.639,2.132)(1.674,2.151)(1.709,2.169)(1.744,2.186)(1.779,2.203)(1.814,2.219)(1.848,2.235)(1.883,2.250)(1.918,2.265)(1.953,2.280)(1.988,2.294)(2.023,2.307)(2.058,2.321)(2.093,2.333)(2.127,2.346)(2.162,2.358)(2.197,2.370)(2.232,2.381)(2.267,2.392)(2.302,2.403)(2.337,2.413)(2.372,2.423)(2.406,2.433)(2.441,2.443)(2.476,2.452)(2.511,2.461)(2.546,2.470)(2.581,2.478)(2.616,2.486)(2.651,2.494)(2.685,2.502)(2.720,2.509)(2.755,2.517)(2.790,2.524)(2.825,2.531)(2.860,2.537)(2.895,2.544)(2.930,2.550)(2.964,2.556)(2.999,2.562)(3.034,2.567)(3.069,2.573)(3.104,2.578)(3.139,2.584)(3.174,2.589)(3.209,2.594)(3.243,2.598)(3.278,2.603)(3.313,2.607)(3.348,2.612)(3.383,2.616)(3.418,2.620)(3.453,2.624)(3.488,2.628)(3.522,2.632)(3.557,2.635)(3.592,2.639)(3.627,2.642)(3.662,2.646)(3.697,2.649)};
			\draw[very thick,red,dashed] plot coordinates {(0.000,0.205)(0.035,0.209)(0.070,0.222)(0.105,0.242)(0.140,0.268)(0.174,0.299)(0.209,0.335)(0.244,0.376)(0.279,0.420)(0.314,0.467)(0.349,0.516)(0.384,0.567)(0.419,0.620)(0.453,0.674)(0.488,0.729)(0.523,0.785)(0.558,0.841)(0.593,0.898)(0.628,0.954)(0.663,1.010)(0.698,1.065)(0.732,1.120)(0.767,1.175)(0.802,1.228)(0.837,1.281)(0.872,1.333)(0.907,1.383)(0.942,1.433)(0.977,1.481)(1.011,1.529)(1.046,1.575)(1.081,1.620)(1.116,1.663)(1.151,1.706)(1.186,1.747)(1.221,1.787)(1.256,1.826)(1.290,1.863)(1.325,1.899)(1.360,1.935)(1.395,1.968)(1.430,2.001)(1.465,2.033)(1.500,2.063)(1.535,2.093)(1.569,2.121)(1.604,2.148)(1.639,2.174)(1.674,2.200)(1.709,2.224)(1.744,2.247)(1.779,2.270)(1.814,2.291)(1.848,2.312)(1.883,2.332)(1.918,2.351)(1.953,2.369)(1.988,2.386)(2.023,2.403)(2.058,2.419)(2.093,2.434)(2.127,2.449)(2.162,2.463)(2.197,2.477)(2.232,2.490)(2.267,2.502)(2.302,2.514)(2.337,2.525)(2.372,2.536)(2.406,2.546)(2.441,2.556)(2.476,2.566)(2.511,2.575)(2.546,2.583)(2.581,2.591)(2.616,2.599)(2.651,2.607)(2.685,2.614)(2.720,2.621)(2.755,2.627)(2.790,2.633)(2.825,2.639)(2.860,2.645)(2.895,2.650)(2.930,2.655)(2.964,2.660)(2.999,2.665)(3.034,2.669)(3.069,2.673)(3.104,2.677)(3.139,2.681)(3.174,2.685)(3.209,2.688)(3.243,2.692)(3.278,2.695)(3.313,2.698)(3.348,2.701)(3.383,2.703)(3.418,2.706)(3.453,2.708)(3.488,2.711)(3.522,2.713)(3.557,2.715)(3.592,2.717)(3.627,2.719)(3.662,2.721)(3.697,2.723)};
			\draw[very thick,green!45!black,densely dotted] plot coordinates {(0.000,0.205)(0.035,0.205)(0.070,0.207)(0.105,0.212)(0.140,0.220)(0.174,0.233)(0.209,0.250)(0.244,0.272)(0.279,0.298)(0.314,0.330)(0.349,0.365)(0.384,0.405)(0.419,0.449)(0.453,0.496)(0.488,0.546)(0.523,0.599)(0.558,0.654)(0.593,0.712)(0.628,0.771)(0.663,0.831)(0.698,0.892)(0.732,0.954)(0.767,1.016)(0.802,1.078)(0.837,1.140)(0.872,1.201)(0.907,1.262)(0.942,1.322)(0.977,1.381)(1.011,1.439)(1.046,1.496)(1.081,1.552)(1.116,1.606)(1.151,1.659)(1.186,1.710)(1.221,1.759)(1.256,1.807)(1.290,1.854)(1.325,1.898)(1.360,1.942)(1.395,1.983)(1.430,2.023)(1.465,2.061)(1.500,2.098)(1.535,2.133)(1.569,2.166)(1.604,2.198)(1.639,2.229)(1.674,2.258)(1.709,2.286)(1.744,2.312)(1.779,2.338)(1.814,2.361)(1.848,2.384)(1.883,2.406)(1.918,2.426)(1.953,2.446)(1.988,2.464)(2.023,2.481)(2.058,2.498)(2.093,2.513)(2.127,2.528)(2.162,2.542)(2.197,2.555)(2.232,2.567)(2.267,2.579)(2.302,2.590)(2.337,2.600)(2.372,2.610)(2.406,2.619)(2.441,2.628)(2.476,2.636)(2.511,2.644)(2.546,2.651)(2.581,2.658)(2.616,2.664)(2.651,2.670)(2.685,2.675)(2.720,2.681)(2.755,2.685)(2.790,2.690)(2.825,2.694)(2.860,2.698)(2.895,2.702)(2.930,2.706)(2.964,2.709)(2.999,2.712)(3.034,2.715)(3.069,2.718)(3.104,2.720)(3.139,2.723)(3.174,2.725)(3.209,2.727)(3.243,2.729)(3.278,2.731)(3.313,2.732)(3.348,2.734)(3.383,2.735)(3.418,2.737)(3.453,2.738)(3.488,2.739)(3.522,2.740)(3.557,2.741)(3.592,2.742)(3.627,2.743)(3.662,2.744)(3.697,2.745)};
			\node[font=\scriptsize,blue,right] at (3.70,2.35) {$n=1$};
			\node[font=\scriptsize,red,right] at (3.70,2.62) {$n=2$};
			\node[font=\scriptsize,green!45!black,right] at (3.70,2.86) {$n=3$};
		\end{tikzpicture}
	\end{subfigure}
	\caption{Completion probability under stage decompositions, holding the expected completion time fixed at $1/\ld$}
	\label{fig:erlang}
\end{figure}

The number of interim deliverables is itself a design variable. Suppose the staged route instead consists of $n \ge 2$ stages, each completed at rate $n\ld$, so that its expected completion time equals the direct route's $1/\ld$ and staging remains technologically innocuous. Let $\mathcal{P}^n(T)$ denote the probability that the $n$-stage route completes by $T$ with no extension; then $\mathcal{P}^1 = \mathcal{P}^D$ and, at $\ls = 2\ld$, $\mathcal{P}^2(T) = \mathcal{P}^S(T,0)$.

\begin{lem}[Deadline effect with $n$ stages]\label{lem:crossing_n}
	For every $n \ge 2$, $\mathcal{P}^n$ is strictly convex on $[0, (n-1)/(n\ld)]$ and strictly concave thereafter, and there exists $\check{T}_n > 0$ such that $\mathcal{P}^n(T) < \mathcal{P}^D(T)$ for $T < \check{T}_n$ and $\mathcal{P}^n(T) > \mathcal{P}^D(T)$ for $T > \check{T}_n$. The same single crossing holds between $\mathcal{P}^{n+1}$ and $\mathcal{P}^n$.
\end{lem}

\begin{proof}
	The density of $\mathcal{P}^n$ is $f_n(t) \propto t^{n-1} e^{-n\ld t}$, which increases up to $(n-1)/(n\ld)$ and decreases thereafter; this gives the shape. The ratio $f_n/f_1 \propto t^{n-1}e^{-(n-1)\ld t}$ is strictly log-concave and vanishes at $0$ and $\infty$, so $f_n - f_1$ is negative near $0$ and near $\infty$ and changes sign exactly twice. Hence $\mathcal{P}^n - \mathcal{P}^D$, which vanishes at $0$ and $\infty$, first decreases, then increases, then decreases to zero, and so crosses zero exactly once, from below. For $\mathcal{P}^{n+1}$ against $\mathcal{P}^n$ the ratio is $f_{n+1}/f_n \propto t \, e^{-\ld t}$, and the same argument applies.
\end{proof}

At $\ls = 2\ld$, Lemma \ref{lem:crossing} is the case $n = 2$. Every $n$-stage route therefore stands to the direct route as the two-stage route does: less likely to complete over a short horizon and more likely over a long one. The deadline effect does not depend on how finely the project is split, and by the lemma's second part, finer splitting strengthens it (Figure \ref{fig:erlang}). This suggests that comparing the direct route with a fixed $n$-stage route would follow Sections \ref{sec:benchmark} and \ref{sec:agency}, with an extension after each milestone; we do not pursue it, as the contract then needs a promised utility per stage.

\subsection{Restarts}\label{OAsec:restarts}

This subsection formalizes the discussion of restarts in Section~\ref{sec:scope}. After a termination, the principal may hire a new agent, identical to the first and starting from scratch, at a cost $K > 0$. We keep $r = 0$.

\paragraph{Restarting as a termination value.} Let $J \ge 0$ denote the principal's continuation value when a contract ends without completion: $J = 0$ if she stops, and $J$ equals the value of hiring a new agent, net of $K$, if she restarts. Because a new agent starts from scratch, $J$ is the same whichever route the contract used and whenever it ended. Each contract is therefore the main-text problem with one change: termination pays the principal $J$ instead of zero. Write $\mathcal{V}(u;\Pi)$ for the principal's value in the main text and $\mathcal{V}(u;\Pi,J)$ for her value with this change, the agent receiving zero upon termination as before. The key observation is that a termination value is equivalent to a lower project return.

\begin{lem}[Termination value]\label{lem:OA_termination_value}
For every $u \ge 0$, $\mathcal{V}(u;\Pi,J) = J + \mathcal{V}(u;\Pi - J)$, and a contract is optimal at $(\Pi,J)$ if and only if it is optimal at return $\Pi - J$ with no termination value.
\end{lem}

\begin{proof}
Fix a contract. The agent's payoff, and hence incentive compatibility and promised utility, do not involve $J$. Every contract ends either in completion or in termination, so if $P$ is the probability of completion, the principal's payoff is
\begin{align*}
& P\,\Pi + (1-P)\,J - c\,\mathbb{E}[\text{duration}] - \mathbb{E}[\text{payments}]  = J + \big\{ P\,(\Pi - J) - c\,\mathbb{E}[\text{duration}] - \mathbb{E}[\text{payments}] \big\}.
\end{align*}
The term in braces is the payoff of the same contract at return $\Pi - J$ with no termination value. The identity holds contract by contract, so it holds for the supremum over contracts delivering $u$.
\end{proof}

\paragraph{The value of restarting.} Let $V^*(\Pi) \equiv \max_{u} \mathcal{V}(u;\Pi)$ be the principal's optimal value in the main text. It is continuous and nondecreasing in $\Pi$, strictly increasing where positive (by the envelope theorem, its derivative is the completion probability), and $V^*(\Pi) \to \infty$ as $\Pi \to \infty$. Restarting yields $-K + \max_u \mathcal{V}(u;\Pi,J)$, so by Lemma~\ref{lem:OA_termination_value}, $J$ is determined by $J = \max\big\{0,\; -K + J + V^*(\Pi - J)\big\}.$
If restarting is used, $J > 0$ and the condition reduces to $V^*(\Pi - J) = K$.

\begin{prop}[Restarts]\label{prop:OA_restarts}
\noindent \textbf{(a)} If $V^*(\Pi) \le K$, the principal never restarts, and the optimal contract is the one in the main text.

\noindent \textbf{(b)} If $V^*(\Pi) > K$, the principal restarts after every termination, and every contract she offers is the optimal contract of the main text at the \emph{effective return} $\Pi_K < \Pi$ defined by $V^*(\Pi_K) = K$. Her continuation value at a termination is $J = \Pi - \Pi_K$, and her ex ante value is $\Pi - \Pi_K + K$.

\noindent \textbf{(c)} The effective return $\Pi_K$ does not depend on $\Pi$ and increases with $K$. As $K \to 0$, the optimal deadline converges to zero and the principal's value to $\Pi - (c+\phi)/\ld$.
\end{prop}

\begin{proof}
\noindent \textbf{(a)} If $J > 0$, then $V^*(\Pi - J) = K \ge V^*(\Pi)$, which contradicts $V^*$ being strictly increasing where positive since $\Pi - J < \Pi$. Hence $J = 0$.

\noindent \textbf{(b)} Since $V^*$ is continuous, strictly increasing where positive, and $V^*(\Pi) > K > 0$, there is a unique $\Pi_K < \Pi$ with $V^*(\Pi_K) = K$, and $J = \Pi - \Pi_K > 0$ is the unique positive solution of the fixed-point condition. Every contract is then offered with termination value $J$, and Lemma~\ref{lem:OA_termination_value} gives the rest.

\noindent \textbf{(c)} The first claim is immediate from $V^*(\Pi_K) = K$. As $K \to 0$, $\Pi_K$ falls to the lowest return at which the project is viable, where only the direct route is used (Theorem~\ref{thm:opt_contract_no_loss}). On the direct route, the principal's value with deadline $T$ is $(1-e^{-\ld T})(\Pi - c/\ld) - \phi T$, maximized at $T = \ln\big((\ld\Pi - c)/\phi\big)/\ld$; the maximized value is zero, and the deadline is zero, exactly when $\ld\Pi - c = \phi$. Hence $\Pi_K \to (c+\phi)/\ld$, the deadline converges to zero, and the value $\Pi - \Pi_K + K$ converges to $\Pi - (c+\phi)/\ld$.
\end{proof}

The limit in (c) is the $r \to 0$ limit of $(\ld\Pi - c - \phi)/(\ld + r)$, the principal's value with costless restarts and discounting.

\end{document}